%% file: paper_oasics.tex
\documentclass[a4paper,UKenglish,cleveref, autoref, thm-restate]{oasics-v2021}

\usepackage{amsmath}
\usepackage{amsfonts}
\usepackage{amssymb}
\usepackage{amsmath}
\usepackage{algpseudocode}
\usepackage{tikz}
\usepackage{pgfplots}
\pgfplotsset{compat=1.16}
\usepackage{xspace}
\usepackage[linesnumbered, vlined, ruled]{algorithm2e}
\usepackage{stmaryrd}
\usepackage{float}
\usepackage{trimclip}
\usepackage{mathtools}
\usepackage{booktabs}
\usepackage{longtable}
\usepackage{multirow}
\usepackage{siunitx}

\title{Fast and Trustworthy Minimum Cost Flows}

\titlerunning{Fast and Trustworthy Minimum Cost Flows}

\author{Mohammad Abdulaziz}{King's College London, United Kingdom  \and \url{https://mabdula.github.io/}}{mohammad.abdulaziz@kcl.ac.uk}{https://orcid.org/0000-0002-8244-518X}{Supported by the Copilots for Isabelle project under the AI for Math Fund, an initiative by Renaissance Philanthropy with support from XTX Markets.}
\author{Thomas Ammer}{King's College London, United Kingdom \and \url{https://toamme.github.io/}}{thomas.ammer@kcl.ac.uk}{https://orcid.org/0009-0001-5301-4620}{}

\authorrunning{M. Abdulaziz and T. Ammer}

\Copyright{Mohammad Abdulaziz and Thomas Ammer}



\nolinenumbers
\hideOASIcs
\makeatletter
\def\copyrightline{%
  \scriptsize
  \vtop{\hsize\textwidth
    \nobreakspace\par
    \textcopyright\ \@copyrightholder;\\
    licensed under \href{https://creativecommons.org/licenses/by/4.0/}{Creative Commons License CC-BY 4.0}\par}}
\makeatother
\AtBeginDocument{\hypersetup{pdfsubject={}}}

\lstdefinestyle{inline}{%
    basicstyle=\ttfamily%
}

\lstdefinelanguage{Isabelle}{ morekeywords={for,context,inductive,begin,end,locale,fixes,record,type_synonym,definition,fun,function,primrec,where,lemma,theorem,unfolding,by,
shows,assumes,and,datatype,using,abbreviation,moreover,have,hence,thus,qed,proof,let,ultimately,show,next,in,if,value, thm,corollary,else,then}
    , sensitive=true
    , showstringspaces=true
    , framerule=0pt
    , xleftmargin=2em
    , numbers=left
    , numberstyle=\ttfamily\small
    , firstnumber=1
    , stepnumber=2
    , basicstyle=\ttfamily\small
    , backgroundcolor = \color{white}
    , keywordstyle = {\color{blue}}
    , breaklines=true
    , showspaces=false
    , morecomment=[l]{--}
    , morecomment=[s]{(*}{*)}
    , commentstyle=\color{gray}
    , morestring=[b]"
    , literate={↦}{{$\mapsto$}}{1}
               {∧}{{$\wedge$}}{1}
               {×}{{$\times$}}{1}
               {≡}{{$\equiv$}}{1}
               {∀}{{$\forall$}}{1}
               {∃}{{$\exists$}}{1}  {\\<times>}{{$\times$}}{1}
               {\\<and>}{{$\land$}}{1} {\\<inter>}{{$\cap$}}{1}
        {∈}{{$\in$}}{1} {⇒}{{$\Rightarrow$}}{1} {\\<Rightarrow>}{{$\Rightarrow$}}{1} {\\<And>}{{$\bigwedge$}}{1} {\\<forall>}{{$\forall$}}{1}   {\\<in>}{{$\in$}}{1} {\\<exists>}{{$\exists$}}{1}
        {\\<subseteq>}{{$\subseteq$}}{1} {\\<longrightarrow>}{{$\longrightarrow$}}{1} {\\<Longrightarrow>}{{$\Longrightarrow$}}{1}
        {\\<notin>}{{$\not\in$}}{1}
        {λ}{{$\lambda$}}{1} {\\<lambda>}{{$\lambda$}}{1} {::}{{$::$}}{1} {\\<epsilon>}{{$\epsilon$}}{1} {\\<alpha>}{{$\alpha$}}{1}
        {\⊆}{{$\subseteq$}}{1} {\\<subset>}{{$\subset$}}{1} {\\<^sub>m}{{$_m$}}{1} {\\<longleftrightarrow>}{{$\longleftrightarrow$}}{3}
        {\\<pi>}{{$\pi$}}{1} {\\<delta>}{{$\delta$}}{1} {⟦}{{$\llbracket$}}{1} {⟧}{{$\rrbracket$}}{1} {\\<lbrakk>}{{$\llbracket$}}{1} {\\<rbrakk>}{{$\rrbracket$}}{1}
        {⟹}{{$\Longrightarrow$}}{3} {\\<not>}{{$\lnot$}}{1} {\\<le>}{{$\le$}}{1} {\\<rightharpoonup>}{{$\rightharpoonup$}}{2}
        {\\<^sub>\\<V>}{{$_{\mathcal V}$}}{1} {\\<lparr>}{{$\llparenthesis$}}{1} {\\<rparr>}{{$\rrparenthesis$}}{1}
        {\\<leftarrow>}{{$\leftarrow$}}{1} {\\<^sub>\\<O>}{{$_{\mathcal O}$}}{1} {\\<^sub>I}{{$_{\texttt{I}}$}}{1}
        {\\<^sub>G}{{$_{\texttt{G}}$}}{2} {\\<phi>}{{$\varphi$}}{1} {\\<Phi>}{{$\Phi$}}{1} {\\<psi>}{{$\psi$}}{1} {\\<Psi>}{{$\Psi$}}{1}
        {\\<^sub>S}{{$_{\texttt S}$}}{1} {\\<inverse>}{{$^{-1}$}}{1} {\\<^sub>O}{{$_{\texttt O}$}}{1} {\\<^bold>\⋀}{{$\bm\bigwedge$}}{1} {⋀}{{$\bigwedge$}}{1}
        {\\<^bold>\\<or>}{{$\bm\lor$}}{1} {\\<^sub>G}{{$_{\texttt G}$}}{1} {\\<Pi>}{{$\Pi$}}{1} {\\<^sub>I}{{$_{\texttt I}$}}{1} {\≠}{{$\neq$}}{1}
        {\\<bottom>}{{$\bot$}}{1} {\\<^sub>+}{{$_\texttt +$}}{1} {\\<^bold>\\<and>}{{$\bm\land$}}{1} {\\<^bold>\\<not>}{{$\bm\lnot$}}{1}
        {\\<^sub>1}{{$_1$}}{1} {\\<subpset>1}{{$\supset$}}{1} {\\<^sub>2}{{$_2$}}{1} {\\<A>}{{$\mathcal A$}}{1} {\\<Turnstile>}{{$\models$}}{2} {\\<^sub>∀}{{$_\forall$}}{1} {\\<noteq>}{{$\neq$}}{1} 
        {\\<^sub>0}{{$_0$}}{1} {\\<tau>}{{$\tau$}}{1}  {\\<^sub>\\<Omega>}{{$_\Omega$}}{1} {\\<^sub>V}{{$_V$}}{1} {\\<^bold>\\<Or>}{{$\bm\bigvee$}}{1}
        {\\<^sub>P}{{$_\texttt P$}}{1} {\\<^sub>X}{{$_\texttt X$}}{1} {⟹}{{$\Longrightarrow$}}{2} {\\<or>}{{$\lor$}}{1} {\\<^sub>\\<pi>}{{$_\pi$}}{1}
        {\\<^sub>s}{{$_s$}}{1} {\\<^sub>t}{{$_t$}}{1} {\\<^sub>a}{{$_a$}}{1} {\\<^sub>r}{{$_r$}}{1} {\\<^sub>t}{{$_t$}}{1} {\\<^sub>e}{{$_e$}}{1} {\\<^sub>n}{{$_n$}}{1} {\\<^sub>d}{{$_d$}}{1} {\\<^sub>i}{{$_i$}}{1} {\\<^sub>v}{{$_v$}}{1} {\\<^sub>j}{{$_j$}}{1} {\\<^sub>b}{{$_b$}}{1} {\∩}{{$\cap$}}{1} {\\<union>}{{$\cup$}}{1} {\\<Union>}{{$\bigcup$}}{1} {\\<^sup>c\\<TTurnstile>\\<^sub>=}{{${}^c\models_=$}}{1}
        {\\<open>}{{<}}{1} {\\<close>}{{>}}{1} {\\<langle>}{{$\langle$}}{1} {\\<rangle>}{{$\rangle$}}{1} {\\<ge>}{{$\ge$}}{1} {\\<^sup>-\\<^sup>1\\<^sub>C}{{$^{\texttt{-1}}_\texttt{C}$}}{2} {\\<^sup>+\\<^sub>C}{{$^\texttt{+}_\texttt{C}$}}{1} {\\<circ>\\<^sub>C}{{$\circ^\texttt C$}}{1} {\\<top>\\<^sub>C}{{$\top_\texttt{C}$}}{2} {\\<bottom>\\<^sub>C}{{$\bot_\texttt{C}$}}{2} {\\<not>\\<^sub>C}{{$\neg_\texttt{C}$}}{2}
        {\\<squnion>\\<^sub>C}{{$\sqcup_\texttt{C}$}}{2} {\\<sqinter>\\<^sub>C}{{$\sqcap_\texttt{C}$}}{2} {\∃\\<^sub>C}{{$\exists_\texttt{C}$}}{2}  {∀\\<^sub>C}{{$\forall_\texttt{C}$}}{2} {=\\<^sub>C}{{$=_\texttt{C}$}}{2} {\\<sigma>}{{$\sigma$}}{2} {\∉}{{$\notin$}}{1} {⊕}{{$\oplus$}}{1} {\\<nexists>}{{$\nexists$}}{1} {\\<setminus>}{{$\setminus$}}{1} {\ }{\ }{1} {\\<bullet>}{$\bullet$}{1} {\\<^sup>T}{$^T$}{1} {_}{-}{1}
        {"}{}{1} {\\pi^*}{$\pi^*$}{1} {\\<pi>\\<^sup>*}{$\pi^*$}{1} {\\<V>}{$\mathcal{V}$}{1} {\\<E>}{$\mathcal{E}$}{1} {\\<M>}{$\mathcal{M}$}{1} {\\<F>}{$\mathcal{F}$}{1} {\\<bar>}{$|$}{1} {\\of}{{\color{blue}of}}{1} {\\and}{{\color{blue}and}}{1}
        {\\<nu>}{$\nu$}{1}
}

\input{isabelle-listings}

\begin{document}
\maketitle

\begin{abstract}
We present a \textit{fast and trustworthy} solver for minimum cost flows utilising certificate checking, formal verification of programs and heuristics in common minimum cost flow algorithms.
We first use a theorem prover to formally verify the mathematics and algorithms behind minimum cost flows to produce a scaffolding for calling certifying oracles followed by certificate checking and a verified fallback, if applicable.
To obtain oracles, we extend some algorithms from LEMON with the generation of certificates that assert the optimality of a returned flow or infeasibility of the problem.
We add some heuristics to the oracles to improve caching and exploit the characteristics of specific instance families.
With this approach to implementing mathematical software, we obtain a flexible and maintainable solver with correctness guarantee.
In most cases, the guarantee's overhead decreases at scale, often getting below 10\% and below 5\% for the majority.
\end{abstract}

\input{introduction}

\input{background}

\input{implementation}

\input{evaluation}

\input{discussion}

\appendix
\input{appendix}

\input{appendix_fault}

\input{appendix_heuristics}

\bibliography{third_bib,long_paper}

\end{document}

%% file: isabelle-listings.tex
\lstdefinestyle{inline}{%
    basicstyle=\ttfamily%
}

\usepackage{stmaryrd}

\usepackage[most]{tcolorbox}

\lstdefinelanguage{isabelle}{
    morekeywords={record,type_synonym,definition,partial,fun,primrec,function,where,lemma,theorem,unfolding,by,shows,assumes,and,datatype,using,abbreviation
,moreover,have,hence,thus,qed,proof,ultimately,show,next,locale,fixes,tailrec,domintros,defines,
for,context,inductive,begin,end,locale,fixes,record,type_synonym,definition,fun,function,primrec,where,lemma,theorem,unfolding,by,
shows,assumes,and,datatype,using,abbreviation,moreover,have,hence,thus,qed,proof,ultimately,show,next, thm,corollary,\ in\ ,if,case,\ of,let,else,then,interpretation,
global_interpretation}
, sensitive=true
    , showstringspaces=true
    , framerule=0pt
    , xleftmargin=2em
    , numbers=left
    , numberstyle=\ttfamily\small
    , firstnumber=1
    , stepnumber=2
    , basicstyle=\ttfamily\small
    , backgroundcolor = \color{white}
    , keywordstyle = {\color{blue}}
    , breaklines=true
    , showspaces=false
    , morecomment=[s]{(*}{*)}
    , commentstyle=\color{gray}
    , morestring=[b]"
    , columns=fullflexible
    , escapeinside={[*@}{@*]}   
    , literate={\\<times>}{{$\times$}}{1} {\\<equiv>}{{$\equiv$}}{1} {≡}{{$\equiv$}}{1} {\\<forall>}{{$\forall$}}{1} 
    {)))}{{\upshape )))}}{1} {))}{{\upshape ))}}{1} {\ )}{{\upshape )}}{1} {)}{{\upshape )}}{1} {\}}{{\upshape $\rbrace$}}{1}
    {\{}{{\upshape $\lbrace$}}{1}
    {\\<^sup>+}{{$^+$}}{1}  {\\<^sup>-}{{$^-$}}{1} {\\<Delta>}{{$\Delta$}}{1}  {\\<^sub>F}{{$_F$}}{1} {\\<^sub>A}{{$_A$}}{1} {\\<^sub>u}{{$_u$}}{1} {\\<^sub>f}{{$_f$}}{1} {\ }{\ }{1}
    {\\<^bsub>f\\<^esub>}{{$_\mathtt{f}$}}{1}  {\\<Sum>}{{$\sum$}}{1} {\\<uu>}{{$\mathfrak{u}$}}{1}
      {∀}{{$\forall$}}{1} {\\<exists>}{{$\exists$}}{1} {\\<and>}{{$\land$}}{1} {∧}{{$\land$}}{1}
        {\\<in>}{{$\in$}}{1} {\\<Rightarrow>}{{$\Rightarrow$}}{1} {\\<lambda>}{{$\lambda$}}{1} {::}{{$::$}}{1}
        {\\<subset>}{{$\subset$}}{1}  {\\<supset>}{{$\supset$}}{1} {\\<subseteq>}{{$\subseteq$}}{1} {\\<^sub>m}{{$_m$}}{1} {\\<^sub>C}{{$_C$}}{1} {\\<^sub>B}{{$_B$}}{1} {\\<longleftrightarrow>}{{$\longleftrightarrow$}}{3} {⟷}{{$\longleftrightarrow$}}{3}
        {\\<pi>}{{ $\pi$ }}{1} {\\<delta>}{{$\delta$}}{1} {\\<lbrakk>}{{$\llbracket$}}{1} {\\<rbrakk>}{{$\rrbracket$}}{1}
        {\\<Longrightarrow>}{{$\Longrightarrow$}}{3} {⟶}{{$\longrightarrow$}}{3} 
        {\\<not>}{{$\lnot$}}{1} {\\<le>}{\upshape {$\le$}}{1} {\\<rightharpoonup>}{{$\rightharpoonup$}}{2}
        {\\<^sub>\\<V>}{{$_{\mathcal V}$}}{1} {\\<lparr>}{{$\llparenthesis$}}{1} {\\<rparr>}{{$\rrparenthesis$}}{1}
        {\\<leftarrow>}{{$\leftarrow$}}{1} {\\<^sub>\\<O>}{{$_{\mathcal O}$}}{1} {\\<^sub>I}{{$_{\texttt{I}}$}}{1}
        {\\<^sub>G}{{$_{\texttt{G}}$}}{2} {\\<phi>}{{$\varphi$}}{1} {\\<Phi>}{{$\Phi$}}{1} {\\<psi>}{{$\psi$}}{1} {\\<Psi>}{{$\Psi$}}{1}
        {\\<^sub>S}{{$_{\texttt S}$}}{1} {\\<inverse>}{{$^{-1}$}}{1} {\\<^sub>O}{{$_O$}}{1} {\\<^bold>\\<And>}{{$\bm\bigwedge$}}{1}
        {\\<^bold>\\<or>}{{$\bm\lor$}}{1} {\\<^sub>G}{{$_{\texttt G}$}}{1} {\\<Pi>}{{$\Pi$}}{1} {\\<^sub>I}{{$_{\texttt I}$}}{1} {\\<noteq>}{{$\neq$}}{1} {≠}{{$\neq$}}{1}
        {\\<bottom>}{{$\bot$}}{1} {\\<^sub>+}{{$_\texttt +$}}{1} {\\<^bold>\\<and>}{{$\bm\land$}}{1} {\\<^bold>\\<not>}{{$\bm\lnot$}}{1}
        {\\<^sub>1}{{$_1$}}{1} {\\<^sub>2}{{$_2$}}{1} {\\<bar>}{{$|$}}{1} {\\<A>}{{$\mathcal A$}}{1} {\\<Turnstile>}{{$\models$}}{2} {\\<^sub>\\<forall>}{{$_\forall$}}{1}
        {\\<^sub>0}{{$_0$}}{1} {\\<tau>}{{$\tau$}}{1}  {\\<^sub>\\<Omega>}{{$_\Omega$}}{1} {\\<^sub>V}{{$_V$}}{1} {\\<^bold>\\<Or>}{{$\bm\bigvee$}}{1}
        {\\<^sub>P}{{$_\texttt P$}}{1} {\\<^sub>X}{{$_\texttt X$}}{1} {\\<longrightarrow>}{{$\longrightarrow$}}{2} {\\<or>}{{$\lor$}}{1} {∨}{{$\lor$}}{1} {\\<^sub>\\<pi>}{{$_\pi$}}{1}
        {\\<^sub>s}{{$_s$}}{1} {\\<^sub>t}{{$_t$}}{1} {\\<^sub>a}{{$_a$}}{1} {\\<^sub>r}{{$_r$}}{1} {\\<^sub>t}{{$_t$}}{1} {\\<^sub>e}{{$_e$}}{1} {\\<^sub>n}{{$_n$}}{1} {\\<^sub>d}{{$_d$}}{1} {\\<^sub>i}{{$_i$}}{1} {\\<^sub>v}{{$_v$}}{1} {\\<^sub>j}{{$_j$}}{1} {\\<^sub>b}{{$_b$}}{1} {\\<inter>}{{$\cap$}}{1} {\\<union>}{{$\cup$}}{1} {\\<Union>}{{ $\bigcup$ }}{1} {\\<^sup>c\\<TTurnstile>\\<^sub>=}{{${}^c\models_=$}}{1}
        {\\<open>}{{<}}{1} {\\<close>}{{>}}{1} {\\<langle>}{{$\langle$}}{1} {\\<rangle>}{{$\rangle$}}{1} {\\<ge>}{{\upshape $\ge$}}{1} {\\<^sup>-\\<^sup>1\\<^sub>C}{{$^{\texttt{-1}}_\texttt{C}$}}{2} {\\<^sup>+\\<^sub>C}{{$^\texttt{+}_\texttt{C}$}}{1} {\\<circ>\\<^sub>C}{{$\circ^\texttt C$}}{1} {\\<top>\\<^sub>C}{{$\top_\texttt{C}$}}{2} {\\<bottom>\\<^sub>C}{{$\bot_\texttt{C}$}}{2} {\\<not>\\<^sub>C}{{$\neg_\texttt{C}$}}{2} {\\<circ>}{{$\circ$}}{1}
        {\\<squnion>\\<^sub>C}{{$\sqcup_\texttt{C}$}}{2} {\\<sqinter>\\<^sub>C}{{$\sqcap_\texttt{C}$}}{2} {\\<exists>\\<^sub>C}{{$\exists_\texttt{C}$}}{2}  {\\<forall>\\<^sub>C}{{$\forall_\texttt{C}$}}{2} {=\\<^sub>C}{{$=_\texttt{C}$}}{2} {\\<sigma>}{{$\sigma$}}{2} {\\<notin>}{{$\notin$}}{1} {\\<oplus>}{{$\oplus$}}{1} {\\<nexists>}{{$\nexists$}}{1} {\\<setminus>}{{$\setminus$}}{1} {_}{{$\text{-}$}}{1} {"}{{}}{1}
    {\ (}{{\upshape \ (}}{1}    {(}{{\upshape (}}{1} {=}{{\upshape =}}{1} {:=}{{\upshape :=}}{1}  {\\if}{{if}}{1} {\\else}{{else}}{1} {\\then}{{then}}{1} {\\case}{{case}}{1} {\\of}{{of}}{1}   
        {\\<V>}{{$\mathcal{V}$}}{1} {\\<F>}{{$\mathcal{F}$}}{1} {\\<X>}{{$\mathcal{X}$}}{1} {\\<FF>}{{$\mathfrak{F}$}}{1} {\\<E>}{{$\mathcal{E}$}}{1} {\\<C>}{{$\mathcal{C}$}}{1} {\\<epsilon>}{{\upshape $\epsilon$}}{1} 
        {\\<gamma>}{{$\gamma$}}{1} {'}{{'}}{1} {\\let}{{let}}{2} {\\in}{{in}}{2}
        {\\<b>}{{\upshape b}}{1} {\\<u>}{{\upshape u}}{1} {\\<c>}{{\upshape c}}{1} {\\<And>}{{$\bigwedge$}}{1}
        {\\<k>}{{k}}{1} {\\<lceil>}{{$\lceil$}}{1} {\\<rceil>}{{$\rceil$}}{1} {\\<l>}{{$\ell$}}{1}
        {+}{{\upshape +}}{1} {|}{{\upshape |}}{1} {\\<infinity>}{{$\infty$}}{1} {\\<cc>}{{$\mathfrak{c}$}}{1} {\\<EE>}{{$\mathfrak{E}$}}{1} {\\<CC>}{{$\mathfrak{C}$}}{1}
        {\\<space>}{{\ }}{1}
        {\\<lbrace>}{{$\lbrace\mkern-4.5mu\mid$}}{1} {\\<rbrace>}{{$\mid\mkern-4.5mu\rbrace$}}{1}
        {\\<upharpoonleft>}{{$\upharpoonleft$}}{1} {\\<up>}{{$\uparrow$}}{1}
        {global\_ interpretation}{{\color{blue} global-interpretation}}{1}
        {*of*}{{\color{blue}of}}{1}
        {\\<textand>}{and}{1} {\\<textfor>}{for}{1}
}

\lstnewenvironment{plainisabelle}{
\lstset{language=isabelle, numbers=left, columns=fullflexible, basicstyle=\rmfamily\footnotesize\ttfamily, keywordstyle=\bfseries\upshape    }
}
{}

\newtcblisting{plainisabelle2}{
\lstset{language=isabelle, numbers=left, columns=fullflexible, basicstyle=\rmfamily\footnotesize\ttfamily, keywordstyle=\bfseries\upshape    }

}

%% file: introduction.tex
\section{Introduction}

Speed and correctness of mathematical software, such as the algorithms implemented for the DIMACS implementation challenges, are often seen as a trade-off.
Consider Push-Relabel~\cite{GoldbergTarjanPushRelabel}: it is simple from a high-level perspective, yet an efficient implementation of it needs many low-level optimisations, e.g.\ selection heuristics and relabelling strategies, all of which make it hard to ensure correctness.
In addition to complex, low-level optimisations, correctness of sophisticated solvers is hard to maintain during the years of development that such software usually undergoes, since, with growing complexity, tests will not catch every hidden bug.

Formal verification with interactive theorem provers (ITPs) is nowadays an established way of ensuring correctness of algorithms and their implementations by means of a mathematical proof.
ITPs are computer programs in which axioms and a conjecture are stated in a formal language; a user provides the ITP with relatively high-level steps of a formal proof for the conjecture; then, by invoking automated theorem provers, the ITP tries to generate low-level steps that fill the gaps between the steps provided by the user, thus forming a complete formal proof of the conjecture.
The ITP also checks the entire formal proof against the axioms, thus confirming the soundness of all derivations in the formal proof.
In Isabelle/HOL~\cite{IsabelleHOLRef}, which we use here, that check is performed by a small kernel implementing the inference rules of the logic~\cite{milner1972logic}, so bugs in the large set of tools built around the kernel cannot lead to invalid proofs, but only to the kernel refusing a proof.
Also, the functional fragment of the logic can be extracted to executable code, e.g.\ in Standard ML or Haskell, or even hardware-oriented low-level languages like LLVM, whose correctness follows from the formal proof.
Indeed, ITPs have been used to build software whose correctness is mathematically proven in a machine-checkable way, aka formally verified, e.g.\ an operating system kernel~\cite{klein2009sel4}, a C compiler~\cite{leroy2009formal}, and implementations of a multitude of algorithms~\cite{fdsBook}.

In this work, we use an ITP to implement an efficient solver for the minimum cost flow problem with correctness guarantees.
To build such a solver, there are two methodological options, which were explored in the literature.
The first is to verify the solver in full, including all low-level optimisations (e.g.\ renumbering vertices to improve cache friendliness), which guarantees that its output is correct for every input~\cite{LammichFlows,ScalingIsabelle} and that it would not crash, unless it runs out of memory.
However, the effort this takes is high, to the degree that it would be infeasible for a state-of-the-art min-cost flow solver, even if AI assistance now reduces it.
Also, a fully verified solver is inflexible, since every change to a heuristic or to a data structure requires redoing parts of the proof, and the code exported from a theorem prover is usually slower than a carefully tuned implementation in C++.
The second alternative is certificate checking, where a fast unverified solver returns, in addition to its solution, a certificate of that solution's correctness, and only the checker for those certificates is formally verified~\cite{certifyingAlgorithms,matchingCertIsabelle}.
Since a checker is much simpler than the solver whose output it checks, verifying it is significantly less work.
However, the guarantee obtained this way is only partial: if the check fails/crashes, the program has no correct result to return, i.e.\ correctness is guaranteed only for those inputs on which the solver happens to produce a valid certificate.
Our approach is a hybrid of the two: an unverified solver (henceforth, an \emph{oracle}) returns a solution together with a certificate, a verified checker checks that certificate, and, if the check fails, a verified fallback solver computes a correct result itself, which can be set to start from the zero flow or from the unverified solver's output.
Since the checks practically always pass, the running times of certificate generation in the oracles and the verified certificate checking show that our solver compared to the oracle itself is at scale practically limited to less than $1.75$ times as slow, for the biggest graphs of 91\% of the benchmarked families below 10\%, for 58\% below 5\%, and even below 1\% for 42\% of them. 
This validates our approach, as the standard slowdown for fully verified algorithms is usually an order of magnitude.

Note that the guarantee is nevertheless total, i.e.\ the result is correct for every input, since the fallback covers exactly those inputs for which the certificate is not valid, e.g.\ because of an overflow in the unverified solver.
Accordingly, a bug in the unverified solver or in any of its heuristics can only cost running time, not correctness.
The approach can also be seen as a verified solver that is initialised with the output of an unverified one, and that usually has nothing left to do.
Making the solver faster and making its result correct thereby become effectively orthogonal activities: the unverified solvers/oracles can be tuned, exchanged or extended with new heuristics without affecting any proof, since whatever they return is checked.
To keep verification maintenance low, we verify only what the correctness of the result depends on, i.e.\ the checker and the fallback, and not the optimised C++ code, which performs most of the computation.

The input file, in the format of the DIMACS challenge~\cite{DIMACSFlowChallenge}, is parsed, and a verified program then reduces the problem to the lower bound normalised form, i.e.\ the form in which all lower capacities are zero, on which our earlier Isabelle/HOL development of minimum cost flows is based~\cite{ScalingIsabelle}.
The reduced problem is passed to one of four oracles, which we derived from LEMON~\cite{LEMONlibrary}: the network simplex, cost scaling, capacity scaling and successive shortest paths.
The oracle returns either a flow together with duals that certify its optimality, or a Gale--Hoffman cut that certifies that the problem is infeasible.
A verified checker then checks that certificate, and only if the check fails does the network simplex run as a verified fallback, which restores the invariants that a verified solver needs, e.g.\ strong feasibility of the spanning tree solution, and computes the flow itself.
We alternatively also offer solving the problem with the fully verified network simplex from the beginning, i.e.\ without a call to an oracle for a candidate solution and certificate.
The flow is finally translated back to the original input problem, again by verified code.
The verified parts are exported from Isabelle/HOL to LLVM, while the oracles and adaptors are written in C/C++.
Compilation leads to a single binary.

%% file: background.tex
\section{Background and Methodology}
\subparagraph*{Minimum Cost Flows.}
We work with directed multigraphs, i.e.\ directed graphs allowing for parallel edges between vertices.
For a vertex $x$, we call $\delta^+(x)$ the leaving and $\delta^-(x)$ the entering edges.
A \textit{flow network} consists of a directed graph over edges $\mathcal{E}$ and vertices $\mathcal{V}$, 
a capacity function $u : \mathcal{E} \rightarrow \mathbb{Z}$, and a lower capacity function $l : \mathcal{E} \rightarrow \mathbb{Z}$.
The goal is to find a function, i.e.\ a \textit{flow} $f : \mathcal{E} \rightarrow \mathbb{Z}$ satisfying $l(e) \leq f(e) \leq u(e)$ for any edge $e$. 
The \textit{excess} of a flow $f$ at the vertex $v$, $\text{ex}_f(v)$, is the difference between incoming and outgoing flow: $\text{ex}_f(v) \overset{\text{def}}{=} \sum_{e \in \delta^-(v)} f(e) - \sum_{e \in \delta^+(v)} f(e)$.

We introduce \textit{balances} $b : \mathcal{V} \rightarrow \mathbb{R}$ denoting the amount of flow that should be caught or emitted at every vertex.
In addition, there is a function $c : \mathcal{E} \rightarrow \mathbb{R}$ telling us about the \textit{costs} of sending one unit of flow through an edge. 
A flow $f$'s \textit{total costs} $c(f)$ are $c(f) = \sum_{e \in \mathcal{E}} f(e) \cdot c(e)$.
The set of \textit{feasible flows} is $\lbrace f \, | \, \forall v \in \mathcal{V}.\, -\text{ex}_f(v)   = b ( v)  \wedge \forall e \in \mathcal{E} . \,l(e) \leq f(e) \leq u(e) \rbrace$. 
We aim to find a \textit{minimum cost flow (MCF)}, which is a feasible flow of least total costs~\cite{FordFulkersonFlowsNetworks,OrdenTranshipment}. 

The equivalent problem where $l(e) = 0$ for all edges $e$, to which we can reduce by subtracting $l(e)$ from  $u(e)$ for all $e$ and changing $b(x)$ by $\sum_{e \in \delta^-(x)} l(e) - \sum_{e \in \delta^+(x)} l(e)$ for all vertices $x$, plays a central role in this paper. 
Here, we call this the \textit{lower bound normalised form (LBNF)}.

Algorithms include cycle cancelling~\cite{KleinCycleCancelling}, successive shortest paths (SSP)~\cite{JewellOptimalFlow,BusackerGowenMinCostFlow}, its refinement by capacity scaling (CAS)~\cite{EdmondsKarpScalingFlows}, cost scaling (COS)~\cite{GoldbergTarjanCostScaling}, and the network simplex (NS)~\cite{DantzigTransportationSimplex}.
For example, in C++, these algorithms are supported by LEMON~\cite{LEMONlibrary}, while LEDA~\cite{LEDAbook} and Boost~\cite{BoostGraphLibrary} offer a subset, and Goldberg gave a standalone implementation of COS~\cite{GoldbergCS2} (`CS2').
Beyond the bare algorithms, practical efficiency relies on smart heuristics, both of which Kov\'acs~\cite{KovacsMinCostFlowEval} evaluated using LEMON.
We assume the reader to be somewhat familiar with MCFs and the algorithms; this paragraph is only meant as a refresher.

\subparagraph*{Theorem Proving.}
Modern-day \textit{theorem provers} like Isabelle/HOL~\cite{IsabelleHOLRef}, Lean~\cite{Leanprover} or Rocq~\cite{Coqprover} can be used to implement algorithms, but at the same time they support machine-checked mathematical proofs of the implementation's correctness (`verification').
We have already implemented and verified theory and algorithms for MCFs in LBNF, like Orlin's advanced capacity scaling algorithm~\cite{OrlinScalingFlow}, in Isabelle/HOL~\cite{ScalingIsabelle}.
To ease the verification, we use a refinement approach~\cite{refinementWirth} where we formulate algorithms with abstract data types~\cite{hoareRefinement} to abstract from implementation details.
We have already applied this methodology a couple of times, e.g.\ for graph algorithms like depth-first search~\cite{graphAlgosBook}, for minimum cost flows~\cite{ScalingIsabelle}, and for matroids and greedoids~\cite{MatroidIsabelle}.
After instantiating with concrete data structures, we can export verified code into functional languages like SML or Haskell.
Performance is adversely affected by the absence of $\mathcal{O}(1)$ array access.
We mitigate this with the Isabelle-LLVM framework~\cite{isabelleLLVM} to verify an imperative program in Isabelle/HOL which can be exported to LLVM including proper arrays.
We also use the Isabelle Refinement Framework~\cite{LammichRefinement} and export to imperative SML (see the extended version of this paper~\cite{AbdulazizAmmerMCFOlderVersion}).

\subparagraph*{Certificate Checking.}
An alternative to full program verification is \textit{certificate checking},
where a program returns not only a solution but also information that proves the solution's correctness or optimality, the so-called \textit{certificate}~\cite{certifyingAlgorithms}.
The certificate can be checked quickly (often in linear time) by a simple program.
For graph algorithms, this was implemented by Mehlhorn and Näher in the LEDA library~\cite{mehlhorn98mfcs,LEDAbook}.
In the context of MCF in LBNF, an optimality certificate for a feasible flow $f$ is a function $\pi$ on the vertices (`duals'/`potentials') such that for every edge $e$ going from a vertex $x$ to a vertex $y$ (a) if $f(e) = 0 < u(e)$, then $c(e) + \pi (x) - \pi (y) \geq 0$, (b) if $u(e) > f(e) > 0$, then $c(e) + \pi (x) - \pi (y) = 0$, and (c) if $u(e) = f(e) > 0$, then $c(e) + \pi (x) - \pi (y) \leq 0$.
These are the \textit{complementary slackness conditions (CSl)}.
For infeasibility of an MCF problem in LBNF, the so-called Gale--Hoffman cut can be used: 
if there is a set of vertices $X$ such that $\sum_{x \in X} b(x) \not \in [-\sum _{e \in \Delta^-(X)} u(e); \sum _{e \in \Delta^+(X)} u(e)]$, the MCF problem is infeasible, where we denote the set of edges entering (leaving) $X$ by $\Delta^-(X)$ ($\Delta^+(X)$).
The LEDA library returns certificates alongside the solutions to graph problems.

Due to their simplicity, the verification of certificate checkers is much easier than the verification of a full solver.
This includes e.g.\ checkers for some graph problems~\cite{matchingCertIsabelle}, error bounds in numerics~\cite{verifiedErrorBoundChecker},
policy iteration~\cite{ApproxPolIterIsabelle} and unsolvability of temporal planning~\cite{certificationTemporalPlanningWshop}.

%% file: implementation.tex
\section{Implementation}

\subparagraph*{Architectural Idea.}
Our main problem is a verified program's low empirical speed, where a slowdown within one order of magnitude, e.g.\ by a factor of 9, can still be considered good.
Another issue is that optimisations can substantially complicate invariants, which makes highly optimised programs especially tricky to verify.
Therefore, we keep the amount of verified code that is executed during a typical run of our solver low.
The simplest approach is to use an unverified program to initialise the verified one so that the latter already starts close to the optimum.
One can use the same algorithm for both phases; even the initialisation might already solve the problem, only letting the verified program ensure that there is nothing left to do.
An example is Markov Decision Processes (MDPs)~\cite{ValIterIsabelle}, where the unverified solver's result can be passed on to the verified one without intermediate processing.
Since, unlike MDPs, MCF algorithms have complex invariants that an unverified solver's result might not satisfy (e.g.\ absence of residual cycles with negative costs for SSP or strong feasibility of the spanning tree solution in the case of NS), a verified MCF program cannot be warm-started immediately.
To ensure/restore the invariants, all intermediate processing would have to be verified, which adversely affects the performance of the whole pipeline and should therefore be avoided under the typical control flow.
We call this strategy \textit{verified cleanup}.

Competitive implementations of flow algorithms often make use of duals, which can naturally also be used as certificates, e.g.\ in LEDA~\cite{certifyingAlgorithms,LEDAbook}.
Since the certificate check is one linear scan over the flow values, costs and duals, it is naturally fast in comparison to the actual flow computation, and probably a verified checker would add little relative overhead.
A verified checker employing duals is already implemented for policy iteration~\cite{ApproxPolIterIsabelle}. 

For both verified cleanup and certificate checking, one can obtain a verified program to which the unverified solver is an argument.
For our MCF solver, we need (a) totality, which would be obtained by expensive intermediate processing, but also (b) little verification-induced slowdown, which a fast (although incomplete) safeguard by certificate checking provides.
Because a certificate check usually succeeds, we first give an unverified solver's solution and certificate to a verified checker followed by a verified cleanup in case of failure.

We reuse earlier theory on flows in Isabelle/HOL~\cite{ScalingIsabelle} to verify the checker and the cleanup.
As the earlier developments are based on the LBNF, we (1) first have a verified program to reduce an MCF problem to its LBNF, followed by (2) a collection of unverified certificate-supplying solvers, the so-called \textit{oracles}, (3) a verified checker and (4) a verified cleanup. 
Step (1) uses the strategy of \textit{verified encoding} that was already used to reliably solve temporal planning with a trustworthy model checker~\cite{certificationTemporalPlanningWshop}.

The sandwich architecture of our correct-by-construction MCF solver is, to our knowledge, the first to combine verified encoding, checking and cleanup.
Effectively, it turns every bug affecting correctness into a bug affecting running time.
We use oracles and an input file parser implemented in C/C++ and combine them with verified imperative LLVM code.

\subparagraph*{Oracles.}
Kov\'acs' study~\cite{KovacsMinCostFlowEval} established LEMON~\cite{LEMONlibrary} as the state of the art for MCF solvers, which we therefore took as the starting point for our oracles.
As a first step, we change the NS (as usual, with artificial edges on which we impose a big-M penalty to form an initially strongly feasible spanning tree solution), COS, CAS and SSP from LEMON under LEMON's own default configuration to also give certificates.
Since the certificate-supplying LEDA often performs significantly worse than LEMON~\cite{KovacsMinCostFlowEval} and due to its proprietary nature, which hinders tuning, we decided against reusing the former for our pipeline.
We also disregard the poorly performing cycle-cancelling methods.

As optimality certificates, we return the duals that are maintained by the algorithms anyway, e.g.\ by SSP for the Dijkstra searches~\cite{dijkstra1959note}.
In the case of COS, these are only approximate duals, where $0$ in CSl is replaced with an $\epsilon$ (instantiated as $1/n$), which is still enough to certify optimality in integers.
To avoid slow floating-point and unsound integer divisions, LEMON scales all costs by $\alpha \cdot n$ and continues its main loop until $\epsilon = 1$, where $\alpha$ is the scaling factor.
For COS, the certificate is therefore a pair of scaled approximate duals and the factor $\alpha \cdot n$.

The generation of the Gale--Hoffman cut depends on the algorithm: 
for COS, which searches with Push-Relabel~\cite{GoldbergTarjanPushRelabel,OrlinFlowBook} for an initial feasible circulation, we can infer the cut from the labels that partition the vertices into at least two groups by gaps in the appearing labels.
For SSP and its refinement CAS, a cut is given by the vertices found reachable in the final unsuccessful Dijkstra search.
We run a dedicated BFS on the residual graph of the graph's actual edges only in the case of NS, for which big-M-penalised artificial edges with non-zero flow imply infeasibility.
Note that we take the supply side of the cut as the certificate.

We identify the edges with numbers from $1$ up to $m$.
We have arrays (indexed by edge numbers) to consecutively store the edges' first endpoints, second endpoints, capacities and costs.
Similarly, the vertices are numbered from $1$ up to $n$ and are used to index the balance array.

The default heuristics for all four algorithms, namely NS, COS, CAS and SSP, are those of LEMON, to which we add a few more.
Some work generally irrespective of the algorithm, like the \textit{vertex} and \textit{edge order reversal}.
\textit{Node presolving} removes zero-supply nodes of degrees 0, 1 and 2 and reconstructs the flow and the certifying potential after solving.
\textit{Arc presolving} removes zero-capacity edges and merges parallel edges of equal costs.
We also support the option to divide all costs by their greatest common divisor (GCD) to make overflows less likely.

Specifically for the NS, periodic \textit{vertex reordering} renames all vertices by the preorder given by DFS in NS's spanning tree.
Like many ordering heuristics, it aims to exploit cache locality effects during iterations over the edges, as needed e.g.\ for the potential update after a pivot, which is conducted in the standard threads~\cite{JohnsonNetworkBasicSolutions,GloverAugmentedThreadedIndex}, i.e.\ maintained pointers to the next vertex in the spanning tree's preorder.
We added other pivot rules, for example the \textit{inward most negative (IMN)} pivot rule~\cite{CunninghamNetworkSimplex,GoldfarbAntiStalling} adjusted to finite capacities.

To COS, we add, as proposed by Kov\'acs~\cite{KovacsMinCostFlowEval}, Goldberg's \textit{arc fixing}~\cite{GoldbergCS2}.
We also vary  the scaling parameter $\alpha$ and the path length in partial augment-relabel (PAR). 
The \textit{blocking augment-relabel (BAR)} method works like partial augment-relabel but first drains the current excess vertex before modifying the global update counter and selecting the next vertex.
Recall that partial augment-relabel pushes flow along paths of fixed length~\cite{GoldbergPartialAugmentRelabel}.
It finds them by using a DFS and the residual graph in compressed sparse row (CSR) format.
We added previously unimplemented rules to select vertices for the push, like selection by approximate maximum excess with a lazy binary heap
(i.e.\ the key is the excess value when a vertex is put on the heap: at the beginning of a scaling phase or when its excess becomes positive again),
which is inspired by rules for max-flow push-relabel like largest excess selection~\cite{OrlinFlowBook} or excess scaling~\cite{AhujaOrlinMaxFlow}.
Every two scaling phases of COS, \textit{vertex reordering} takes the order in which a BFS would visit the vertices and uses that to reorder arrays like potentials, excesses, or the CSR to improve the (average) cache locality when searching for a path to push flow.
In COS, it can happen that an optimum flow is found but not recognised, which leads to more phases whose work consists of global potential updates and flow fluctuations.
The division of costs by the GCD is also to reduce the number of those phases.

For SSP and CAS, we can use, apart from the standard binary heap, a radix heap and a hot queue~\cite{CherkasskyPriorityQueues}. 
We can also turn on multi-deficit augmentation, where the Dijkstra search finds several augmenting paths at once, and blocking augmentation, which generalises Dinic's algorithm~\cite{dinicsAlgorithm} to minimum cost flows.
Every few scaling phases, \textit{vertex renumbering} can rebuild the graph representation according to the BFS order, similar to the vertex renumbering in COS.
When Dijkstra looks at a vertex's neighbours, their numerical parameters like potentials are more likely to be stored in the same cache line.

\subparagraph*{Verified Safeguard.}
We implement and verify the verified safeguard in Isabelle/HOL in the so-called nondeterminism monad NRES~\cite{LammichRefinement}, and refine it to LLVM with the Isabelle-LLVM framework~\cite{isabelleLLVM} to obtain verified, executable code.
We verified the safeguard in Imperative HOL with the Refinement Framework~\cite{LammichRefinement} and exported it to SML as an alternative.
We reuse the same main graph format as for the oracles, which is edges and vertices identified with indices in arrays. 
We again have arrays of the edges' first and second endpoints, respectively. 
We serialise the indices to 64-bit integers and the numerical values like costs to infinite-size/arbitrary-precision integers.
To compile the LLVM, we added a backend in C where one bit tags integers as below or above 63 bits.
In the assembly, we have a bit operation followed by a conditional jump where the branch prediction brings us into the branch with standard arithmetic and without extra memory allocation.

The collection of oracles is a functional argument to the verified code, whose correctness proofs only assume the length of the arrays that contain the flow and its potentials or the infeasibility verdict and its cut, respectively.
For the oracles and small auxiliary procedures the cleanup may use, which are in the formal proofs also arguments to the solver, we also assume that the arrays given as arguments remain unchanged.
These are the only unproven yet correctness-critical assumptions in the whole pipeline.
We have an unverified C adaptor between the generated code and the oracles in C/C++ to convert the number formats.
It specifically ensures with simple (and hence unlikely-to-be-wrong) code that the returned flow and potential arrays have the right length.
If instructed to use the oracles, the verified code first reduces to LBNF, calls the oracles, runs the checker and calls the cleanup, if necessary.
The structure of the solver is sketched in Figure~\ref{fig:architecture}, with the details being discussed in the following.

\input{architecture_figure}

The verified checker receives the adaptor's answer and branches on its verdict:
(1) If optimality is claimed, we iterate over the edges and check both feasibility of the flow $f$ and CSl for the flow and the potentials $\pi$.
For COS, we check approximate scaled CSl, e.g.\ $\alpha \cdot n \cdot c(e) + \pi(x) - \pi(y) \geq -1$ if $f(e) = 0 < u(e)$ for an edge going from $x$ to $y$.
Checking the balance constraints is trivial.
(2) If infeasibility is claimed, we iterate over the indicator array encoding the supply side of the cut to compute the total balance.
We accept the certificate if the supply in the cut is greater than the capacity, which is found by a pass over all edges.

If the certificate fails, the verified cleanup is called to find an optimum flow or infer infeasibility.
Depending on the configuration, it may solve the problem anew or build an optimum flow from the candidate flow.
In the latter branch, a trivial step is truncating the flow values to within $0$ and $u(e)$ for every edge $e$.
We now have to use a flow algorithm with reasonably good running time and warm-starting properties.
We could use path augmentation to even out unsatisfied balance constraints.
This method maintains the absence of cycles in the residual graph with negative costs as an invariant, which would first have to be established by cycle cancelling.
According to Kov\'acs~\cite{KovacsMinCostFlowEval}, these two methods show mostly inferior and even the worst performance, respectively.
COS is practically efficient but relies on duals, which cannot be initialised trivially.
Also, the flow can oscillate a lot, and thus it does not make use of the candidate flow's proximity to the optimum (which we expect to hold despite the discovered bug).

The NS is often of similar efficiency and at least no step takes the flow further from the optimum.
For an acyclic flow, i.e.\ a flow whose edges with flow strictly between $0$ and their capacity form no undirected cycle~\cite{KorteVygenOptimisation}, we can initialise NS's spanning tree solution with the big-M method, including the initial potentials, which are found by an exploration of the acyclic flow.
One complication is that the flow must first be made acyclic, which can be done by a DFS-based procedure. 
We expect its cubic worst-case time not to be hit since a flow produced by a combinatorial algorithm would probably still be mostly acyclic despite the bug.
Another reason why we use the NS for the cleanup instead of COS is that no step, not even a step in the initialisation, can move us further from the optimum, which is already close under realistic conditions.

We verify the graph's CSR representation and use that to verify the acyclification of the candidate flow. 
For the potentials, we symbolically compute with pairs where the first component is the number of big Ms in the potential and the second component is the `ordinary' part of the potential.
Although our setup supports infinite-size integers, we should never actually evaluate a big-M expression beyond 63 bits for performance reasons.

As pivot rule, we use a verified implementation of block search with a candidate cache, which is a hybrid between different rules from LEMON.
It is also possible to call an unverified, external pivot rule as auxiliary procedure.
Correctness is not compromised since the eligibility of the edge is checked before use.
Otherwise, the verified pivot rule is applied.
This can be seen as a micro-oracle to provide eligible edges for entering the basis.

Noteworthy is our verification of the classical tree structure that supports the deletion of an edge followed by reconnection of the two components into a new tree.
For iterating over a component, it uses the \textit{thread} (in Section 2.3.3 of TAOCP~1~\cite{KnuthTAOCP1} also called the \textit{preorder sequential representation}), which maintains pointers to the next vertex in the preorder iteration.
Operations changing this tree representation are notoriously hard to implement, let alone to verify. 

Our verified code further provides the functionality to solve the problem completely with the verified network simplex.
Instead of the warm start, we also allow for a cold start from the zero flow, without acyclification and with a trivial big-M initialisation.

Figure~\ref{fig:architecture} shows the full architecture of our sandwich solver. 
We implemented and verified all parts marked in green in Isabelle/HOL and obtained one verified LLVM program that takes a wrapper for the oracles and a wrapper for the external pivot rules as arguments.
The only assumptions made on the oracle and external pivot rules are well-formedness of the results and the non-mutation of the arguments they are given.

%% file: architecture_figure.tex
\begin{figure}[!t]
\centering
\definecolor{archverified}{HTML}{E1F1DA}
\definecolor{archverifiedline}{HTML}{4E9A4E}
\definecolor{archunverified}{HTML}{F5D0CB}
\definecolor{archunverifiedline}{HTML}{C0504D}
\begin{tikzpicture}[
    x=1cm, y=1cm, >=latex,
    font=\footnotesize,
    archbox/.style={draw, line width=0.6pt, rounded corners=2pt, align=center,
      minimum height=0.95cm, inner sep=2pt},
    verified/.style={archbox, fill=archverified, draw=archverifiedline},
    unverified/.style={archbox, fill=archunverified, draw=archunverifiedline},
    flow/.style={->, line width=0.6pt},
    lbl/.style={font=\scriptsize, inner sep=1.5pt},
  ]
  \node[align=center, inner sep=0pt]     (in)   at (0.55, 0)   {problem\\instance};
  \node[verified,   minimum width=1.7cm] (red)  at (2.35, 0)  {verified\\reduction};
  \node[unverified, minimum width=3.0cm] (orc)  at (5.0, 0)   {unverified oracle:\\NS, COS, CAS or SSP};
  \node[verified,   minimum width=1.6cm] (chk)  at (7.7, 0)   {verified\\checker};
  \node[verified,   minimum width=2.3cm] (back) at (10.85, 0) {verified back\\transformation};
  \node[verified,   minimum width=2.2cm] (acy)  at (7.7, -1.75)   {verified\\acyclification};
  \node[verified,   minimum width=2.3cm] (ns)   at (10.85, -1.75) {verified\\network simplex};
  \node[unverified]                      (piv)  at (13.2, -1.75) {external\\pivot rule};

  \draw[flow] (in) -- (red);
  \draw[flow] (red) -- (orc);
  \draw[flow] (orc) -- (chk);
  \draw[flow] (chk) -- node[lbl, above] {accepted} (back);
  \draw[flow] (chk) -- node[lbl, left] {warm start} (acy);
  \draw[flow] (chk.south east) -- node[lbl, above right, pos=0.45] {cold start} (ns.north west);
  \draw[flow] (acy) -- (ns);
  \draw[flow] (ns) -- (back);
  \draw[flow, dashed] (piv) -- (ns);
  \draw[flow] (red.south) -- (2.35, -2.6) -- node[lbl, above, pos=0.3] {fully verified mode} (10.25, -2.6) -- (10.25, -2.225);
\end{tikzpicture}
\caption{Architecture of the solver: verified parts are green, unverified ones are red.
If the checker rejects the certificate, the verified network simplex starts cold, from the zero flow, or warm, from the oracle's flow made acyclic.}
\label{fig:architecture}
\end{figure}
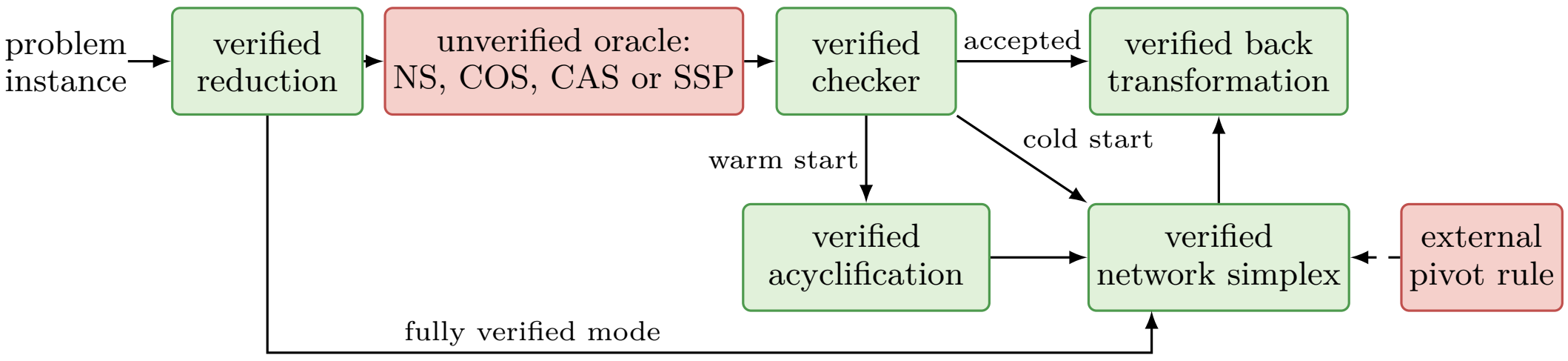

%% file: evaluation.tex
\section{Evaluation}
\subparagraph*{Setup.}
To evaluate the performance of our solver, we use the recommended LEMON as the baseline. 
Details are in \Cref{app:results}.

We compile the C++ oracles with \texttt{gcc -O3}. 
On the other hand, we compile our supplementary C/C++ code, like the runtime for big integers, into LLVM with \texttt{clang}, link it with the verified LLVM, use LLVM's optimiser \texttt{opt -O3}, and generate assembly with \texttt{llc}, which is then linked with the oracles' assembly into one binary.
SML code is compiled with \texttt{mlton}.
We generally measure the time from after parsing the input file until before the printout of the solution (`compute'). 
For our solver, we additionally measure the time consumed by the oracle's actual solve, the certificate generation and the verified code (reduction to LBNF and check), with the remainder being glue between C++ and LLVM like number format conversion.
The timeout during benchmarking is two hours.

\subparagraph*{Cost of Verification.}
We analyse the cost of verification on all core benchmark sets (\Cref{app:results}) on an AMD EPYC 9554 with all data fitting into the RAM.
An extended version of this paper contains benchmark data for more families~\cite{AbdulazizAmmerMCFOlderVersion}.
We configure the solver's oracle to work like the baseline, i.e.\ with the same heuristics.
For the \textit{relative cost of verification (RCV)}, we take a baseline's best compute as the denominator 
and the solver's compute with the same algorithm as oracle as the numerator.
Related is the \textit{oracle's relative cost of verification (ORCV)}, which is the ratio between the solver's total time, which includes e.g.\ certificate generation and the verified check, and the oracle's compute time, which measures its initialisation and main loop.
With the RCV, we compare to the recommended LEMON baseline, whereas the ORCV denotes how the solving time alone is inflated by the measures to enforce correctness.

The RCV roughly follows $\beta + (m \cdot 50\,\mathrm{ns} +  n \cdot 73\,\mathrm{ns}) / T$, where $\beta$ is the ratio between the oracle's and a baseline's compute time, and $T$ is a baseline's compute time. 
$\beta$ is around $1$ because we have the same control flow; the only problem is that we cannot keep the points of measurement in code fully analogous. 
$T$ depends on the best algorithm and the family.
It grows roughly with $c \cdot m^\gamma$ where $\gamma > 1$ if we increase the number of vertices $n$ at fixed density, and (usually)
$\gamma < 1$ if we increase the density at a fixed $n$.
Otherwise, $\gamma$ is family-dependent.
Details about this model and its applications to measurements can be found in an extended version of this paper~\cite{AbdulazizAmmerMCFOlderVersion}.

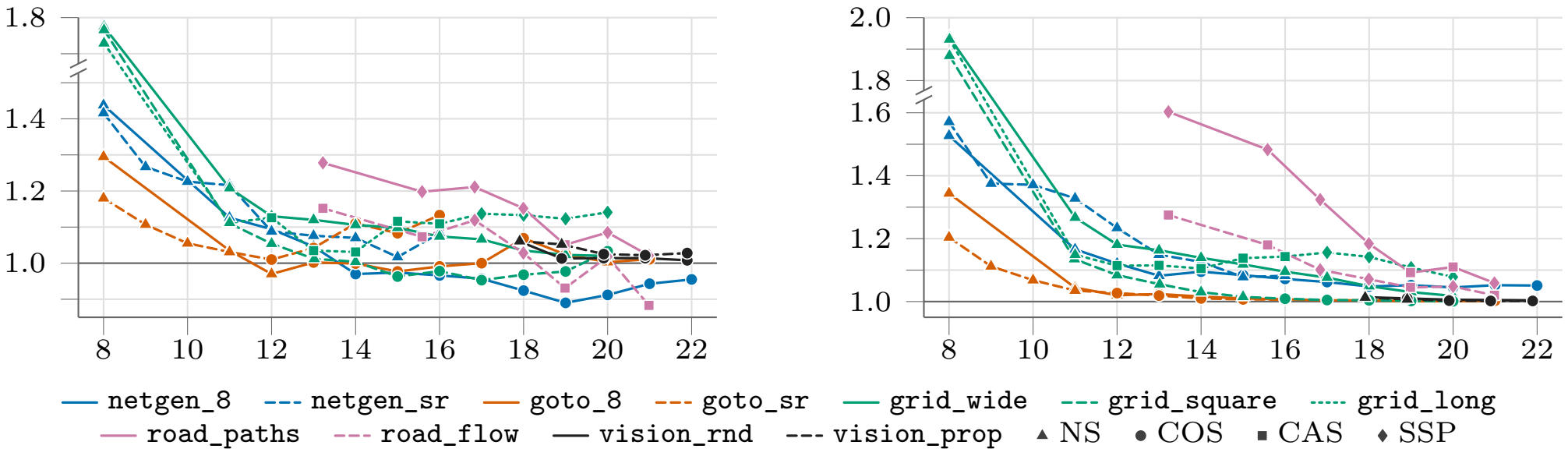
\begin{figure}[t]
\centering
\input{rcv_plot}
\caption{Our solver's time relative to the fastest LEMON algorithm (RCV as comparison to the recommended baseline, left) and to its oracle, a LEMON extended with certificate generation (ORCV as verification-induced overhead over pure oracle, right); $1$ means no overhead.
The x-axes show $\log_2 n$; lines are instance families, marks the fastest algorithm.}
\label{fig:rcv}
\end{figure}

The tables in \Cref{app:results}, visualised in Figure~\ref{fig:rcv} without \texttt{netgen\_deg}, show that the RCV mostly decreases with the size of the graph if the density is fixed, consistent with the model.
The RCV is never worse than $1.8$, on average $1.09$, for $97\%$ of the measured pairs of family and size below $1.5$, for $64\%$ below $1.1$, and for $17\%$, implying that here our solver was faster, below $1$.
At the topmost sizes, the RCV is never worse than $1.28$, for $91\%$ of the families below $1.2$, for $75\%$ below $1.1$, for $66\%$ below $1.05$ and for $16\%$ below $1$.
Sometimes the RCV even drops below $1$, most often for COS.
We think this difference is the reason:
for the global update and price refinement, LEMON uses buckets to group the vertices.
Both scan twice over all buckets in LEMON, whereas our oracle performs one scan per heuristic only up to the maximum bucket index currently used.

Peculiarly, the ratio sometimes starts increasing again a bit, most notably for \texttt{grid\_long} (\Cref{tab:grid_long}).
We are not entirely sure, but the data suggests that the verified code becomes a bit more expensive and that the relative running time of the oracles also increases slightly.

For COS, the verified code is more complex since it has to check scaled approximate optimality which involves multiplication.
For $56\%$ of the pairs of family and graph size, this check is more expensive than the average of the checks following the three other oracles.
On average, the check following COS is $3.8\%$ slower, and $7.7\%$ on the topmost sizes.

Concerning the ORCV, which is the overhead verification effectively adds to the oracles, the data shows the decreasing ratio under increasing $n$ and $m$ quite clearly (Figure~\ref{fig:rcv}).
As for the RCV, the only exception is \texttt{netgen\_deg}, which increases the density for a fixed number of vertices. 
The ORCV is never worse than $1.94$, on average $1.15$, for $91\%$ of the measured pairs of family and size below $1.5$ and for $55\%$ below $1.1$.
At the topmost sizes, the ORCV is never worse than $1.73$, for $91\%$ of the families below $1.1$ and for $58\%$ below $1.05$.
Excluding \texttt{netgen\_deg}, we always achieve an ORCV below $1.1$ and for $63\%$ below $1.05$ at the topmost sizes.

With increasing density, as in \texttt{netgen\_deg}, we do not change the amount of flow to be moved; we rather increase the number of possibilities. 
This might explain the tendency towards slower growth for NS, SSP and COS, which can, together with the linear reduction and checking time, lead to an increasing ORCV and, less clearly, an increasing RCV. 
For CAS, we have superlinear growth, perhaps because of many unsuccessful Dijkstra searches.
For NS, which is the fastest baseline and oracle, we performed a supplementary experiment to somewhat explain the seemingly sublinear time in $m$:
under LEMON's block search with a block size of $\sqrt{m}$, there seems to be an eligible edge in almost every block, leading to a scan of
around $1.2$ blocks until a pivot is made.
We hence have per scan of all edges $\approx \sqrt{m}$ pivots, and the number of those passes over all edges even decreases with rising $m$.
The spanning trees remain far below their maximum possible depth, which keeps the tree, flow and potential maintenance low and linear in $n$.

According to \Cref{app:results}, the verified LLVM takes only a fraction of the running time of the verified SML. 
LLVM's time is at most $35\%$ of SML's time for the same family and size and usually between $15\%$ and $30\%$ of it.
If both the number of vertices and edges increase, the relative overhead of certificate checking and the reduction to the LBNF decreases at scale.
We therefore deem our approach practicable, especially if the verified reduction and check are an LLVM program.
If we assume the oracle to be ten times as fast, the ORCV would still be at most $\approx 1.8$ on the topmost sizes if both the number of vertices and edges increase.
This would be noticeable but well below a slowdown by an order of magnitude.

\subparagraph*{Verified NS and Cleanup.}
We measured the fully verified solver with both the internal, verified pivot rule (VI), and an external pivot rule (LEMON's block search) whose results are checked before pivoting (VE), as documented in \Cref{app:fault}.
Excluding the atypical \texttt{netgen\_deg}, the VI-VE ratio was at most $23$ and on average $2.6$.
There is no uniform trend as to whether the gap closes or widens, but \texttt{netgen\_8} and \texttt{netgen\_sr} show an interesting density effect:
the VI-VE ratio (\Cref{tab:fault:part1,tab:fault:part2}) keeps increasing for \texttt{netgen\_8} (constant density) and plateaus for \texttt{netgen\_sr} (increasing density).
Usually, VE is faster at scale, but for \texttt{grid\_wide} and \texttt{road\_paths} it is roughly twice as slow as VI for the biggest sizes.

The ratio between VE and the NS oracle, which both use the same pivot rule, is, on the biggest sizes where both measurements finished, on average $2.2$ and at most $4.4$ (without \texttt{netgen\_deg}).
We believe this is due to two reasons: (1) in the verified NS, the potentials are not machine integers as in C, but pairs of the coefficient of the big M and the share accrued from the edge costs in the original graph; (2) a different order of edge pricing despite the pivot rules being the same from a high-level perspective.

We measured the running times of the verified NS with external pivoting as warm-start cleanup under synthetic fault injection (\Cref{app:fault}): faulty certificates only (BC), plus under the conditions of edges being faulty with $0.01\%$ (F01) or $1\%$ (F1) probability.
We generally observe that the cleanup becomes faster with a lesser amount of corruption.
Except for \texttt{netgen\_deg}, BC is always faster than VE, with the latter serving as proxy for resolving from scratch.
BC also often grows more slowly than VE.
However, even $0.01\%$ of faulty edges is enough to make the warm start often grow faster and eventually cross over the resolve by VE.
For those cases, the warm-start cleanup is only practical for smaller instances.
The only exceptions where, at a fault probability of $0.01\%$, the warm start is measured faster and grows more slowly than resolving are \texttt{grid\_long}, \texttt{road\_paths} and \texttt{road\_flow}.
For $1\%$ of corruption, which simulates an extremely buggy solver, the cleanup usually takes much longer, e.g.\ up to two orders of magnitude at scale for \texttt{grid\_wide}, than a verified resolve from scratch.
For \texttt{grid\_long}, the most cleanup-friendly family, the cleanup even scaled for $1\%$ fault probability.
Cleanup after BC is usually faster than the NS oracle.
For \texttt{vision\_prop}, the cleanup is faster for both BC and F01; for \texttt{grid\_long} and \texttt{vision\_rnd}, cleanup after all three fault types is faster than the oracle at scale, after BC even by up to an order of magnitude.
Without \texttt{netgen\_deg}, BC (F01, F1) had on average an ORCV of $5.97$ ($12.3$, $23.2$), for the biggest sizes an average ORCV of $9.13$ ($20.8$, $64.8$), and for the biggest sizes a maximum ORCV of $37.9$ ($64.8$, $156$).

\subparagraph*{Heuristics.} 
We evaluate the heuristics on the best two algorithms for every family.
Due to limited availability of compute, this was done on another machine, an AMD EPYC 7343 with all data fitting into the RAM, where every heuristic is compared with our solver's default settings on the same machine.
The comparison metric is the running time of the initialisation plus the main loop in the oracles.
We also take those heuristics with a significant positive effect and evaluate their combination.
Details are given in \Cref{app:heuristics}.

We implemented a large number of heuristics and, as expected, the effect is most often inconclusively small or even adverse.
The IMN pivot rule is a very clear loss.
COS's BAR with approximate max-selection is a loss.
No meaningful effect is observed for the order reversals and the presolving steps.
Multi-deficit augmentation also remains silent, whereas the Dinic-like blocking flow for SSP and CAS is a heavy loss.
Contrary to Kov\'acs' conjecture~\cite{KovacsMinCostFlowEval}, arc fixing is mostly harmful, with only a few weakly positive effects (\Cref{tab:heur:goto_sr:cos,tab:heur:grid_wide:cos}).

For a few heuristics, however, we have more decisive results.
Using a radix heap for SSP's and CAS's Dijkstra can make the oracle 20\%, in rare cases even 40\%, faster (\Cref{tab:heur:goto_8:cas,tab:heur:grid_long:cas,tab:heur:grid_long:ssp,tab:heur:grid_square:cas,tab:heur:road_paths:cas,tab:heur:road_paths:ssp,tab:heur:road_flow:cas,tab:heur:road_flow:ssp}), in contrast to the standard binary heap and the hot queue~\cite{CherkasskyPriorityQueues}.
We think the radix heap's advantage is the fast append to a bucket, but it is strongest on single-source single-target instances.
Probably, the number of nodes to check before reaching a target is larger there, which leads to more heap operations and increases the heap's leverage.
One may compare instances with one source and target (\Cref{tab:heur:grid_long:cas,tab:heur:grid_long:ssp,tab:heur:grid_square:cas,tab:heur:goto_8:cas}) with instances with several sources and targets (\Cref{tab:heur:road_paths:cas,tab:heur:road_paths:ssp,tab:heur:road_flow:cas,tab:heur:road_flow:ssp}).

Turning the arc mixing heuristic off for NS shows a benefit for dense graphs (\Cref{tab:heur:netgen_sr:ns,tab:heur:netgen_lo_sr:ns,tab:heur:goto_sr:ns}) and is also beneficial for the vision instances (\Cref{tab:heur:vision_rnd:ns,tab:heur:vision_prop:ns,tab:heur:vision_inv:ns}), but it harms sparse grid graphs with low degrees (\Cref{tab:heur:grid_square:ns,tab:heur:grid_wide:ns}).
As a partial explanation, we note that the latter have high order-locality in the input files, which is probably bad for pivot quality.
Source and sink are far apart, requiring `global' pivots.
For vision, we also have high locality, which exploits the cache, but sources and sinks are close, which could make the pivot less important.

For COS's path length in PAR, we also evaluate lengths $2$ and $8$, where LEMON's default length is $4$. 
Shorter paths tend to be better for dense instances (\Cref{tab:heur:goto_sr:cos,tab:heur:netgen_lo_sr:cos,tab:heur:netgen_sr:cos,tab:heur:gridgen_sr:cos}), whereas longer ones seem to benefit sparser ones (\Cref{tab:heur:netgen_8:cos,tab:heur:netgen_lo_8:cos,tab:heur:goto_8:cos,tab:heur:gridgen_8:cos,tab:heur:grid_square:cos}), although the evidence is not uniform (\Cref{tab:heur:grid_wide:cos,tab:heur:vision_rnd:cos,tab:heur:vision_inv:cos}).

Concerning the stacking of heuristics, we observe that we have the best composition for SSP, CAS and NS, where the beneficial heuristics touch independent mechanisms (\Cref{tab:heur:road_paths:cas,tab:heur:road_paths:ssp,tab:heur:road_flow:cas,tab:heur:road_flow:ssp,tab:heur:vision_rnd:ns,tab:heur:vision_prop:ns}).

%% file: rcv_plot.tex
\begingroup\centering%
\definecolor{rcvnetgen}{HTML}{0072B2}%
\definecolor{rcvgoto}{HTML}{D55E00}%
\definecolor{rcvgrid}{HTML}{009E73}%
\definecolor{rcvroad}{HTML}{CC79A7}%
\definecolor{rcvvision}{HTML}{222222}%
\pgfplotsset{
  rcv family/.style 2 args={color=#1, #2, line width=0.6pt, line cap=round, forget plot,
    scatter, point meta=explicit symbolic,
    mark options={solid, fill=#1, draw=white, line width=0.3pt}},
  rcv axis/.style={
    width=0.5\textwidth, height=117.33pt, log basis x=2,
    xmin=169, xmax=6357376,
    xtick={256,1024,4096,16384,65536,262144,1048576,4194304},
    xticklabels={8,10,12,14,16,18,20,22}, xticklabel style={inner ysep=1pt},
    major tick length=0.15cm, tick label style={font=\scriptsize},
    axis x line*=bottom, axis y line*=left,
    axis line style={black!60}, tick style={black!60}, tick align=outside,
    y axis line style={draw=none},
    xmajorgrids, ymajorgrids, grid style={black!12},
    scatter/classes={NS={rcv mark NS}, COS={rcv mark COS}, CAS={rcv mark CAS}, SSP={rcv mark SSP}}},
}%
\tikzset{
  rcv mark NS/.style={mark=triangle*, mark size=1.9pt},
  rcv mark COS/.style={mark=*, mark size=1.45pt},
  rcv mark CAS/.style={mark=square*, mark size=1.25pt},
  rcv mark SSP/.style={mark=diamond*, mark size=1.9pt},
}%
\begin{tikzpicture}
\begin{axis}[
  xmode=log, rcv axis, name=rcvaxis,
  y coord trafo/.code={\pgfmathparse{#1 - 0.59819*min(max(#1 - 1.5, 0), 0.2)}},
  y coord inv trafo/.code={\pgfmathparse{#1 + 1.48876*min(max(#1 - 1.5, 0), 0.08036)}},
  ymin=0.85, ymax=1.8,
  ytick={0.9,1.0,1.1,1.2,1.3,1.4,1.5,1.7,1.8},
  yticklabels={,1.0,,1.2,,1.4,,,1.8},
]
\draw[black!60, line width=0.4pt] ({rel axis cs:0,0}|-{axis cs:256,1}) -- ({rel axis cs:1,0}|-{axis cs:256,1});
\addplot[rcv family={rcvnetgen}{solid}] coordinates {(256,1.438) [NS] (2048,1.126) [NS] (4096,1.094) [NS] (8192,1.046) [NS] (16384,0.970) [COS] (32768,0.974) [COS] (65536,0.966) [COS] (131072,0.957) [COS] (262144,0.924) [COS] (524288,0.890) [COS] (1048576,0.912) [COS] (2097152,0.943) [COS] (4194304,0.955) [COS]};
\addplot[rcv family={rcvnetgen}{dash pattern=on 2.2pt off 1.3pt}] coordinates {(256,1.416) [NS] (512,1.267) [NS] (1024,1.226) [NS] (2048,1.216) [NS] (4096,1.088) [NS] (8192,1.076) [NS] (16384,1.070) [NS] (32768,1.017) [NS] (65536,1.083) [NS]};
\addplot[rcv family={rcvgoto}{solid}] coordinates {(256,1.295) [NS] (2048,1.035) [NS] (4096,0.970) [NS] (8192,1.002) [COS] (16384,0.999) [COS] (32768,0.977) [COS] (65536,0.991) [COS] (131072,1.000) [COS] (262144,1.069) [COS] (524288,1.024) [COS] (1048576,1.003) [NS] (2097152,1.011) [COS]};
\addplot[rcv family={rcvgoto}{dash pattern=on 2.2pt off 1.3pt}] coordinates {(256,1.180) [NS] (512,1.107) [NS] (1024,1.055) [NS] (2048,1.031) [NS] (4096,1.010) [COS] (8192,1.042) [COS] (16384,1.110) [COS] (32768,1.083) [COS] (65536,1.133) [COS]};
\addplot[rcv family={rcvgrid}{solid}] coordinates {(258,1.775) [NS] (2050,1.208) [NS] (4098,1.130) [NS] (8194,1.120) [NS] (16386,1.106) [NS] (32770,1.098) [NS] (65538,1.074) [NS] (131074,1.066) [NS] (262146,1.035) [NS] (524290,1.023) [NS] (1048578,1.020) [NS]};
\addplot[rcv family={rcvgrid}{dash pattern=on 2.2pt off 1.3pt}] coordinates {(258,1.766) [NS] (2027,1.111) [NS] (4098,1.054) [NS] (8283,1.012) [NS] (16386,1.004) [NS] (32763,0.963) [COS] (65538,0.978) [COS] (131046,0.953) [COS] (262146,0.968) [COS] (524178,0.977) [COS] (1048578,1.033) [COS]};
\addplot[rcv family={rcvgrid}{dash pattern=on 0.7pt off 1.1pt}] coordinates {(258,1.729) [NS] (2050,1.112) [NS] (4098,1.126) [CAS] (8194,1.035) [CAS] (16386,1.031) [CAS] (32770,1.116) [CAS] (65538,1.109) [CAS] (131074,1.137) [SSP] (262146,1.133) [SSP] (524290,1.123) [SSP] (1048578,1.141) [SSP]};
\addplot[rcv family={rcvroad}{solid}] coordinates {(9559,1.278) [SSP] (49109,1.198) [SSP] (116920,1.211) [SSP] (261155,1.152) [SSP] (519157,1.051) [CAS] (1048506,1.085) [SSP] (2073870,1.021) [SSP]};
\addplot[rcv family={rcvroad}{dash pattern=on 2.2pt off 1.3pt}] coordinates {(9559,1.152) [CAS] (49109,1.073) [CAS] (116920,1.119) [SSP] (261155,1.028) [SSP] (519157,0.931) [CAS] (1048506,1.018) [SSP] (2073870,0.883) [CAS]};
\addplot[rcv family={rcvvision}{solid}] coordinates {(245762,1.060) [NS] (491522,1.013) [COS] (983042,1.014) [COS] (1949698,1.014) [COS] (3899394,1.008) [COS]};
\addplot[rcv family={rcvvision}{dash pattern=on 2.2pt off 1.3pt}] coordinates {(245762,1.061) [NS] (491522,1.052) [NS] (983042,1.025) [COS] (1949698,1.022) [COS] (3899394,1.028) [COS]};
\coordinate (rcvaxisbreak) at ({rel axis cs:0,0}|-{axis cs:256,1.6});
\end{axis}
\begin{axis}[
  xmode=log, rcv axis, name=orcvaxis,
  y coord trafo/.code={\pgfmathparse{#1 - 0.51501*min(max(#1 - 1.61, 0), 0.19)}},
  y coord inv trafo/.code={\pgfmathparse{#1 + 1.06191*min(max(#1 - 1.61, 0), 0.09215)}},
  ymin=0.95, ymax=2.0,
  ytick={1.0,1.1,1.2,1.3,1.4,1.5,1.6,1.8,1.9,2.0},
  yticklabels={1.0,,1.2,,1.4,,1.6,1.8,,2.0},
  at={(rcvaxis.south east)}, anchor=south west, xshift=50pt,
]
\draw[black!60, line width=0.4pt] ({rel axis cs:0,0}|-{axis cs:256,1}) -- ({rel axis cs:1,0}|-{axis cs:256,1});
\addplot[rcv family={rcvnetgen}{solid}] coordinates {(256,1.527) [NS] (2048,1.166) [NS] (4096,1.121) [NS] (8192,1.082) [NS] (16384,1.095) [COS] (32768,1.084) [COS] (65536,1.072) [COS] (131072,1.062) [COS] (262144,1.048) [COS] (524288,1.052) [COS] (1048576,1.045) [COS] (2097152,1.052) [COS] (4194304,1.051) [COS]};
\addplot[rcv family={rcvnetgen}{dash pattern=on 2.2pt off 1.3pt}] coordinates {(256,1.571) [NS] (512,1.375) [NS] (1024,1.371) [NS] (2048,1.328) [NS] (4096,1.234) [NS] (8192,1.149) [NS] (16384,1.126) [NS] (32768,1.078) [NS] (65536,1.082) [NS]};
\addplot[rcv family={rcvgoto}{solid}] coordinates {(256,1.344) [NS] (2048,1.044) [NS] (4096,1.020) [NS] (8192,1.024) [COS] (16384,1.016) [COS] (32768,1.010) [COS] (65536,1.007) [COS] (131072,1.004) [COS] (262144,1.004) [COS] (524288,1.001) [COS] (1048576,1.001) [COS] (2097152,1.003) [COS]};
\addplot[rcv family={rcvgoto}{dash pattern=on 2.2pt off 1.3pt}] coordinates {(256,1.204) [NS] (512,1.112) [NS] (1024,1.068) [NS] (2048,1.035) [NS] (4096,1.027) [COS] (8192,1.019) [COS] (16384,1.010) [COS] (32768,1.007) [COS] (65536,1.006) [COS]};
\addplot[rcv family={rcvgrid}{solid}] coordinates {(258,1.938) [NS] (2050,1.267) [NS] (4098,1.181) [NS] (8194,1.163) [NS] (16386,1.139) [NS] (32770,1.118) [NS] (65538,1.095) [NS] (131074,1.076) [NS] (262146,1.049) [NS] (524290,1.030) [NS] (1048578,1.018) [NS]};
\addplot[rcv family={rcvgrid}{dash pattern=on 2.2pt off 1.3pt}] coordinates {(258,1.879) [NS] (2027,1.135) [NS] (4098,1.084) [NS] (8283,1.055) [NS] (16386,1.030) [NS] (32763,1.015) [NS] (65538,1.009) [COS] (131046,1.005) [COS] (262146,1.004) [COS] (524178,1.002) [COS] (1048578,1.001) [COS]};
\addplot[rcv family={rcvgrid}{dash pattern=on 0.7pt off 1.1pt}] coordinates {(258,1.931) [NS] (2050,1.149) [NS] (4098,1.114) [CAS] (8194,1.115) [CAS] (16386,1.105) [CAS] (32770,1.138) [CAS] (65538,1.143) [CAS] (131074,1.156) [SSP] (262146,1.142) [SSP] (524290,1.108) [SSP] (1048578,1.078) [SSP]};
\addplot[rcv family={rcvroad}{solid}] coordinates {(9559,1.603) [SSP] (49109,1.483) [SSP] (116920,1.324) [SSP] (261155,1.184) [SSP] (519157,1.092) [CAS] (1048506,1.110) [CAS] (2073870,1.059) [SSP]};
\addplot[rcv family={rcvroad}{dash pattern=on 2.2pt off 1.3pt}] coordinates {(9559,1.275) [CAS] (49109,1.180) [CAS] (116920,1.101) [SSP] (261155,1.071) [SSP] (519157,1.045) [CAS] (1048506,1.048) [SSP] (2073870,1.020) [CAS]};
\addplot[rcv family={rcvvision}{solid}] coordinates {(245762,1.014) [NS] (491522,1.010) [COS] (983042,1.006) [COS] (1949698,1.005) [COS] (3899394,1.004) [COS]};
\addplot[rcv family={rcvvision}{dash pattern=on 2.2pt off 1.3pt}] coordinates {(245762,1.013) [NS] (491522,1.007) [NS] (983042,1.003) [COS] (1949698,1.002) [COS] (3899394,1.002) [COS]};
\coordinate (orcvaxisbreak) at ({rel axis cs:0,0}|-{axis cs:256,1.705});
\end{axis}
\draw[black!60, line width=0.4pt] (rcvaxis.south west) -- ([yshift=-1.1pt]rcvaxisbreak) ([yshift=1.1pt]rcvaxisbreak) -- (rcvaxis.north west);
\draw[black!60, line width=0.4pt] ([shift={(-2pt,-2.1pt)}]rcvaxisbreak) -- ([shift={(2pt,-0.1pt)}]rcvaxisbreak) ([shift={(-2pt,0.1pt)}]rcvaxisbreak) -- ([shift={(2pt,2.1pt)}]rcvaxisbreak);
\draw[black!60, line width=0.4pt] (orcvaxis.south west) -- ([yshift=-1.1pt]orcvaxisbreak) ([yshift=1.1pt]orcvaxisbreak) -- (orcvaxis.north west);
\draw[black!60, line width=0.4pt] ([shift={(-2pt,-2.1pt)}]orcvaxisbreak) -- ([shift={(2pt,-0.1pt)}]orcvaxisbreak) ([shift={(-2pt,0.1pt)}]orcvaxisbreak) -- ([shift={(2pt,2.1pt)}]orcvaxisbreak);
\end{tikzpicture}%
\par\nointerlineskip\vspace{7pt}%
\newcommand{\rcvfamily}[3]{\mbox{\tikz[baseline=-0.5ex]{\draw[color=#1, #2, line width=0.6pt, line cap=round] (0,0) -- (0.2925cm,0);}\hspace{0.3em}\texttt{#3}}}%
\newcommand{\rcvalgorithm}[1]{\mbox{\tikz[baseline=-0.5ex]{\path plot[only marks, rcv mark #1, mark options={fill=black!75, draw=white, line width=0.3pt}] coordinates {(0,0)};}\hspace{0.3em}#1}}%
{\scriptsize%
\rcvfamily{rcvnetgen}{solid}{netgen\_8}\nobreak\hspace{1em}%
\rcvfamily{rcvnetgen}{dash pattern=on 2.2pt off 1.3pt}{netgen\_sr}\hspace{1em}%
\rcvfamily{rcvgoto}{solid}{goto\_8}\nobreak\hspace{1em}%
\rcvfamily{rcvgoto}{dash pattern=on 2.2pt off 1.3pt}{goto\_sr}\hspace{1em}%
\rcvfamily{rcvgrid}{solid}{grid\_wide}\nobreak\hspace{1em}%
\rcvfamily{rcvgrid}{dash pattern=on 2.2pt off 1.3pt}{grid\_square}\nobreak\hspace{1em}%
\rcvfamily{rcvgrid}{dash pattern=on 0.7pt off 1.1pt}{grid\_long}\hspace{1em}%
\rcvfamily{rcvroad}{solid}{road\_paths}\nobreak\hspace{1em}%
\rcvfamily{rcvroad}{dash pattern=on 2.2pt off 1.3pt}{road\_flow}\hspace{1em}%
\rcvfamily{rcvvision}{solid}{vision\_rnd}\nobreak\hspace{1em}%
\rcvfamily{rcvvision}{dash pattern=on 2.2pt off 1.3pt}{vision\_prop}\hspace{1em}%
\rcvalgorithm{NS}\nobreak\hspace{1em}%
\rcvalgorithm{COS}\nobreak\hspace{1em}%
\rcvalgorithm{CAS}\nobreak\hspace{1em}%
\rcvalgorithm{SSP}%
\par}%
\endgroup

%% file: discussion.tex
\section{Discussion}

This work is still ongoing, and what we present is a proof of concept: with careful engineering, a solver whose result is guaranteed to be correct can be almost as fast as an unverified one, although achieving parity on all instance families still requires work.
The core of the approach is that the speed of the unverified solver and the guarantee given by the verified safeguard are orthogonal to each other.
Accordingly, the architecture almost encourages experiments where new heuristics can be added and the oracles can be exchanged completely without affecting the correctness of the result.
The approach as it stands works wherever certificates can easily be generated and checked efficiently.
Maximum flows and unweighted general matching satisfy both conditions, and general matching additionally allows warm-starting without heavy preprocessing, whereas for weighted general matching warm-starting is harder.

\subparagraph*{AI usage.}
We have used generative AI to assist with developing the formal proofs, programming the unverified C++ oracles, and design plus implementation of the experiments.
The whole development was carried out with three Claude Code subscriptions, two at 100 dollars a month and one at 20 dollars a month.

\subparagraph*{Literature review.}
The general idea of combining an unverified solver with a verified certificate checker is not new, and our approach is a variant of it.
A similar approach was used for variants of the policy and value iteration algorithms for solving MDPs~\cite{ValIterIsabelle,ApproxPolIterIsabelle} as well as for automated planning algorithms~\cite{certificationTemporalPlanningWshop,verifiedSATPlan}.
An earlier similar approach combined a fast inexact solver for linear programs with an exact repairer~\cite{certifyingLPsMehlhorn}.
To our knowledge, the combination of verified encoding, certificate checking and verified cleanup in one pipeline, and its application to minimum cost flows, is new.

\subparagraph*{Future work.}
Minimum cost flows are only the starting point, and we expect the approach to apply to many of the problems that are of interest to the DIMACS challenges, as long as a reasonable certificate exists, which usually requires some form of duality.
Flows are a good first target in this respect, since their certificates are classical and easy to interpret and since they allow warm starts%
, whereas for matching, in particular general weighted matching, the certificates are mathematically known but harder to interpret, and a warm start is not always available.
Nevertheless, the warm start for minimum cost flows needs improvements and a clearer analysis of up to which fault rate it is practicable.
Further extensions we intend to pursue are AI-designed and -implemented oracles and their heuristic improvements, plus the AI-driven development of heuristics for specific problem families.

Until very recently, the verification of a program in a language not native to the theorem prover was not so practical, and code export, i.e.\ the rule-based translation from the code in the theorem prover's language into a target language (SML and LLVM in our case), was preferred.
In November 2026, the Signal messenger's security was verified at the machine-code level with extensive use of LLMs~\cite{AlphaProofCodeSignal}.
Since in Isabelle/HOL there is tooling for verifying LLVM with powerful automation, compiling the code for complex and optimised graph algorithms first to LLVM, verifying that intermediate code, and compiling it further for the target machine seems feasible.

%% file: appendix.tex
\input{appendix_macros}\section{The Cost of Verification}\label{app:results}
LEMON's balance semantics are different to the ones that we assume here.
If the balances sum up to $0$, both semantics are identical, but LEMON would still change the graph to reach the equality semantics.
Since our LEMON-based oracles skip LEMON's preprocessing, we compare our solver with both raw LEMON and a modified one also skipping preprocessing.
We first measured the SML version of our solver and the corresponding data can be found in the extended version of this paper~\cite{AbdulazizAmmerMCFOlderVersion}.
Due to a compiler change, the baselines also had to be remeasured when we benchmarked the LLVM version of our solver, and because of a shortage of compute, we only ran the baseline that was fastest during benchmarking of the SML version~\cite{AbdulazizAmmerMCFOlderVersion}.
What was run is indicated with a superscript P (pure) or M (modified).

We report measurements in tables per graph family with one row per size for each of NS, COS, CAS and SSP.
We usually ran the five prescribed instances~\cite{DIMACSFlowChallengeInstances} and took the mean. 
All times are \textit{compute times}, i.e.\ we measure everything after parsing and before output, so I/O is excluded from measurement.
Every time is printed with the digits that were recorded, rounded to at most three decimals.
Ratios are computed before rounding.
A \textendash{} cell was not attempted after a did-not-finish (\textsc{dnf}) at a smaller size.
We sometimes skip smaller sizes in order to keep the tables focused on big graphs and how the running times scale.

We compare against two baselines.
\textit{Pure} is a mostly unmodified run of LEMON, while \textit{Adapted} is a version of LEMON that we modified in a way one could expect from a reasonable programmer, so that we ensure a fair comparison.
For each baseline, \textit{BTotal} is its entire compute time and \textit{Binit$+$Bloop} is the time spent in the initialisation and in the main loop of the algorithm.
For each pair of family and size, the smallest of the eight baseline \textit{BTotal} times is bold.

The \textit{Verified pipeline} columns break our solver's compute time down into the initialisation and main loop of the oracle (\textit{Oracle}), certificate generation (\textit{Cert.})\ and the verified parts, i.e.\ reduction and certificate check (\textit{Check}); \textit{Total} is the solver's entire compute time.
\textit{LLVM/SML} compares the verified LLVM to the analogous code in SML~\cite{AbdulazizAmmerMCFOlderVersion} by dividing \textit{Check} by the running time of the verified SML for this size and oracle.
A \textendash{} in this column means that the SML version was not run.

Finally, \textit{RCV} is the candidate relative cost of verification discussed in the evaluation section, i.e., for one size and algorithm, the solver's total time divided by the better baseline total time for the same size and algorithm.
A value below $1$ means that our solver was faster than both baselines.
For the fastest baseline, this number, i.e.\ the actual RCV, is boxed.
Two numbers follow the RCV in parentheses.
The first, \textit{RCV SML}, is the RCV of the SML version~\cite{AbdulazizAmmerMCFOlderVersion} on the same size-algorithm pair.
The second, \textit{ORCV}, is the oracle's relative cost of verification, i.e.\ our solver's \textit{Total} divided by \textit{Oracle}, which captures what verification adds to the oracle run (reduction, certificate generation and check).
This is boxed for the fastest oracle for this graph size, i.e.\ the actual ORCV.

\tableneed{150pt}
\input{baselines_solver_comparison/result_lists_llvm_latex/netgen_8}
\input{baselines_solver_comparison/result_lists_llvm_latex/netgen_sr}
\input{baselines_solver_comparison/result_lists_llvm_latex/netgen_deg}
\input{baselines_solver_comparison/result_lists_llvm_latex/goto_8}
\input{baselines_solver_comparison/result_lists_llvm_latex/goto_sr}
\input{baselines_solver_comparison/result_lists_llvm_latex/grid_wide}
\input{baselines_solver_comparison/result_lists_llvm_latex/grid_square}
\input{baselines_solver_comparison/result_lists_llvm_latex/grid_long}
\input{baselines_solver_comparison/result_lists_llvm_latex/road_paths}
\input{baselines_solver_comparison/result_lists_llvm_latex/road_flow}
\input{baselines_solver_comparison/result_lists_llvm_latex/vision_rnd}
\input{baselines_solver_comparison/result_lists_llvm_latex/vision_prop}

%% file: appendix_macros.tex
\NewDocumentCommand{\tablefont}{}{\scriptsize}%
\newcommand{\texttablesetup}{\tablefont\setlength{\tabcolsep}{4pt}}
\newcommand{\fulltablesize}{\fontsize{6}{7.2}\selectfont}
\newcommand{\fullsupsize}{\fontsize{4.5}{4.5}\selectfont}%
\NewDocumentCommand{\fulltablefont}{}{\fulltablesize}
\newcommand{\fullsupfont}{\fullsupsize}
\newskip\fulltablecolsep   \fulltablecolsep=2.7pt plus 1filll minus 0.5pt%
\newskip\fulltablegroupsep \fulltablegroupsep=3.9pt plus 2filll minus 0.7pt%
\newskip\fulltableratiosep \fulltableratiosep=3.8pt%
\newcommand{\fulltablesetup}{\fulltablefont\setlength{\tabcolsep}{0pt}}
\newcommand{\widetablesetup}{\renewcommand{\fulltablesize}{\footnotesize}%
  \renewcommand{\fullsupsize}{\fontsize{6}{6}\selectfont}%
  \fulltableratiosep=4.2pt \fulltablesetup}%
\newcommand{\fullhead}[1]{\makebox[0pt]{#1}}%
\newcommand{\fullsup}[1]{\raisebox{0.42em}[0pt][0pt]{\fullsupfont#1}}%
\newcommand{\fullboxout}{1.1pt}
\newcommand{\fullbox}[1]{\smash{\setlength{\fboxsep}{\dimexpr\fullboxout-\fboxrule\relax}%
  \hspace{-\fullboxout}\fbox{#1}\hspace{-\fullboxout}}}
\newcommand{\fullplaced}[4]{\setbox0\hbox{#1}\makebox[\wd0][r]{#3}\setbox0\hbox{#2}\makebox[\wd0][l]{#4}}
\newlength{\fullvariantgap}\setlength{\fullvariantgap}{0.5pt}%
\NewDocumentCommand{\fullvariant}{m}{\rlap{\hspace{\fullvariantgap}\fullsup{#1}}}
\NewDocumentCommand{\fullvariantplace}{}{\setbox0\hbox{\fullsupfont M}%
  \hspace{\dimexpr\fullvariantgap+\wd0\relax}}
\newlength{\fullratiowd}
\newlength{\fullpairend}
\newcommand{\fullpair}[2]{(\makebox[\fullratiowd][r]{#1},\hspace{2.9pt}%
  \makebox[\fullratiowd][r]{#2}\makebox[\fullpairend][l]{\hspace{1.3pt})}}
\newcommand{\fullmark}[1]{\hfill#1\hfill\null}
\newlength{\fullmergedgap}\setlength{\fullmergedgap}{4.5pt}
\newdimen\fullmergedwd
\NewDocumentCommand{\fullmergedmarks}{m}{%
  \settowidth{\fullmergedwd}{\textsc{dnf}/\textendash}\setbox4\hbox{#1}%
  \ifdim\wd4>\fullmergedwd \fullmergedsize{#1}\fullmergedsize{#1}\fi
  #1}
\NewDocumentCommand{\fullmergedsize}{m}{%
  \fontsize{\the\dimexpr\csname f@size\endcsname pt*\fullmergedwd/\wd4\relax}%
    {\baselineskip}\selectfont\setbox4\hbox{#1}}
\NewDocumentCommand{\fullmergedalg}{mm}{%
  \makebox[0pt][l]{#1\hspace{\fullmergedgap}\fullmergedmarks{#2}}}
\NewDocumentCommand{\fullmerged}{m}{\makebox[0pt]{\fullmergedmarks{#1}}}
\NewDocumentCommand{\fullmergedfit}{mmm}{\setbox0\hbox{#1}\setbox2\hbox{\fullmergedmarks{#3}}%
  \dimen0=\ifdim\wd2>\wd0 \dimexpr\wd2-\wd0\relax\else 0pt\fi
  \makebox[0pt]{\if l#2\kern\dimen0 \fi\box2\if r#2\kern\dimen0 \fi}}
\newcommand{\fullbracketdrop}{2.5pt}
\newcommand{\fullbracketend}{\smash{\vrule width\cmidrulewidth height\cmidrulewidth
  depth\fullbracketdrop}}
\newcommand{\fullbracket}[1]{\multispan{#1}\fullbracketend
  \leaders\hrule height\cmidrulewidth\hfill\fullbracketend}
\newcommand{\fullbrackets}[2]{\multispan{#1}&#2\cr\noalign{\vskip\belowrulesep}}
\newlength{\fullpairshift}\setlength{\fullpairshift}{1.2pt}
\newcommand{\fullpairhead}[5][0pt]{%
  \setbox0\hbox{\begin{tabular}{@{}>{\fulltablefont}c%
      @{\fulltablefont\phantom{,}\hspace{2.9pt}}>{\fulltablefont}c@{}}
    \makebox[\fullratiowd]{#2}&\kern\fullpairshift\makebox[\fullratiowd]{#4}\kern-\fullpairshift\\[#1]
    \makebox[\fullratiowd]{#3\rlap{,}}&\kern\fullpairshift\makebox[\fullratiowd]{#5}\kern-\fullpairshift
    \end{tabular}}%
  \setbox2\hbox{#4}\setbox6\hbox{#5}%
  \ifdim\wd6>\wd2 \setbox2\box6 \fi
  \dimen0=\dimexpr(\wd2-\fullratiowd)/2+\fullpairshift+0.5pt\relax \ifdim\dimen0<0pt \dimen0=0pt \fi
  \dimen2=\dimexpr\dp0-\dp\strutbox\relax%
  \dimen4=\wd0
  \setbox4\hbox{$\left(\box0\kern\dimen0\right)$}%
  \dimen6=\dimexpr(\wd4-\dimen4-\dimen0)/2\relax%
  \global\fullpairend=\dimexpr\dimen0+\dimen6\relax
  \setbox2\hbox{(}%
  \makebox[\dimexpr\wd4-\dimen6+\wd2\relax][r]{\raisebox{\dimen2}[0pt][0pt]{\box4}}}
\newskip\heuristiccolsep   \heuristiccolsep=3pt plus 1fil minus 0.8pt%
\newskip\heuristicgroupsep \heuristicgroupsep=6pt plus 2fil minus 2pt%
\newcommand{\heuristictablesetup}{\tablefont\setlength{\tabcolsep}{0pt}}
\newcommand{\heuristicrule}[1]{\noalign{\vskip\aboverulesep}%
  \multispan{#1}\leaders\hrule height\lightrulewidth\hfill\cr
  \noalign{\nobreak\vskip\belowrulesep}}
\newcount\heuristicgroups%
\newcount\heuristicshown%
\newcount\heuristicgroup
\newdimen\heuristicwd
\newcommand{\heuristichead}[2]{\ifnum#1>\heuristicgroups \global\heuristicgroups=#1 \fi
  \ifnum#1=\heuristicshown #2\else\makebox[0pt]{#2}\fi}
\newcommand{\heuristicgap}[1]{\glueexpr\heuristiccolsep
  +\ifcsname heuristicpad#1\endcsname\csname heuristicpad#1\endcsname\else 0pt\fi\relax}
\newcommand{\heuristicfit}[3]{%
  \global\heuristicgroups=0 \heuristicshown=0
  \setbox0\hbox{\begin{tabular}{#1}#2#3\end{tabular}}\heuristicwd=\wd0
  \heuristicgroup=0
  \loop\ifnum\heuristicgroup<\heuristicgroups
    \advance\heuristicgroup 1 \heuristicshown=\heuristicgroup
    \setbox0\hbox{\begin{tabular}{#1}#2#3\end{tabular}}%
    \expandafter\edef\csname heuristicpad\the\heuristicgroup\endcsname
      {\the\dimexpr(\wd0-\heuristicwd)/2\relax}%
    \heuristicwd=\wd0
  \repeat
  \heuristicshown=0 }
\newdimen\heuristicfill
\newcommand{\heuristictabular}[4]{\heuristictablesetup\heuristicfit{#2}{#3}{#4}%
  \begin{tabular*}{#1}[t]{#2}#3#4\noalign{\vskip\heuristicfill}\bottomrule\end{tabular*}}
\newcounter{subtablecounter}
\crefalias{subtablecounter}{table}
\let\subtablerefstepcounter\refstepcounter
\newcommand{\subtablelabel}{\subtablerefstepcounter{subtablecounter}%
  {\sffamily\bfseries Subtable~\thesubtablecounter}}
\newcommand{\subtableinset}{2pt}
\newcommand{\subtablecaption}[3]{{\fboxsep=0pt\colorbox{oasicsLightGray}{\parbox[t]{#1}{%
  \tablefont\upshape\leftskip=\subtableinset\rightskip=\leftskip
  \subtablestrut\subtablelabel\ #2\label{#3}\strut}}}}
\newcommand{\subtablestrut}{\rule{0pt}{\dimexpr\ht\strutbox+\dp\strutbox\relax}}
\newcommand{\subtablerow}[1]{{\tablefont\raisebox{0pt}[\ht\strutbox]{#1}}}
\newcommand{\heuristictoprule}{\specialrule{\heavyrulewidth}{0pt}{\dp\strutbox}}
\newtoks\heuristiccells
\newcommand{\heuristiccollect}[1]{\global\heuristiccells=\expandafter{\the\heuristiccells#1}}
\newenvironment{heuristictables}
  {\par\global\heuristiccells={}}
  {\par\tablefont\LTpre=0pt
   \setcounter{subtablecounter}{\value{table}}%
   \begin{longtable}{@{}l@{}}\heuristictoprule\endhead\the\heuristiccells\end{longtable}%
   \setcounter{table}{\value{subtablecounter}}}
\newcommand{\heuristiccell}[1]{\raisebox{\depth}{#1}}
\newcommand{\heuristictable}[5]{\heuristiccollect{\heuristicrows{#1}{#2}{#3}{#4}{#5}}}
\newcommand{\heuristicrows}[5]{\subtablerow{\subtablecaption{\textwidth}{#1}{#2}}\\*
  \heuristiccell{\heuristictabular{\textwidth}{#3}{#4}{#5}}\\}
\newcommand{\heuristicbarsep}{4pt}
\newlength{\heuristichalf}
\setlength{\heuristichalf}{\dimexpr0.5\textwidth-\heuristicbarsep-0.5\lightrulewidth\relax}
\newdimen\heuristicdiff%
\newdimen\heuristicdepth%
\newcommand{\heuristicbar}[1]{#1\vrule width\lightrulewidth\relax#1}%
\newcommand{\subtablefill}{{\color{oasicsLightGray}\vrule width\heuristicbarsep\relax}}
\newcommand{\heuristicjoint}{%
  \rlap{\vrule width\heuristicbarsep height0pt depth\heavyrulewidth}%
  \vrule width\heuristicbarsep height-\dimexpr\heuristicdepth-\heavyrulewidth\relax
         depth\heuristicdepth\relax}
\newcommand{\heuristicpair}[2]{\heuristiccollect{\heuristicpairrows}%
  \begingroup
  \renewcommand{\heuristictable}[5]{\heuristiccollect{{{##1}{##2}{##3}{##4}{##5}}}}#1#2%
  \endgroup}
\newcommand{\heuristicpairrows}[2]{%
  \subtablerow{\heuristicpaircaption#1\heuristicbar{\subtablefill}\heuristicpaircaption#2}\\*
  \heuristiccell{%
    \setbox0\hbox{\heuristicpairtable#1}\setbox2\hbox{\heuristicpairtable#2}%
    \heuristicdiff=\dimexpr\dp0-\dp2\relax
    \heuristicdepth=\ifdim\heuristicdiff<0pt \dp2 \else\dp0 \fi
    {\ifdim\heuristicdiff<0pt \heuristicfill=-\heuristicdiff \fi\heuristicpairtable#1}%
    \heuristicbar{\heuristicjoint}%
    {\ifdim\heuristicdiff>0pt \heuristicfill=\heuristicdiff \fi\heuristicpairtable#2}}\\}
\newcommand{\heuristicpaircaption}[5]{\subtablecaption{\heuristichalf}{#1}{#2}}
\newcommand{\heuristicpairtable}[5]{\heuristictabular{\heuristichalf}{#3}{#4}{#5}}
\newskip\faultcolsep   \faultcolsep=1.5pt%
\newskip\faultgroupsep \faultgroupsep=3.5pt plus 1filll minus 0.5pt%
\newcommand{\faulttablesetup}{\tablefont\setlength{\tabcolsep}{0pt}}
\newcommand{\faultoverbc}[1]{\textcolor{red}{#1}}
\newcommand{\faultoverf}[1]{\textcolor{blue}{#1}}
\newcommand{\tableneed}[1]{\par\ifdim\dimexpr\pagegoal-\pagetotal\relax<\dimexpr#1\relax\newpage\fi}

%% file: baselines_solver_comparison/result_lists_llvm_latex/netgen_8.tex
{\widetablesetup\setlength{\LTcapwidth}{\textwidth}\settowidth{\fullratiowd}{0.000}\sisetup{mode=text}
\begin{longtable}{@{}>{\fulltablefont}l@{\extracolsep{\fulltablegroupsep}}>{\fulltablefont}l@{\extracolsep{\fulltablegroupsep}}>{\fulltablefont}S[table-format=4.3{\fullvariantplace}]@{\extracolsep{\fulltablecolsep}}>{\fulltablefont}S[table-format=4.3]@{\extracolsep{\fulltablegroupsep}}>{\fulltablefont}S[table-format=4.3]@{\extracolsep{\fulltablecolsep}}>{\fulltablefont}S[table-format=2.3]@{\extracolsep{\fulltablecolsep}}>{\fulltablefont}S[table-format=4.3]@{\extracolsep{\fulltablecolsep}}>{\fulltablefont}S[table-format=4.3]@{\extracolsep{\fulltablegroupsep}}>{\fulltablefont}S[table-format=1.3]@{\extracolsep{\fulltablegroupsep}}>{\fulltablefont}S[table-format=1.3]@{\extracolsep{\fulltableratiosep}}>{\fulltablefont}r@{}}
  \caption{Family \texttt{netgen\_8}: number of nodes increasing for fixed density $m = 8n$.}
  \label{tab:netgen_8}\\
    \toprule
    \fullbrackets{2}{\fullbracket{2}&\fullbracket{4}}
    & & & {\fullhead{Binit}} & & {\fullhead{Cert.}} & {\fullhead{Check}} & & {\fullhead{LLVM}} & & \\
    Instance & Alg. & {\fullhead{BTotal}\fullvariantplace} & {\fullhead{+Bloop}} & {\fullhead{Oracle}} & {\fullhead{[ms]}} & {\fullhead{[ms]}} & {\fullhead{Total}} & {\fullhead{/SML}} & {\fullhead{RCV}} & \fullpairhead{RCV}{SML}{}{ORCV} \\
    \midrule
  \endfirsthead
  \textit{n}\,=\,2\fullsup{8} & NS & {\fullplaced{0000}{.000}{\bfseries 0}{{\bfseries .452}\fullvariant{P}}\fullvariantplace} & 0.411 & 0.425 & 0.016 & 0.045 & 0.649 & 0.273 & \multicolumn{1}{>{\fulltablefont}r}{\fullbox{1.438}} & \fullpair{1.729}{\fullbox{1.527}} \\*
  \textit{m}\,=\,2\fullsup{11} & COS & {\fullplaced{0000}{.000}{1}{.219\fullvariant{P}}\fullvariantplace} & 1.089 & 1.076 & 0.027 & 0.045 & 1.355 & 0.241 & 1.112 & \fullpair{1.270}{1.259} \\*
  times in ms & CAS & {\fullplaced{0000}{.000}{7}{.913\fullvariant{P}}\fullvariantplace} & 7.815 & 8.041 & 0.032 & 0.046 & 8.342 & 0.282 & 1.054 & \fullpair{1.011}{1.037} \\*
   & SSP & {\fullplaced{0000}{.000}{3}{.494\fullvariant{P}}\fullvariantplace} & 3.397 & 3.556 & 0.026 & 0.044 & 3.840 & 0.270 & 1.099 & \fullpair{1.056}{1.080} \\
  \midrule
  \textit{n}\,=\,2\fullsup{11} & NS & {\fullplaced{0000}{.000}{\bfseries 6}{{\bfseries .429}\fullvariant{P}}\fullvariantplace} & 6.096 & 6.211 & 0.095 & 0.221 & 7.239 & 0.147 & \multicolumn{1}{>{\fulltablefont}r}{\fullbox{1.126}} & \fullpair{1.324}{\fullbox{1.166}} \\*
  \textit{m}\,=\,2\fullsup{14} & COS & {\fullplaced{0000}{.000}{12}{.210\fullvariant{P}}\fullvariantplace} & 11.108 & 10.846 & 0.223 & 0.224 & 12.329 & 0.138 & 1.010 & \fullpair{1.141}{1.137} \\*
  times in ms & CAS & {\fullplaced{0000}{.000}{470}{.91\fullvariant{M}}\fullvariantplace} & 469.48 & 472.05 & 0.238 & 0.239 & 473.70 & 0.156 & 1.006 & \fullpair{0.975}{1.003} \\*
   & SSP & {\fullplaced{0000}{.000}{134}{.76\fullvariant{P}}\fullvariantplace} & 133.91 & 139.96 & 0.217 & 0.237 & 141.56 & 0.156 & 1.051 & \fullpair{0.999}{1.011} \\
\bottomrule
\end{longtable}}

%% file: baselines_solver_comparison/result_lists_llvm_latex/netgen_sr.tex
{\widetablesetup\setlength{\LTcapwidth}{\textwidth}\settowidth{\fullratiowd}{0.000}\sisetup{mode=text}
\begin{longtable}{@{}>{\fulltablefont}l@{\extracolsep{\fulltablegroupsep}}>{\fulltablefont}l@{\extracolsep{\fulltablegroupsep}}>{\fulltablefont}S[table-format=4.3{\fullvariantplace}]@{\extracolsep{\fulltablecolsep}}>{\fulltablefont}S[table-format=4.3]@{\extracolsep{\fulltablegroupsep}}>{\fulltablefont}S[table-format=4.3]@{\extracolsep{\fulltablecolsep}}>{\fulltablefont}S[table-format=2.3]@{\extracolsep{\fulltablecolsep}}>{\fulltablefont}S[table-format=3.3]@{\extracolsep{\fulltablecolsep}}>{\fulltablefont}S[table-format=4.3]@{\extracolsep{\fulltablegroupsep}}>{\fulltablefont}S[table-format=1.3]@{\extracolsep{\fulltablegroupsep}}>{\fulltablefont}S[table-format=1.3]@{\extracolsep{\fulltableratiosep}}>{\fulltablefont}r@{}}
  \caption{Family \texttt{netgen\_sr}: number of nodes increasing for density $m = n^{1.5}$.}
  \label{tab:netgen_sr}\\
    \toprule
    \fullbrackets{2}{\fullbracket{2}&\fullbracket{4}}
    & & & {\fullhead{Binit}} & & {\fullhead{Cert.}} & {\fullhead{Check}} & & {\fullhead{LLVM}} & & \\
    Instance & Alg. & {\fullhead{BTotal}\fullvariantplace} & {\fullhead{+Bloop}} & {\fullhead{Oracle}} & {\fullhead{[ms]}} & {\fullhead{[ms]}} & {\fullhead{Total}} & {\fullhead{/SML}} & {\fullhead{RCV}} & \fullpairhead{RCV}{SML}{}{ORCV} \\
    \midrule
  \endfirsthead
  \textit{n}\,=\,2\fullsup{8} & NS & {\fullplaced{0000}{.000}{\bfseries 0}{{\bfseries .604}\fullvariant{P}}\fullvariantplace} & 0.526 & 0.545 & 0.022 & 0.080 & 0.856 & 0.284 & \multicolumn{1}{>{\fulltablefont}r}{\fullbox{1.416}} & \fullpair{1.862}{\fullbox{1.571}} \\*
  \textit{m}\,=\,2\fullsup{12} & COS & {\fullplaced{0000}{.000}{1}{.646\fullvariant{P}}\fullvariantplace} & 1.415 & 1.402 & 0.038 & 0.088 & 1.820 & 0.268 & 1.106 & \fullpair{1.335}{1.298} \\*
  times in ms & CAS & {\fullplaced{0000}{.000}{19}{.889\fullvariant{P}}\fullvariantplace} & 19.714 & 20.211 & 0.045 & 0.080 & 20.661 & 0.282 & 1.039 & \fullpair{0.983}{1.022} \\*
   & SSP & {\fullplaced{0000}{.000}{5}{.005\fullvariant{P}}\fullvariantplace} & 4.826 & 5.078 & 0.037 & 0.080 & 5.521 & 0.280 & 1.103 & \fullpair{1.059}{1.087} \\
  \midrule
  \textit{n}\,=\,2\fullsup{9} & NS & {\fullplaced{0000}{.000}{\bfseries 1}{{\bfseries .946}\fullvariant{P}}\fullvariantplace} & 1.739 & 1.794 & 0.049 & 0.179 & 2.467 & 0.171 & \multicolumn{1}{>{\fulltablefont}r}{\fullbox{1.267}} & \fullpair{1.722}{\fullbox{1.375}} \\*
  \textit{m}\,=\,\num{11585} & COS & {\fullplaced{0000}{.000}{5}{.233\fullvariant{P}}\fullvariantplace} & 4.575 & 4.568 & 0.095 & 0.181 & 5.561 & 0.156 & 1.063 & \fullpair{1.270}{1.217} \\*
  times in ms & CAS & {\fullplaced{0000}{.000}{173}{.41\fullvariant{P}}\fullvariantplace} & 172.91 & 175.01 & 0.094 & 0.181 & 176.07 & 0.170 & 1.015 & \fullpair{0.960}{1.006} \\*
   & SSP & {\fullplaced{0000}{.000}{26}{.985\fullvariant{P}}\fullvariantplace} & 26.481 & 27.675 & 0.083 & 0.176 & 28.721 & 0.170 & 1.064 & \fullpair{1.013}{1.038} \\
\bottomrule
\end{longtable}}

%% file: baselines_solver_comparison/result_lists_llvm_latex/netgen_deg.tex
{\widetablesetup\setlength{\LTcapwidth}{\textwidth}\settowidth{\fullratiowd}{0.000}\sisetup{mode=text}
\begin{longtable}{@{}>{\fulltablefont}l@{\extracolsep{\fulltablegroupsep}}>{\fulltablefont}l@{\extracolsep{\fulltablegroupsep}}>{\fulltablefont}S[table-format=3.3{\fullvariantplace}]@{\extracolsep{\fulltablecolsep}}>{\fulltablefont}S[table-format=3.3]@{\extracolsep{\fulltablegroupsep}}>{\fulltablefont}S[table-format=3.3]@{\extracolsep{\fulltablecolsep}}>{\fulltablefont}S[table-format=2.3]@{\extracolsep{\fulltablecolsep}}>{\fulltablefont}S[table-format=3.3]@{\extracolsep{\fulltablecolsep}}>{\fulltablefont}S[table-format=3.3]@{\extracolsep{\fulltablegroupsep}}>{\fulltablefont}S[table-format=1.3]@{\extracolsep{\fulltablegroupsep}}>{\fulltablefont}S[table-format=1.3]@{\extracolsep{\fulltableratiosep}}>{\fulltablefont}r@{}}
  \caption{Family \texttt{netgen\_deg}: increasing density for fixed $n = 4096$.  $i \approx \log_2(\frac{m}{n})$.}
  \label{tab:netgen_deg}\\
    \toprule
    \fullbrackets{2}{\fullbracket{2}&\fullbracket{4}}
    & & & {\fullhead{Binit}} & & {\fullhead{Cert.}} & {\fullhead{Check}} & & {\fullhead{LLVM}} & & \\
    Instance & Alg. & {\fullhead{BTotal}\fullvariantplace} & {\fullhead{+Bloop}} & {\fullhead{Oracle}} & {\fullhead{[ms]}} & {\fullhead{[ms]}} & {\fullhead{Total}} & {\fullhead{/SML}} & {\fullhead{RCV}} & \fullpairhead{RCV}{SML}{}{ORCV} \\
    \midrule
  \endfirsthead
  \textit{i}\,=\,1 & NS & {\fullplaced{000}{.000}{\bfseries 8}{{\bfseries .062}\fullvariant{P}}\fullvariantplace} & 7.810 & 7.664 & 0.068 & 0.171 & 8.399 & 0.263 & \multicolumn{1}{>{\fulltablefont}r}{\fullbox{1.042}} & \fullpair{1.125}{\fullbox{1.096}} \\*
  \textit{n}\,=\,2\fullsup{12} & COS & {\fullplaced{000}{.000}{21}{.617\fullvariant{M}}\fullvariantplace} & 20.659 & 20.195 & 0.151 & 0.161 & 21.180 & 0.231 & 0.980 & \fullpair{0.983}{1.049} \\*
  \textit{m}\,=\,2\fullsup{13} & CAS & {\fullplaced{000}{.000}{103}{.29\fullvariant{M}}\fullvariantplace} & 102.49 & 102.08 & 0.108 & 0.184 & 103.11 & 0.273 & 0.998 & \fullpair{1.018}{1.010} \\*
  times in ms & SSP & {\fullplaced{000}{.000}{122}{.68\fullvariant{M}}\fullvariantplace} & 121.90 & 122.87 & 0.108 & 0.189 & 123.91 & 0.280 & 1.010 & \fullpair{1.024}{1.008} \\
  \midrule
  \textit{i}\,=\,2 & NS & {\fullplaced{000}{.000}{\bfseries 10}{{\bfseries .995}\fullvariant{P}}\fullvariantplace} & 10.600 & 10.757 & 0.112 & 0.262 & 11.888 & 0.163 & \multicolumn{1}{>{\fulltablefont}r}{\fullbox{1.081}} & \fullpair{1.245}{\fullbox{1.105}} \\*
  \textit{n}\,=\,2\fullsup{12} & COS & {\fullplaced{000}{.000}{20}{.607\fullvariant{M}}\fullvariantplace} & 18.833 & 18.683 & 0.280 & 0.240 & 20.320 & 0.140 & 0.986 & \fullpair{1.045}{1.088} \\*
  \textit{m}\,=\,2\fullsup{14} & CAS & {\fullplaced{000}{.000}{282}{.67\fullvariant{M}}\fullvariantplace} & 281.14 & 284.43 & 0.243 & 0.281 & 286.19 & 0.174 & 1.012 & \fullpair{1.016}{1.006} \\*
  times in ms & SSP & {\fullplaced{000}{.000}{209}{.12\fullvariant{M}}\fullvariantplace} & 207.59 & 210.97 & 0.236 & 0.273 & 212.71 & 0.167 & 1.017 & \fullpair{1.015}{1.008} \\
\bottomrule
\end{longtable}}

%% file: baselines_solver_comparison/result_lists_llvm_latex/goto_8.tex
{\widetablesetup\setlength{\LTcapwidth}{\textwidth}\settowidth{\fullratiowd}{0.000}\sisetup{mode=text}
\begin{longtable}{@{}>{\fulltablefont}l@{\extracolsep{\fulltablegroupsep}}>{\fulltablefont}l@{\extracolsep{\fulltablegroupsep}}>{\fulltablefont}S[table-format=4.3{\fullvariantplace}]@{\extracolsep{\fulltablecolsep}}>{\fulltablefont}S[table-format=4.3]@{\extracolsep{\fulltablegroupsep}}>{\fulltablefont}S[table-format=4.3]@{\extracolsep{\fulltablecolsep}}>{\fulltablefont}S[table-format=2.3]@{\extracolsep{\fulltablecolsep}}>{\fulltablefont}S[table-format=3.3]@{\extracolsep{\fulltablecolsep}}>{\fulltablefont}S[table-format=4.3]@{\extracolsep{\fulltablegroupsep}}>{\fulltablefont}S[table-format=1.3]@{\extracolsep{\fulltablegroupsep}}>{\fulltablefont}S[table-format=1.3]@{\extracolsep{\fulltableratiosep}}>{\fulltablefont}r@{}}
  \caption{Family \texttt{goto\_8}: increasing number of nodes for density $m = 8n$.}
  \label{tab:goto_8}\\
    \toprule
    \fullbrackets{2}{\fullbracket{2}&\fullbracket{4}}
    & & & {\fullhead{Binit}} & & {\fullhead{Cert.}} & {\fullhead{Check}} & & {\fullhead{LLVM}} & & \\
    Instance & Alg. & {\fullhead{BTotal}\fullvariantplace} & {\fullhead{+Bloop}} & {\fullhead{Oracle}} & {\fullhead{[ms]}} & {\fullhead{[ms]}} & {\fullhead{Total}} & {\fullhead{/SML}} & {\fullhead{RCV}} & \fullpairhead{RCV}{SML}{}{ORCV} \\
    \midrule
  \endfirsthead
  \textit{n}\,=\,2\fullsup{8} & NS & {\fullplaced{0000}{.000}{\bfseries 0}{{\bfseries .652}\fullvariant{P}}\fullvariantplace} & 0.611 & 0.628 & 0.017 & 0.043 & 0.844 & 0.246 & \multicolumn{1}{>{\fulltablefont}r}{\fullbox{1.295}} & \fullpair{1.560}{\fullbox{1.344}} \\*
  \textit{m}\,=\,2\fullsup{11} & COS & {\fullplaced{0000}{.000}{2}{.827\fullvariant{P}}\fullvariantplace} & 2.710 & 2.685 & 0.030 & 0.043 & 2.963 & 0.231 & 1.048 & \fullpair{1.101}{1.104} \\*
  times in ms & CAS & {\fullplaced{0000}{.000}{5}{.248\fullvariant{P}}\fullvariantplace} & 5.165 & 5.393 & 0.027 & 0.044 & 5.668 & 0.249 & 1.080 & \fullpair{1.044}{1.051} \\*
   & SSP & {\fullplaced{0000}{.000}{31}{.777\fullvariant{P}}\fullvariantplace} & 31.691 & 33.481 & 0.051 & 0.045 & 33.786 & 0.265 & 1.063 & \fullpair{0.981}{1.009} \\
  \midrule
  \textit{n}\,=\,2\fullsup{11} & NS & {\fullplaced{0000}{.000}{\bfseries 0}{{\bfseries .023}\fullvariant{P}}\fullvariantplace} & 0.022 & 0.022 & 0.102 & 0.207 & 0.023 & 0.132 & \multicolumn{1}{>{\fulltablefont}r}{\fullbox{1.035}} & \fullpair{1.108}{\fullbox{1.044}} \\*
  \textit{m}\,=\,2\fullsup{14} & COS & {\fullplaced{0000}{.000}{0}{.040\fullvariant{M}}\fullvariantplace} & 0.039 & 0.039 & 0.275 & 0.220 & 0.040 & 0.136 & 1.008 & \fullpair{1.031}{1.039} \\*
  times in s & CAS & {\fullplaced{0000}{.000}{0}{.134\fullvariant{M}}\fullvariantplace} & 0.132 & 0.132 & 0.257 & 0.226 & 0.134 & 0.144 & 1.002 & \fullpair{1.005}{1.012} \\*
   & SSP & {\fullplaced{0000}{.000}{3}{.723\fullvariant{M}}\fullvariantplace} & 3.722 & 3.684 & 0.265 & 0.224 & 3.685 & 0.145 & 0.990 & \fullpair{0.987}{1.000} \\
\bottomrule
\end{longtable}}

%% file: baselines_solver_comparison/result_lists_llvm_latex/goto_sr.tex
{\widetablesetup\setlength{\LTcapwidth}{\textwidth}\settowidth{\fullratiowd}{0.000}\sisetup{mode=text}
\begin{longtable}{@{}>{\fulltablefont}l@{\extracolsep{\fulltablegroupsep}}>{\fulltablefont}l@{\extracolsep{\fulltablegroupsep}}>{\fulltablefont}S[table-format=4.3{\fullvariantplace}]@{\extracolsep{\fulltablecolsep}}>{\fulltablefont}S[table-format=4.3]@{\extracolsep{\fulltablegroupsep}}>{\fulltablefont}S[table-format=4.3]@{\extracolsep{\fulltablecolsep}}>{\fulltablefont}S[table-format=2.3]@{\extracolsep{\fulltablecolsep}}>{\fulltablefont}S[table-format=3.3]@{\extracolsep{\fulltablecolsep}}>{\fulltablefont}S[table-format=4.3]@{\extracolsep{\fulltablegroupsep}}>{\fulltablefont}S[table-format=1.3]@{\extracolsep{\fulltablegroupsep}}>{\fulltablefont}S[table-format=1.3]@{\extracolsep{\fulltableratiosep}}>{\fulltablefont}r@{}}
  \caption{Family \texttt{goto\_sr}: increasing number of nodes for density $m = n^{1.5}$.}
  \label{tab:goto_sr}\\
    \toprule
    \fullbrackets{2}{\fullbracket{2}&\fullbracket{4}}
    & & & {\fullhead{Binit}} & & {\fullhead{Cert.}} & {\fullhead{Check}} & & {\fullhead{LLVM}} & & \\
    Instance & Alg. & {\fullhead{BTotal}\fullvariantplace} & {\fullhead{+Bloop}} & {\fullhead{Oracle}} & {\fullhead{[ms]}} & {\fullhead{[ms]}} & {\fullhead{Total}} & {\fullhead{/SML}} & {\fullhead{RCV}} & \fullpairhead{RCV}{SML}{}{ORCV} \\
    \midrule
  \endfirsthead
  \textit{n}\,=\,2\fullsup{8} & NS & {\fullplaced{0000}{.000}{\bfseries 1}{{\bfseries .591}\fullvariant{P}}\fullvariantplace} & 1.512 & 1.560 & 0.022 & 0.082 & 1.878 & 0.261 & \multicolumn{1}{>{\fulltablefont}r}{\fullbox{1.180}} & \fullpair{1.400}{\fullbox{1.204}} \\*
  \textit{m}\,=\,2\fullsup{12} & COS & {\fullplaced{0000}{.000}{5}{.444\fullvariant{P}}\fullvariantplace} & 5.227 & 5.238 & 0.049 & 0.079 & 5.667 & 0.245 & 1.041 & \fullpair{1.101}{1.082} \\*
  times in ms & CAS & {\fullplaced{0000}{.000}{21}{.133\fullvariant{P}}\fullvariantplace} & 20.979 & 21.840 & 0.044 & 0.082 & 22.267 & 0.271 & 1.054 & \fullpair{0.990}{1.020} \\*
   & SSP & {\fullplaced{0000}{.000}{118}{.48\fullvariant{P}}\fullvariantplace} & 118.32 & 125.77 & 0.093 & 0.087 & 126.26 & 0.282 & 1.066 & \fullpair{0.963}{1.004} \\
  \midrule
  \textit{n}\,=\,2\fullsup{9} & NS & {\fullplaced{0000}{.000}{\bfseries 0}{{\bfseries .006}\fullvariant{P}}\fullvariantplace} & 0.006 & 0.006 & 0.050 & 0.182 & 0.007 & 0.164 & \multicolumn{1}{>{\fulltablefont}r}{\fullbox{1.107}} & \fullpair{1.284}{\fullbox{1.112}} \\*
  \textit{m}\,=\,\num{11585} & COS & {\fullplaced{0000}{.000}{0}{.019\fullvariant{P}}\fullvariantplace} & 0.018 & 0.018 & 0.101 & 0.179 & 0.019 & 0.157 & 1.008 & \fullpair{1.100}{1.054} \\*
  times in s & CAS & {\fullplaced{0000}{.000}{0}{.118\fullvariant{P}}\fullvariantplace} & 0.118 & 0.125 & 0.098 & 0.187 & 0.126 & 0.170 & 1.067 & \fullpair{0.978}{1.008} \\*
   & SSP & {\fullplaced{0000}{.000}{1}{.094\fullvariant{P}}\fullvariantplace} & 1.093 & 1.156 & 0.115 & 0.188 & 1.157 & 0.170 & 1.058 & \fullpair{0.950}{1.001} \\
\bottomrule
\end{longtable}}

%% file: baselines_solver_comparison/result_lists_llvm_latex/grid_wide.tex
{\widetablesetup\setlength{\LTcapwidth}{\textwidth}\settowidth{\fullratiowd}{0.000}\sisetup{mode=text}
\begin{longtable}{@{}>{\fulltablefont}l@{\extracolsep{\fulltablegroupsep}}>{\fulltablefont}l@{\extracolsep{\fulltablegroupsep}}>{\fulltablefont}S[table-format=4.3{\fullvariantplace}]@{\extracolsep{\fulltablecolsep}}>{\fulltablefont}S[table-format=4.3]@{\extracolsep{\fulltablegroupsep}}>{\fulltablefont}S[table-format=4.3]@{\extracolsep{\fulltablecolsep}}>{\fulltablefont}S[table-format=1.3]@{\extracolsep{\fulltablecolsep}}>{\fulltablefont}S[table-format=2.3]@{\extracolsep{\fulltablecolsep}}>{\fulltablefont}S[table-format=4.3]@{\extracolsep{\fulltablegroupsep}}>{\fulltablefont}S[table-format=1.3]@{\extracolsep{\fulltablegroupsep}}>{\fulltablefont}S[table-format=1.3]@{\extracolsep{\fulltableratiosep}}>{\fulltablefont}r@{}}
  \caption{Family \texttt{grid\_wide}: grids of width $16$ and height $2^k/16$, where $n = 2^k + 2$.}
  \label{tab:grid_wide}\\
    \toprule
    \fullbrackets{2}{\fullbracket{2}&\fullbracket{4}}
    & & & {\fullhead{Binit}} & & {\fullhead{Cert.}} & {\fullhead{Check}} & & {\fullhead{LLVM}} & & \\
    Instance & Alg. & {\fullhead{BTotal}\fullvariantplace} & {\fullhead{+Bloop}} & {\fullhead{Oracle}} & {\fullhead{[ms]}} & {\fullhead{[ms]}} & {\fullhead{Total}} & {\fullhead{/SML}} & {\fullhead{RCV}} & \fullpairhead{RCV}{SML}{}{ORCV} \\
    \midrule
  \endfirsthead
  \textit{k}\,=\,8 & NS & {\fullplaced{0000}{.000}{\bfseries 0}{{\bfseries .175}\fullvariant{P}}\fullvariantplace} & 0.151 & 0.160 & 0.008 & 0.022 & 0.310 & 0.306 & \multicolumn{1}{>{\fulltablefont}r}{\fullbox{1.775}} & \fullpair{2.239}{\fullbox{1.938}} \\*
  \textit{n}\,=\,2\fullsup{8}\:+\:2 & COS & {\fullplaced{0000}{.000}{0}{.811\fullvariant{P}}\fullvariantplace} & 0.756 & 0.732 & 0.018 & 0.021 & 0.901 & 0.236 & 1.111 & \fullpair{1.204}{1.231} \\*
  \textit{m}\,=\,2\fullsup{9} & CAS & {\fullplaced{0000}{.000}{0}{.466\fullvariant{P}}\fullvariantplace} & 0.431 & 0.451 & 0.014 & 0.021 & 0.624 & 0.296 & 1.337 & \fullpair{1.390}{1.384} \\*
  times in ms & SSP & {\fullplaced{0000}{.000}{0}{.759\fullvariant{P}}\fullvariantplace} & 0.724 & 0.783 & 0.016 & 0.022 & 0.952 & 0.301 & 1.253 & \fullpair{1.249}{1.216} \\
  \midrule
  \textit{k}\,=\,11 & NS & {\fullplaced{0000}{.000}{\bfseries 1}{{\bfseries .789}\fullvariant{P}}\fullvariantplace} & 1.665 & 1.706 & 0.039 & 0.094 & 2.162 & 0.260 & \multicolumn{1}{>{\fulltablefont}r}{\fullbox{1.208}} & \fullpair{1.376}{\fullbox{1.267}} \\*
  \textit{n}\,=\,2\fullsup{11}\:+\:2 & COS & {\fullplaced{0000}{.000}{10}{.587\fullvariant{M}}\fullvariantplace} & 10.187 & 9.888 & 0.082 & 0.085 & 10.399 & 0.220 & 0.982 & \fullpair{0.992}{1.052} \\*
  \textit{m}\,=\,\num{4208} & CAS & {\fullplaced{0000}{.000}{19}{.364\fullvariant{M}}\fullvariantplace} & 19.033 & 18.571 & 0.057 & 0.094 & 19.104 & 0.260 & 0.987 & \fullpair{1.026}{1.029} \\*
  times in ms & SSP & {\fullplaced{0000}{.000}{69}{.894\fullvariant{M}}\fullvariantplace} & 69.549 & 69.702 & 0.095 & 0.097 & 70.297 & 0.266 & 1.006 & \fullpair{1.022}{1.009} \\
\bottomrule
\end{longtable}}

%% file: baselines_solver_comparison/result_lists_llvm_latex/grid_square.tex
{\widetablesetup\setlength{\LTcapwidth}{\textwidth}\settowidth{\fullratiowd}{0.000}\sisetup{mode=text}
\begin{longtable}{@{}>{\fulltablefont}l@{\extracolsep{\fulltablegroupsep}}>{\fulltablefont}l@{\extracolsep{\fulltablegroupsep}}>{\fulltablefont}S[table-format=4.3{\fullvariantplace}]@{\extracolsep{\fulltablecolsep}}>{\fulltablefont}S[table-format=4.3]@{\extracolsep{\fulltablegroupsep}}>{\fulltablefont}S[table-format=4.3]@{\extracolsep{\fulltablecolsep}}>{\fulltablefont}S[table-format=1.3]@{\extracolsep{\fulltablecolsep}}>{\fulltablefont}S[table-format=2.3]@{\extracolsep{\fulltablecolsep}}>{\fulltablefont}S[table-format=4.3]@{\extracolsep{\fulltablegroupsep}}>{\fulltablefont}S[table-format=1.3]@{\extracolsep{\fulltablegroupsep}}>{\fulltablefont}S[table-format=1.3]@{\extracolsep{\fulltableratiosep}}>{\fulltablefont}r@{}}
  \caption{Family \texttt{grid\_square}: square grids of side length $2^{k/2}$.}
  \label{tab:grid_square}\\
    \toprule
    \fullbrackets{2}{\fullbracket{2}&\fullbracket{4}}
    & & & {\fullhead{Binit}} & & {\fullhead{Cert.}} & {\fullhead{Check}} & & {\fullhead{LLVM}} & & \\
    Instance & Alg. & {\fullhead{BTotal}\fullvariantplace} & {\fullhead{+Bloop}} & {\fullhead{Oracle}} & {\fullhead{[ms]}} & {\fullhead{[ms]}} & {\fullhead{Total}} & {\fullhead{/SML}} & {\fullhead{RCV}} & \fullpairhead{RCV}{SML}{}{ORCV} \\
    \midrule
  \endfirsthead
  \textit{k}\,=\,8 & NS & {\fullplaced{0000}{.000}{\bfseries 0}{{\bfseries .176}\fullvariant{P}}\fullvariantplace} & 0.152 & 0.165 & 0.009 & 0.021 & 0.310 & 0.284 & \multicolumn{1}{>{\fulltablefont}r}{\fullbox{1.766}} & \fullpair{2.231}{\fullbox{1.879}} \\*
  \textit{n}\,=\,2\fullsup{8}\:+\:2 & COS & {\fullplaced{0000}{.000}{0}{.812\fullvariant{P}}\fullvariantplace} & 0.758 & 0.741 & 0.018 & 0.020 & 0.911 & 0.241 & 1.122 & \fullpair{1.192}{1.229} \\*
  \textit{m}\,=\,2\fullsup{9} & CAS & {\fullplaced{0000}{.000}{0}{.469\fullvariant{P}}\fullvariantplace} & 0.433 & 0.456 & 0.015 & 0.021 & 0.627 & 0.266 & 1.336 & \fullpair{1.379}{1.375} \\*
  times in ms & SSP & {\fullplaced{0000}{.000}{0}{.762\fullvariant{P}}\fullvariantplace} & 0.727 & 0.785 & 0.016 & 0.022 & 0.959 & 0.306 & 1.258 & \fullpair{1.258}{1.222} \\
  \midrule
  \textit{k}\,=\,11 & NS & {\fullplaced{0000}{.000}{\bfseries 3}{{\bfseries .067}\fullvariant{P}}\fullvariantplace} & 2.946 & 3.002 & 0.036 & 0.090 & 3.408 & 0.269 & \multicolumn{1}{>{\fulltablefont}r}{\fullbox{1.111}} & \fullpair{1.234}{\fullbox{1.135}} \\*
  \textit{n}\,=\,\num{2027} & COS & {\fullplaced{0000}{.000}{10}{.934\fullvariant{M}}\fullvariantplace} & 10.570 & 10.316 & 0.086 & 0.085 & 10.824 & 0.229 & 0.990 & \fullpair{1.001}{1.049} \\*
  \textit{m}\,=\,\num{4050} & CAS & {\fullplaced{0000}{.000}{11}{.184\fullvariant{M}}\fullvariantplace} & 10.885 & 10.647 & 0.053 & 0.092 & 11.162 & 0.271 & 0.998 & \fullpair{1.045}{1.048} \\*
  times in ms & SSP & {\fullplaced{0000}{.000}{51}{.223\fullvariant{M}}\fullvariantplace} & 50.917 & 50.820 & 0.087 & 0.092 & 51.382 & 0.268 & 1.003 & \fullpair{1.019}{1.011} \\
\bottomrule
\end{longtable}}

%% file: baselines_solver_comparison/result_lists_llvm_latex/grid_long.tex
{\widetablesetup\setlength{\LTcapwidth}{\textwidth}\settowidth{\fullratiowd}{0.000}\sisetup{mode=text}
\begin{longtable}{@{}>{\fulltablefont}l@{\extracolsep{\fulltablegroupsep}}>{\fulltablefont}l@{\extracolsep{\fulltablegroupsep}}>{\fulltablefont}S[table-format=3.3{\fullvariantplace}]@{\extracolsep{\fulltablecolsep}}>{\fulltablefont}S[table-format=3.3]@{\extracolsep{\fulltablegroupsep}}>{\fulltablefont}S[table-format=3.3]@{\extracolsep{\fulltablecolsep}}>{\fulltablefont}S[table-format=1.3]@{\extracolsep{\fulltablecolsep}}>{\fulltablefont}S[table-format=2.3]@{\extracolsep{\fulltablecolsep}}>{\fulltablefont}S[table-format=3.3]@{\extracolsep{\fulltablegroupsep}}>{\fulltablefont}S[table-format=1.3]@{\extracolsep{\fulltablegroupsep}}>{\fulltablefont}S[table-format=1.3]@{\extracolsep{\fulltableratiosep}}>{\fulltablefont}r@{}}
  \caption{Family \texttt{grid\_long}: grids of height $16$ and width $2^k/16$, where $n = 2^k + 2$.}
  \label{tab:grid_long}\\
    \toprule
    \fullbrackets{2}{\fullbracket{2}&\fullbracket{4}}
    & & & {\fullhead{Binit}} & & {\fullhead{Cert.}} & {\fullhead{Check}} & & {\fullhead{LLVM}} & & \\
    Instance & Alg. & {\fullhead{BTotal}\fullvariantplace} & {\fullhead{+Bloop}} & {\fullhead{Oracle}} & {\fullhead{[ms]}} & {\fullhead{[ms]}} & {\fullhead{Total}} & {\fullhead{/SML}} & {\fullhead{RCV}} & \fullpairhead{RCV}{SML}{}{ORCV} \\
    \midrule
  \endfirsthead
  \textit{n}\,=\,2\fullsup{8}\:+\:2 & NS & {\fullplaced{000}{.000}{\bfseries 0}{{\bfseries .178}\fullvariant{P}}\fullvariantplace} & 0.153 & 0.159 & 0.008 & 0.021 & 0.307 & 0.296 & \multicolumn{1}{>{\fulltablefont}r}{\fullbox{1.729}} & \fullpair{2.135}{\fullbox{1.931}} \\*
  \textit{m}\,=\,2\fullsup{9} & COS & {\fullplaced{000}{.000}{0}{.812\fullvariant{P}}\fullvariantplace} & 0.758 & 0.728 & 0.019 & 0.021 & 0.905 & 0.250 & 1.115 & \fullpair{1.198}{1.243} \\*
  times in ms & CAS & {\fullplaced{000}{.000}{0}{.470\fullvariant{P}}\fullvariantplace} & 0.433 & 0.451 & 0.015 & 0.021 & 0.619 & 0.292 & 1.318 & \fullpair{1.413}{1.373} \\*
   & SSP & {\fullplaced{000}{.000}{0}{.762\fullvariant{P}}\fullvariantplace} & 0.727 & 0.781 & 0.016 & 0.021 & 0.950 & 0.288 & 1.248 & \fullpair{1.252}{1.216} \\
  \midrule
  \textit{n}\,=\,2\fullsup{11}\:+\:2 & NS & {\fullplaced{000}{.000}{\bfseries 2}{{\bfseries .786}\fullvariant{P}}\fullvariantplace} & 2.666 & 2.696 & 0.038 & 0.082 & 3.098 & 0.253 & \multicolumn{1}{>{\fulltablefont}r}{\fullbox{1.112}} & \fullpair{1.234}{\fullbox{1.149}} \\*
  \textit{m}\,=\,\num{3984} & COS & {\fullplaced{000}{.000}{6}{.776\fullvariant{P}}\fullvariantplace} & 6.505 & 6.209 & 0.082 & 0.086 & 6.746 & 0.234 & 0.996 & \fullpair{1.023}{1.086} \\*
  times in ms & CAS & {\fullplaced{000}{.000}{3}{.455\fullvariant{P}}\fullvariantplace} & 3.255 & 3.466 & 0.045 & 0.082 & 3.951 & 0.256 & 1.144 & \fullpair{1.161}{1.140} \\*
   & SSP & {\fullplaced{000}{.000}{8}{.982\fullvariant{P}}\fullvariantplace} & 8.784 & 9.551 & 0.049 & 0.080 & 10.040 & 0.251 & 1.118 & \fullpair{1.058}{1.051} \\
\bottomrule
\end{longtable}}

%% file: baselines_solver_comparison/result_lists_llvm_latex/road_paths.tex
{\widetablesetup\setlength{\LTcapwidth}{\textwidth}\settowidth{\fullratiowd}{0.000}\sisetup{mode=text}
\begin{longtable}{@{}>{\fulltablefont}l@{\extracolsep{\fulltablegroupsep}}>{\fulltablefont}l@{\extracolsep{\fulltablegroupsep}}>{\fulltablefont}S[table-format=3.3{\fullvariantplace}]@{\extracolsep{\fulltablecolsep}}>{\fulltablefont}S[table-format=3.3]@{\extracolsep{\fulltablegroupsep}}>{\fulltablefont}S[table-format=3.3]@{\extracolsep{\fulltablecolsep}}>{\fulltablefont}S[table-format=2.3]@{\extracolsep{\fulltablecolsep}}>{\fulltablefont}S[table-format=2.3]@{\extracolsep{\fulltablecolsep}}>{\fulltablefont}S[table-format=3.3]@{\extracolsep{\fulltablegroupsep}}>{\fulltablefont}S[table-format=1.3]@{\extracolsep{\fulltablegroupsep}}>{\fulltablefont}S[table-format=1.3]@{\extracolsep{\fulltableratiosep}}>{\fulltablefont}r@{}}
  \caption{Family \texttt{road\_paths}: US state road network, ordered by number of nodes $n$.}
  \label{tab:road_paths}\\
    \toprule
    \fullbrackets{2}{\fullbracket{2}&\fullbracket{4}}
    & & & {\fullhead{Binit}} & & {\fullhead{Cert.}} & {\fullhead{Check}} & & {\fullhead{LLVM}} & & \\
    Instance & Alg. & {\fullhead{BTotal}\fullvariantplace} & {\fullhead{+Bloop}} & {\fullhead{Oracle}} & {\fullhead{[ms]}} & {\fullhead{[ms]}} & {\fullhead{Total}} & {\fullhead{/SML}} & {\fullhead{RCV}} & \fullpairhead{RCV}{SML}{}{ORCV} \\
    \midrule
  \endfirsthead
  \texttt{DC} & NS & {\fullplaced{000}{.000}{15}{.399\fullvariant{P}}\fullvariantplace} & 14.640 & 14.980 & 0.265 & 0.434 & 17.141 & 0.208 & 1.113 & \fullpair{1.230}{1.144} \\*
  \textit{n}\,=\,\num{9559} & COS & {\fullplaced{000}{.000}{33}{.641\fullvariant{P}}\fullvariantplace} & 31.651 & 30.003 & 0.442 & 0.404 & 32.734 & 0.181 & 0.973 & \fullpair{1.024}{1.091} \\*
  \textit{m}\,=\,\num{29768} & CAS & {\fullplaced{000}{.000}{5}{.958\fullvariant{P}}\fullvariantplace} & 4.461 & 4.709 & 0.257 & 0.420 & 7.614 & 0.202 & 1.278 & \fullpair{1.495}{1.617} \\*
  times in ms & SSP & {\fullplaced{000}{.000}{\bfseries 5}{{\bfseries .888}\fullvariant{P}}\fullvariantplace} & 4.407 & 4.696 & 0.261 & 0.423 & 7.528 & 0.204 & \multicolumn{1}{>{\fulltablefont}r}{\fullbox{1.278}} & \fullpair{1.518}{\fullbox{1.603}} \\
  \midrule
  \texttt{DE} & NS & {\fullplaced{000}{.000}{143}{.59\fullvariant{P}}\fullvariantplace} & 140.23 & 142.18 & 1.210 & 1.735 & 150.64 & 0.190 & 1.049 & \fullpair{1.117}{1.060} \\*
  \textit{n}\,=\,\num{49109} & COS & {\fullplaced{000}{.000}{249}{.09\fullvariant{M}}\fullvariantplace} & 237.20 & 230.79 & 1.673 & 1.572 & 241.85 & 0.170 & 0.971 & \fullpair{0.982}{1.048} \\*
  \textit{m}\,=\,\num{120576} & CAS & {\fullplaced{000}{.000}{28}{.673\fullvariant{P}}\fullvariantplace} & 21.936 & 23.108 & 0.729 & 1.539 & 34.400 & 0.178 & 1.200 & \fullpair{1.425}{1.489} \\*
  times in ms & SSP & {\fullplaced{000}{.000}{\bfseries 28}{{\bfseries .560}\fullvariant{P}}\fullvariantplace} & 21.891 & 23.065 & 0.691 & 1.530 & 34.206 & 0.173 & \multicolumn{1}{>{\fulltablefont}r}{\fullbox{1.198}} & \fullpair{1.446}{\fullbox{1.483}} \\
\bottomrule
\end{longtable}}

%% file: baselines_solver_comparison/result_lists_llvm_latex/road_flow.tex
{\widetablesetup\setlength{\LTcapwidth}{\textwidth}\settowidth{\fullratiowd}{0.000}\sisetup{mode=text}
\begin{longtable}{@{}>{\fulltablefont}l@{\extracolsep{\fulltablegroupsep}}>{\fulltablefont}l@{\extracolsep{\fulltablegroupsep}}>{\fulltablefont}S[table-format=3.3{\fullvariantplace}]@{\extracolsep{\fulltablecolsep}}>{\fulltablefont}S[table-format=3.3]@{\extracolsep{\fulltablegroupsep}}>{\fulltablefont}S[table-format=3.3]@{\extracolsep{\fulltablecolsep}}>{\fulltablefont}S[table-format=2.3]@{\extracolsep{\fulltablecolsep}}>{\fulltablefont}S[table-format=2.3]@{\extracolsep{\fulltablecolsep}}>{\fulltablefont}S[table-format=3.3]@{\extracolsep{\fulltablegroupsep}}>{\fulltablefont}S[table-format=1.3]@{\extracolsep{\fulltablegroupsep}}>{\fulltablefont}S[table-format=1.3]@{\extracolsep{\fulltableratiosep}}>{\fulltablefont}r@{}}
  \caption{Family \texttt{road\_flow}: US state road network, ordered by number of nodes $n$.}
  \label{tab:road_flow}\\
    \toprule
    \fullbrackets{2}{\fullbracket{2}&\fullbracket{4}}
    & & & {\fullhead{Binit}} & & {\fullhead{Cert.}} & {\fullhead{Check}} & & {\fullhead{LLVM}} & & \\
    Instance & Alg. & {\fullhead{BTotal}\fullvariantplace} & {\fullhead{+Bloop}} & {\fullhead{Oracle}} & {\fullhead{[ms]}} & {\fullhead{[ms]}} & {\fullhead{Total}} & {\fullhead{/SML}} & {\fullhead{RCV}} & \fullpairhead{RCV}{SML}{}{ORCV} \\
    \midrule
  \endfirsthead
  \texttt{DC} & NS & {\fullplaced{000}{.000}{16}{.450\fullvariant{P}}\fullvariantplace} & 15.708 & 15.377 & 0.260 & 0.438 & 17.435 & 0.209 & 1.060 & \fullpair{1.175}{1.134} \\*
  \textit{n}\,=\,\num{9559} & COS & {\fullplaced{000}{.000}{47}{.657\fullvariant{P}}\fullvariantplace} & 45.492 & 42.964 & 0.518 & 0.412 & 45.843 & 0.183 & 0.962 & \fullpair{0.994}{1.067} \\*
  \textit{m}\,=\,\num{29768} & CAS & {\fullplaced{000}{.000}{\bfseries 11}{{\bfseries .417}\fullvariant{P}}\fullvariantplace} & 9.919 & 10.317 & 0.270 & 0.431 & 13.154 & 0.207 & \multicolumn{1}{>{\fulltablefont}r}{\fullbox{1.152}} & \fullpair{1.266}{\fullbox{1.275}} \\*
  times in ms & SSP & {\fullplaced{000}{.000}{14}{.376\fullvariant{P}}\fullvariantplace} & 12.870 & 13.677 & 0.260 & 0.438 & 16.509 & 0.210 & 1.148 & \fullpair{1.207}{1.207} \\
  \midrule
  \texttt{DE} & NS & {\fullplaced{000}{.000}{142}{.96\fullvariant{P}}\fullvariantplace} & 139.64 & 141.95 & 1.199 & 1.738 & 150.42 & 0.189 & 1.052 & \fullpair{1.118}{1.060} \\*
  \textit{n}\,=\,\num{49109} & COS & {\fullplaced{000}{.000}{348}{.55\fullvariant{M}}\fullvariantplace} & 336.50 & 324.21 & 1.763 & 1.574 & 335.23 & 0.166 & 0.962 & \fullpair{0.969}{1.034} \\*
  \textit{m}\,=\,\num{120576} & CAS & {\fullplaced{000}{.000}{\bfseries 68}{{\bfseries .218}\fullvariant{P}}\fullvariantplace} & 61.505 & 62.035 & 0.843 & 1.558 & 73.190 & 0.179 & \multicolumn{1}{>{\fulltablefont}r}{\fullbox{1.073}} & \fullpair{1.157}{\fullbox{1.180}} \\*
  times in ms & SSP & {\fullplaced{000}{.000}{70}{.546\fullvariant{P}}\fullvariantplace} & 63.806 & 67.074 & 0.863 & 1.554 & 78.254 & 0.178 & 1.109 & \fullpair{1.171}{1.167} \\
\bottomrule
\end{longtable}}

%% file: baselines_solver_comparison/result_lists_llvm_latex/vision_rnd.tex
{\widetablesetup\setlength{\LTcapwidth}{\textwidth}\settowidth{\fullratiowd}{0.000}\sisetup{mode=text}
\begin{longtable}{@{}>{\fulltablefont}l@{\extracolsep{\fulltablegroupsep}}>{\fulltablefont}l@{\extracolsep{\fulltablegroupsep}}>{\fulltablefont}S[table-format=4.3{\fullvariantplace}]@{\extracolsep{\fulltablecolsep}}>{\fulltablefont}S[table-format=4.3]@{\extracolsep{\fulltablegroupsep}}>{\fulltablefont}S[table-format=4.3]@{\extracolsep{\fulltablecolsep}}>{\fulltablefont}S[table-format=2.3]@{\extracolsep{\fulltablecolsep}}>{\fulltablefont}S[table-format=3.3]@{\extracolsep{\fulltablecolsep}}>{\fulltablefont}S[table-format=4.3]@{\extracolsep{\fulltablegroupsep}}>{\fulltablefont}S[table-format=1.3]@{\extracolsep{\fulltablegroupsep}}>{\fulltablefont}S[table-format=1.3]@{\extracolsep{\fulltableratiosep}}>{\fulltablefont}r@{}}
  \caption{Family \texttt{vision\_rnd}: instances ordered by number of nodes $n$. Times in s.}
  \label{tab:vision_rnd}\\
    \toprule
    \fullbrackets{2}{\fullbracket{2}&\fullbracket{4}}
    & & & {\fullhead{Binit}} & & {\fullhead{Cert.}} & {\fullhead{Check}} & & {\fullhead{LLVM}} & & \\
    Instance & Alg. & {\fullhead{BTotal}\fullvariantplace} & {\fullhead{+Bloop}} & {\fullhead{Oracle}} & {\fullhead{[ms]}} & {\fullhead{[ms]}} & {\fullhead{Total}} & {\fullhead{/SML}} & {\fullhead{RCV}} & \fullpairhead{RCV}{SML}{}{ORCV} \\
    \midrule
  \endfirsthead
  \texttt{subxyz\_subxy} & NS & {\fullplaced{0000}{.000}{\bfseries 3}{{\bfseries .544}\fullvariant{P}}\fullvariantplace} & 3.524 & 3.703 & 4.199 & 16.180 & 3.756 & 0.177 & \multicolumn{1}{>{\fulltablefont}r}{\fullbox{1.060}} & \fullpair{1.079}{\fullbox{1.014}} \\*
  \textit{n}\,=\,\num{245762} & COS & {\fullplaced{0000}{.000}{4}{.500\fullvariant{M}}\fullvariantplace} & 4.411 & 4.421 & 6.338 & 15.366 & 4.493 & 0.151 & 0.998 & \fullpair{0.982}{1.016} \\*
  \textit{m}\,=\,\num{1431453} & CAS & {\fullplaced{0000}{.000}{38}{.841\fullvariant{M}}\fullvariantplace} & 38.761 & 38.563 & 3.632 & 15.487 & 38.645 & 0.168 & 0.995 & \fullpair{1.004}{1.002} \\*
   & SSP & {\fullplaced{0000}{.000}{74}{.463\fullvariant{M}}\fullvariantplace} & 74.383 & 75.315 & 2.318 & 15.054 & 75.394 & 0.165 & 1.013 & \fullpair{1.012}{1.001} \\
  \midrule
  \texttt{subxyz\_subx} & NS & {\fullplaced{0000}{.000}{13}{.159\fullvariant{M}}\fullvariantplace} & 13.039 & 13.802 & 7.631 & 31.617 & 13.897 & 0.172 & 1.056 & \fullpair{1.074}{1.007} \\*
  \textit{n}\,=\,\num{491522} & COS & {\fullplaced{0000}{.000}{\bfseries 12}{{\bfseries .458}\fullvariant{M}}\fullvariantplace} & 12.294 & 12.495 & 8.941 & 30.790 & 12.620 & 0.151 & \multicolumn{1}{>{\fulltablefont}r}{\fullbox{1.013}} & \fullpair{0.982}{\fullbox{1.010}} \\*
  \textit{m}\,=\,\num{2877382} & CAS & {\fullplaced{0000}{.000}{187}{.89\fullvariant{M}}\fullvariantplace} & 187.75 & 186.03 & 4.571 & 31.478 & 186.17 & 0.169 & 0.991 & \fullpair{1.005}{1.001} \\*
   & SSP & {\fullplaced{0000}{.000}{268}{.25\fullvariant{M}}\fullvariantplace} & 268.10 & 272.89 & 4.382 & 29.956 & 273.03 & 0.164 & 1.018 & \fullpair{1.014}{1.001} \\
\bottomrule
\end{longtable}}

%% file: baselines_solver_comparison/result_lists_llvm_latex/vision_prop.tex
{\widetablesetup\setlength{\LTcapwidth}{\textwidth}\settowidth{\fullratiowd}{0.000}\sisetup{mode=text}
\begin{longtable}{@{}>{\fulltablefont}l@{\extracolsep{\fulltablegroupsep}}>{\fulltablefont}l@{\extracolsep{\fulltablegroupsep}}>{\fulltablefont}S[table-format=4.3{\fullvariantplace}]@{\extracolsep{\fulltablecolsep}}>{\fulltablefont}S[table-format=4.3]@{\extracolsep{\fulltablegroupsep}}>{\fulltablefont}S[table-format=4.3]@{\extracolsep{\fulltablecolsep}}>{\fulltablefont}S[table-format=2.3]@{\extracolsep{\fulltablecolsep}}>{\fulltablefont}S[table-format=3.3]@{\extracolsep{\fulltablecolsep}}>{\fulltablefont}S[table-format=4.3]@{\extracolsep{\fulltablegroupsep}}>{\fulltablefont}S[table-format=1.3]@{\extracolsep{\fulltablegroupsep}}>{\fulltablefont}S[table-format=1.3]@{\extracolsep{\fulltableratiosep}}>{\fulltablefont}r@{}}
  \caption{Family \texttt{vision\_prop}: instances ordered by number of nodes $n$. Times in s.}
  \label{tab:vision_prop}\\
    \toprule
    \fullbrackets{2}{\fullbracket{2}&\fullbracket{4}}
    & & & {\fullhead{Binit}} & & {\fullhead{Cert.}} & {\fullhead{Check}} & & {\fullhead{LLVM}} & & \\
    Instance & Alg. & {\fullhead{BTotal}\fullvariantplace} & {\fullhead{+Bloop}} & {\fullhead{Oracle}} & {\fullhead{[ms]}} & {\fullhead{[ms]}} & {\fullhead{Total}} & {\fullhead{/SML}} & {\fullhead{RCV}} & \fullpairhead{RCV}{SML}{}{ORCV} \\
    \midrule
  \endfirsthead
  \texttt{subxyz\_subxy} & NS & {\fullplaced{0000}{.000}{\bfseries 3}{{\bfseries .614}\fullvariant{P}}\fullvariantplace} & 3.593 & 3.782 & 3.905 & 15.471 & 3.833 & 0.171 & \multicolumn{1}{>{\fulltablefont}r}{\fullbox{1.061}} & \fullpair{1.086}{\fullbox{1.013}} \\*
  \textit{n}\,=\,\num{245762} & COS & {\fullplaced{0000}{.000}{9}{.351\fullvariant{M}}\fullvariantplace} & 9.262 & 9.372 & 6.306 & 15.332 & 9.443 & 0.151 & 1.010 & \fullpair{0.978}{1.008} \\*
  \textit{m}\,=\,\num{1431453} & CAS & {\fullplaced{0000}{.000}{69}{.275\fullvariant{M}}\fullvariantplace} & 69.196 & 68.163 & 2.617 & 14.906 & 68.242 & 0.164 & 0.985 & \fullpair{0.998}{1.001} \\*
   & SSP & {\fullplaced{0000}{.000}{150}{.35\fullvariant{M}}\fullvariantplace} & 150.27 & 150.07 & 2.869 & 14.608 & 150.15 & 0.160 & 0.999 & \fullpair{1.006}{1.001} \\
  \midrule
  \texttt{subxyz\_subx} & NS & {\fullplaced{0000}{.000}{\bfseries 13}{{\bfseries .163}\fullvariant{M}}\fullvariantplace} & 13.044 & 13.754 & 7.330 & 30.039 & 13.847 & 0.166 & \multicolumn{1}{>{\fulltablefont}r}{\fullbox{1.052}} & \fullpair{1.056}{\fullbox{1.007}} \\*
  \textit{n}\,=\,\num{491522} & COS & {\fullplaced{0000}{.000}{22}{.149\fullvariant{M}}\fullvariantplace} & 21.985 & 22.751 & 9.564 & 30.870 & 22.878 & 0.151 & 1.033 & \fullpair{0.981}{1.006} \\*
  \textit{m}\,=\,\num{2877382} & CAS & {\fullplaced{0000}{.000}{238}{.99\fullvariant{M}}\fullvariantplace} & 238.84 & 243.89 & 4.238 & 30.061 & 244.04 & 0.163 & 1.021 & \fullpair{1.012}{1.001} \\*
   & SSP & {\fullplaced{0000}{.000}{625}{.99\fullvariant{M}}\fullvariantplace} & 625.84 & 641.71 & 4.244 & 29.752 & 641.85 & 0.162 & 1.025 & \fullpair{1.025}{1.000} \\
\bottomrule
\end{longtable}}

%% file: appendix_fault.tex
\section{Fully Verified Solve and Verified Cleanup}\label{app:fault}

For the families of \Cref{app:results}, \Cref{tab:fault:part1,tab:fault:part2} report row-wise the running times of the verified network simplex (cold start) with the internal and verified pivot (VI) and the external pivot (VE), plus the running time of the cleanup (warm start) with external pivoting if (1) only the certificate is corrupted (BC), and (2) under a flow corruption probability of $0.01\%$ (F01) or (3) $1\%$ (F1) per edge. 
F01 was only measured on graphs of size big enough to ensure corruption actually occurs.
Every time is the mean over the five instances of that size.

In parentheses, (a) VI has the running time ratio to the unverified NS oracle, (b) VE has the ratios to the NS oracle and to VI, (c) BC has the ORCV and the ratio to VE, (d) F01 the ORCV, the ratio to BC in red and the ratio to VE, and (e) F1 has the ORCV, the ratio to F01 in blue and the ratio to VE.

\input{baselines_solver_comparison/fault_latex/part1}
\input{baselines_solver_comparison/fault_latex/part2}

%% file: baselines_solver_comparison/fault_latex/part1.tex
{\faulttablesetup\setlength{\LTcapwidth}{\textwidth}
\begin{longtable}{@{}>{\tablefont}l@{\extracolsep{\faultgroupsep}}>{\tablefont}l@{\extracolsep{\faultgroupsep}}>{\tablefont}r@{\extracolsep{\faultcolsep}}>{\tablefont}l@{\extracolsep{\faultgroupsep}}>{\tablefont}r@{\extracolsep{\faultcolsep}}>{\tablefont}l@{\extracolsep{\faultgroupsep}}>{\tablefont}r@{\extracolsep{\faultcolsep}}>{\tablefont}l@{\extracolsep{\faultgroupsep}}>{\tablefont}r@{\extracolsep{\faultcolsep}}>{\tablefont}l@{\extracolsep{\faultgroupsep}}>{\tablefont}r@{\extracolsep{\faultcolsep}}>{\tablefont}l@{}}
  \caption{Fully verified solve and verified cleanup for families from \Cref{tab:netgen_8,tab:goto_8,tab:netgen_deg,tab:grid_wide,tab:grid_square}.}
  \label{tab:fault:part1}\\
    \toprule
    & & \multicolumn{2}{>{\tablefont}c}{\texttt{netgen\_8}} & \multicolumn{2}{>{\tablefont}c}{\texttt{goto\_8}} & \multicolumn{2}{>{\tablefont}c}{\texttt{netgen\_deg}} & \multicolumn{2}{>{\tablefont}c}{\texttt{grid\_wide}} & \multicolumn{2}{>{\tablefont}c}{\texttt{grid\_square}} \\
    \midrule
  \endfirsthead
  VI & ms & 1.26 & (2.97) & 1.07 & (1.70) & 28.9 & (3.78) & 0.45 & (2.84) & 0.46 & (2.78) \\*
  VE & ms & 0.80 & (1.89,\,0.64) & 1.01 & (1.60,\,0.94) & 15.1 & (1.97,\,0.52) & 0.30 & (1.90,\,0.67) & 0.30 & (1.85,\,0.66) \\*
  BC & ms & 0.36 & (2.28,\,0.5) & 0.32 & (1.78,\,0.3) & 6.46 & (1.92,\,0.4) & 0.17 & (2.88,\,0.6) & 0.18 & (2.82,\,0.6) \\*
  F1 & ms & 0.81 & (3.33,\,\faultoverf{\textendash},\,1.0) & 0.98 & (2.84,\,\faultoverf{\textendash},\,1.0) & 13.6 & (2.85,\,\faultoverf{\textendash},\,0.9) & 0.22 & (3.18,\,\faultoverf{\textendash},\,0.7) & 0.21 & (3.04,\,\faultoverf{\textendash},\,0.7) \\
  \midrule
  VI & ms & 26.2 & (4.22) & 28.9 & (1.29) & 56.4 & (5.25) & 5.11 & (2.99) & 9.33 & (3.11) \\*
  VE & ms & 13.0 & (2.09,\,0.50) & 27.5 & (1.22,\,0.95) & 24.3 & (2.26,\,0.43) & 3.50 & (2.05,\,0.68) & 4.93 & (1.64,\,0.53) \\*
  BC & ms & 3.94 & (1.76,\,0.3) & 2.36 & (1.14,\,0.1) & 7.11 & (1.74,\,0.3) & 1.13 & (1.87,\,0.3) & 1.43 & (1.58,\,0.3) \\*
  F1 & ms & 18.9 & (4.18,\,\faultoverf{\textendash},\,1.5) & 108 & (5.83,\,\faultoverf{\textendash},\,3.9) & 27.1 & (3.60,\,\faultoverf{\textendash},\,1.1) & 4.53 & (3.86,\,\faultoverf{\textendash},\,1.3) & 5.97 & (3.09,\,\faultoverf{\textendash},\,1.2) \\
  \midrule
  VI & ms & 88.3 & (5.29) & 443 & (4.22) & 88.3 & (5.30) & 13.6 & (3.36) & 29.9 & (3.43) \\*
  VE & ms & 35.5 & (2.13,\,0.40) & 158 & (1.50,\,0.36) & 35.5 & (2.13,\,0.40) & 9.12 & (2.26,\,0.67) & 14.6 & (1.67,\,0.49) \\*
  BC & ms & 10.7 & (1.74,\,0.3) & 5.23 & (1.07,\,0.0) & 10.8 & (1.74,\,0.3) & 2.34 & (1.71,\,0.3) & 3.31 & (1.44,\,0.2) \\*
  F1 & ms & 60.0 & (4.69,\,\faultoverf{\textendash},\,1.7) & 597 & (6.70,\,\faultoverf{\textendash},\,3.8) & 57.9 & (4.57,\,\faultoverf{\textendash},\,1.6) & 14.7 & (4.77,\,\faultoverf{\textendash},\,1.6) & 24.1 & (3.83,\,\faultoverf{\textendash},\,1.7) \\
  \midrule
  VI & ms & 306 & (6.38) & 371 & (1.19) & 123 & (5.17) & 27.9 & (3.27) & 86.4 & (3.35) \\*
  VE & ms & 101 & (2.12,\,0.33) & 342 & (1.10,\,0.92) & 57.5 & (2.41,\,0.47) & 21.5 & (2.52,\,0.77) & 42.9 & (1.66,\,0.50) \\*
  BC & ms & 27.6 & (1.64,\,0.3) & 11.0 & (1.07,\,0.0) & 15.5 & (1.78,\,0.3) & 5.11 & (1.73,\,0.2) & 8.02 & (1.35,\,0.2) \\*
  F1 & ms & 178 & (4.77,\,\faultoverf{\textendash},\,1.7) & 2585 & (11.7,\,\faultoverf{\textendash},\,7.6) & 141 & (7.04,\,\faultoverf{\textendash},\,2.5) & 46.2 & (6.54,\,\faultoverf{\textendash},\,2.2) & 72.9 & (3.87,\,\faultoverf{\textendash},\,1.7) \\
  \midrule
  VI & ms & 1200 & (8.82) & 1930 & (1.60) & 172 & (4.78) & 64.9 & (3.35) & 335 & (3.58) \\*
  VE & ms & 299 & (2.20,\,0.25) & 1808 & (1.50,\,0.94) & 82.5 & (2.30,\,0.48) & 56.9 & (2.93,\,0.88) & 179 & (1.91,\,0.53) \\*
  BC & ms & 71.9 & (1.70,\,0.2) & 21.1 & (1.05,\,0.0) & 28.2 & (1.94,\,0.3) & 11.5 & (1.70,\,0.2) & 21.7 & (1.26,\,0.1) \\*
  F01 & ms & 105 & (1.98,\,\faultoverbc{1.5},\,0.4) & 154 & (1.26,\,\faultoverbc{7.3},\,0.1) & 43.1 & (2.36,\,\faultoverbc{1.5},\,0.5) & {\textendash} &  & {\textendash} &  \\*
  F1 & s & 0.53 & (5.64,\,\faultoverf{5.1},\,1.8) & 14.4 & (23.6,\,\faultoverf{93.7},\,8.0) & 0.36 & (11.0,\,\faultoverf{8.2},\,4.3) & 0.18 & (10.3,\,\faultoverf{\textendash},\,3.1) & 0.27 & (3.89,\,\faultoverf{\textendash},\,1.5) \\
  \midrule
  VI & s & 5.00 & (12.3) & 98.3 & (3.12) & 0.25 & (4.71) & 0.14 & (3.15) & 1.28 & (3.41) \\*
  VE & s & 0.96 & (2.37,\,0.19) & 42.6 & (1.35,\,0.43) & 0.12 & (2.37,\,0.50) & 0.14 & (3.11,\,0.99) & 0.69 & (1.84,\,0.54) \\*
  BC & ms & 215 & (1.90,\,0.2) & 224 & (1.11,\,0.0) & 49.7 & (2.14,\,0.4) & 25.9 & (1.66,\,0.2) & 65.8 & (1.19,\,0.1) \\*
  F01 & s & 0.38 & (2.53,\,\faultoverbc{1.8},\,0.4) & 1.72 & (1.78,\,\faultoverbc{7.7},\,0.0) & 0.12 & (3.41,\,\faultoverbc{2.3},\,0.9) & {\textendash} &  & {\textendash} &  \\*
  F1 & s & 1.75 & (7.79,\,\faultoverf{4.6},\,1.8) & 53.2 & (24.9,\,\faultoverf{30.9},\,1.3) & 0.93 & (19.0,\,\faultoverf{8.0},\,7.5) & 0.66 & (15.5,\,\faultoverf{\textendash},\,4.6) & 0.94 & (3.53,\,\faultoverf{\textendash},\,1.4) \\
  \midrule
  VI & s & 22.8 & (20.0) & 42.3 & (1.40) & 0.38 & (4.55) & 0.32 & (3.04) & 4.21 & (3.15) \\*
  VE & s & 2.79 & (2.45,\,0.12) & 35.0 & (1.16,\,0.83) & 0.19 & (2.28,\,0.50) & 0.35 & (3.33,\,1.09) & 2.35 & (1.76,\,0.56) \\*
  BC & ms & 631 & (2.17,\,0.2) & 104 & (1.03,\,0.0) & 96.9 & (2.40,\,0.5) & 59.0 & (1.62,\,0.2) & 183 & (1.16,\,0.1) \\*
  F01 & s & 1.41 & (3.54,\,\faultoverbc{2.2},\,0.5) & 13.6 & (3.82,\,\faultoverbc{130},\,0.4) & 0.29 & (4.72,\,\faultoverbc{3.0},\,1.5) & 0.19 & (2.84,\,\faultoverbc{3.2},\,0.5) & 0.78 & (1.66,\,\faultoverbc{4.3},\,0.3) \\*
  F1 & s & 5.75 & (11.2,\,\faultoverf{4.1},\,2.1) & 332 & (69.9,\,\faultoverf{24.5},\,9.5) & 2.65 & (33.0,\,\faultoverf{9.1},\,14.0) & 2.89 & (28.2,\,\faultoverf{15.4},\,8.2) & 2.97 & (3.50,\,\faultoverf{3.8},\,1.3) \\
  \midrule
  VI & s & 92.6 & (29.0) & 132 & (1.62) & 0.64 & (5.24) & 0.77 & (2.94) & 19.0 & (2.98) \\*
  VE & s & 7.94 & (2.49,\,0.09) & 123 & (1.51,\,0.93) & 0.28 & (2.30,\,0.44) & 0.93 & (3.53,\,1.20) & 10.6 & (1.67,\,0.56) \\*
  BC & s & 1.93 & (2.51,\,0.2) & 0.27 & (1.02,\,0.0) & 0.21 & (3.04,\,0.8) & 0.14 & (1.59,\,0.2) & 0.53 & (1.16,\,0.1) \\*
  F01 & s & 4.08 & (4.12,\,\faultoverbc{2.1},\,0.5) & 190 & (11.2,\,\faultoverbc{710},\,1.5) & 0.84 & (8.20,\,\faultoverbc{4.0},\,3.0) & 0.63 & (3.47,\,\faultoverbc{4.5},\,0.7) & 4.44 & (2.31,\,\faultoverbc{8.3},\,0.4) \\*
  F1 & s & 20.3 & (16.4,\,\faultoverf{5.0},\,2.6) & 1391 & (75.6,\,\faultoverf{7.3},\,11.3) & 7.46 & (62.5,\,\faultoverf{8.9},\,26.6) & 12.3 & (48.0,\,\faultoverf{19.4},\,13.3) & 11.6 & (4.44,\,\faultoverf{2.6},\,1.1) \\
  \midrule
  VI & s & 344 & (29.0) & {\textsc{dnf}} &  & 1.18 & (6.37) & 1.78 & (2.68) & 74.8 & (2.58) \\*
  VE & s & 22.3 & (1.87,\,0.06) & {\textsc{dnf}} &  & 0.47 & (2.52,\,0.40) & 2.51 & (3.78,\,1.41) & 45.9 & (1.58,\,0.61) \\*
  BC & s & 6.23 & (2.77,\,0.3) & 10.2 & (1.26,\,\textendash) & 0.49 & (4.02,\,1.1) & 0.34 & (1.55,\,0.1) & 1.43 & (1.15,\,0.0) \\*
  F01 & s & 16.4 & (5.60,\,\faultoverbc{2.6},\,0.7) & 218 & (6.47,\,\faultoverbc{21.3},\,\textendash) & 2.22 & (13.3,\,\faultoverbc{4.5},\,4.7) & 2.07 & (4.14,\,\faultoverbc{6.1},\,0.8) & 24.0 & (3.51,\,\faultoverbc{16.8},\,0.5) \\*
  F1 & s & 60.2 & (17.7,\,\faultoverf{3.7},\,2.7) & {\textsc{dnf}} &  & 20.9 & (114,\,\faultoverf{9.4},\,44.6) & 53.7 & (81.8,\,\faultoverf{26.0},\,21.4) & 48.0 & (6.00,\,\faultoverf{2.0},\,1.0) \\
  \midrule
  VI & s & 1299 & (36.5) & {\textendash} &  & 2.25 & (6.86) & 4.29 & (2.24) & 310 & (2.37) \\*
  VE & s & 66.1 & (1.86,\,0.05) & {\textendash} &  & 0.82 & (2.51,\,0.37) & 7.27 & (3.80,\,1.70) & 190 & (1.45,\,0.61) \\*
  BC & s & 16.5 & (3.20,\,0.2) & 1.28 & (1.01,\,\textendash) & 1.06 & (4.64,\,1.3) & 0.82 & (1.45,\,0.1) & 4.56 & (1.17,\,0.0) \\*
  F01 & s & 56.2 & (8.40,\,\faultoverbc{3.4},\,0.8) & {\textsc{dnf}} &  & 7.75 & (25.1,\,\faultoverbc{7.3},\,9.4) & 9.37 & (5.92,\,\faultoverbc{11.4},\,1.3) & 169 & (7.20,\,\faultoverbc{37.1},\,0.9) \\*
  F1 & s & 206 & (28.0,\,\faultoverf{3.7},\,3.1) & {\textendash} &  & 57.2 & (176,\,\faultoverf{7.4},\,69.7) & 213 & (112,\,\faultoverf{22.7},\,29.3) & 190 & (7.96,\,\faultoverf{1.1},\,1.0) \\
  \midrule
  VI & s & 4824 & (53.0) & {\textendash} &  & 4.80 & (8.99) & 9.54 & (1.74) & 1280 & (1.93) \\*
  VE & s & 210 & (2.31,\,0.04) & {\textendash} &  & 1.44 & (2.70,\,0.30) & 20.3 & (3.71,\,2.13) & 740 & (1.11,\,0.58) \\*
  BC & s & 59.1 & (4.14,\,0.3) & 1.97 & (1.00,\,\textendash) & 2.21 & (5.61,\,1.5) & 2.17 & (1.41,\,0.1) & 14.1 & (1.18,\,0.0) \\*
  F01 & s & 202 & (11.7,\,\faultoverbc{3.4},\,1.0) & {\textendash} &  & 21.3 & (41.3,\,\faultoverbc{9.6},\,14.8) & 45.3 & (9.29,\,\faultoverbc{20.9},\,2.2) & 932 & (13.0,\,\faultoverbc{66.1},\,1.3) \\*
  F1 & s & 744 & (40.2,\,\faultoverf{3.7},\,3.5) & {\textendash} &  & 159 & (298,\,\faultoverf{7.4},\,110) & 850 & (156,\,\faultoverf{18.8},\,41.8) & 804 & (11.3,\,\faultoverf{0.9},\,1.1) \\
  \midrule
  VI & s & {\textsc{dnf}} &  & {\textendash} &  & 8.89 & (10.4) &  &  &  &  \\*
  VE & s & 1078 & (3.96,\,\textendash) & {\textendash} &  & 2.60 & (3.03,\,0.29) &  &  &  &  \\*
  BC & s & 278 & (7.55,\,0.3) & 504 & (1.84,\,\textendash) & 4.34 & (6.64,\,1.7) &  &  &  &  \\*
  F01 & s & 1334 & (32.3,\,\faultoverbc{4.8},\,1.2) & {\textendash} &  & 50.6 & (60.5,\,\faultoverbc{11.7},\,19.5) &  &  &  &  \\*
  F1 & s & 4739 & (112,\,\faultoverf{3.6},\,4.4) & {\textendash} &  & 402 & (470,\,\faultoverf{7.9},\,155) &  &  &  &  \\
  \midrule
  VE & s & 4050 & (3.26,\,\textendash) & {\textendash} &  &  &  &  &  &  &  \\*
  BC & s & 1102 & (11.9,\,0.3) & {\textendash} &  &  &  &  &  &  &  \\*
  F01 & s & 6164 & (61.8,\,\faultoverbc{5.6},\,1.5) & {\textendash} &  &  &  &  &  &  &  \\
  \bottomrule
\end{longtable}}

%% file: baselines_solver_comparison/fault_latex/part2.tex
{\faulttablesetup\setlength{\LTcapwidth}{\textwidth}
\begin{longtable}{@{}>{\tablefont}l@{\extracolsep{\faultgroupsep}}>{\tablefont}l@{\extracolsep{\faultgroupsep}}>{\tablefont}r@{\extracolsep{\faultcolsep}}>{\tablefont}l@{\extracolsep{\faultgroupsep}}>{\tablefont}r@{\extracolsep{\faultcolsep}}>{\tablefont}l@{\extracolsep{\faultgroupsep}}>{\tablefont}r@{\extracolsep{\faultcolsep}}>{\tablefont}l@{\extracolsep{\faultgroupsep}}>{\tablefont}r@{\extracolsep{\faultcolsep}}>{\tablefont}l@{\extracolsep{\faultgroupsep}}>{\tablefont}r@{\extracolsep{\faultcolsep}}>{\tablefont}l@{}}
  \caption{Fully verified solve and verified cleanup for families from \Cref{tab:grid_long,tab:netgen_sr,tab:goto_sr,tab:road_paths,tab:vision_rnd}.}
  \label{tab:fault:part2}\\
    \toprule
    & & \multicolumn{2}{>{\tablefont}c}{\texttt{grid\_long}} & \multicolumn{2}{>{\tablefont}c}{\texttt{netgen\_sr}} & \multicolumn{2}{>{\tablefont}c}{\texttt{goto\_sr}} & \multicolumn{2}{>{\tablefont}c}{\texttt{road\_paths}} & \multicolumn{2}{>{\tablefont}c}{\texttt{vision\_rnd}} \\
    \midrule
  \endfirsthead
  VI & ms & 0.45 & (2.85) & 1.83 & (3.35) & 2.83 & (1.82) & 48.0 & (3.20) & 7711 & (2.08) \\*
  VE & ms & 0.30 & (1.91,\,0.67) & 1.05 & (1.93,\,0.58) & 2.61 & (1.67,\,0.92) & 45.3 & (3.02,\,0.94) & 6670 & (1.80,\,0.86) \\*
  BC & ms & 0.17 & (2.88,\,0.6) & 0.60 & (2.53,\,0.6) & 0.54 & (1.50,\,0.2) & 44.5 & (11.0,\,1.0) & 5061 & (2.38,\,0.8) \\*
  F01 & s & {\textendash} &  & {\textendash} &  & {\textendash} &  & {\textendash} &  & 5.84 & (2.59,\,\faultoverbc{1.2},\,0.9) \\*
  F1 & ms & 0.22 & (3.20,\,\faultoverf{\textendash},\,0.7) & 1.82 & (4.76,\,\faultoverf{\textendash},\,1.7) & 2.32 & (2.64,\,\faultoverf{\textendash},\,0.9) & 44.7 & (11.0,\,\faultoverf{\textendash},\,1.0) & 12597 & (4.41,\,\faultoverf{2.2},\,1.9) \\
  \midrule
  VI & ms & 10.9 & (4.05) & 6.23 & (3.48) & 10.3 & (1.74) & 458 & (3.22) & 17861 & (1.29) \\*
  VE & ms & 4.60 & (1.71,\,0.42) & 3.66 & (2.04,\,0.59) & 9.97 & (1.68,\,0.97) & 499 & (3.51,\,1.09) & 20760 & (1.50,\,1.16) \\*
  BC & ms & 2.59 & (2.08,\,0.6) & 1.59 & (2.16,\,0.4) & 1.36 & (1.31,\,0.1) & 490 & (22.7,\,1.0) & 14340 & (2.16,\,0.7) \\*
  F01 & s & {\textendash} &  & {\textendash} &  & {\textendash} &  & {\textendash} &  & 20.2 & (2.62,\,\faultoverbc{1.4},\,1.0) \\*
  F1 & ms & 5.80 & (3.27,\,\faultoverf{\textendash},\,1.3) & 7.85 & (5.65,\,\faultoverf{\textendash},\,2.1) & 19.9 & (4.42,\,\faultoverf{\textendash},\,2.0) & 499 & (23.1,\,\faultoverf{\textendash},\,1.0) & 42149 & (4.38,\,\faultoverf{2.1},\,2.0) \\
  \midrule
  VI & ms & 36.1 & (4.37) & 19.7 & (4.02) & 50.2 & (1.74) & 1843 & (2.73) & 146901 & (1.40) \\*
  VE & ms & 14.0 & (1.69,\,0.39) & 10.6 & (2.16,\,0.54) & 45.0 & (1.56,\,0.90) & 1962 & (2.90,\,1.06) & 112357 & (1.07,\,0.76) \\*
  BC & ms & 8.14 & (2.16,\,0.6) & 5.16 & (2.35,\,0.5) & 4.20 & (1.20,\,0.1) & 1625 & (22.7,\,0.8) & 40562 & (2.04,\,0.4) \\*
  F01 & s & {\textendash} &  & {\textendash} &  & {\textendash} &  & 1.64 & (22.9,\,\faultoverbc{1.0},\,0.8) & 84.3 & (3.16,\,\faultoverbc{2.1},\,0.7) \\*
  F1 & ms & 16.5 & (3.26,\,\faultoverf{\textendash},\,1.2) & 34.8 & (8.39,\,\faultoverf{\textendash},\,3.3) & 82.3 & (3.91,\,\faultoverf{\textendash},\,1.8) & 1789 & (24.9,\,\faultoverf{1.1},\,0.9) & 212892 & (6.45,\,\faultoverf{2.5},\,1.9) \\
  \midrule
  VI & ms & 123 & (4.76) & 71.1 & (4.80) & 250 & (1.76) & 8206 & (2.90) & 868204 & (1.28) \\*
  VE & ms & 44.0 & (1.70,\,0.36) & 36.8 & (2.48,\,0.52) & 213 & (1.50,\,0.85) & 10294 & (3.64,\,1.25) & 398215 & (0.59,\,0.46) \\*
  BC & ms & 23.8 & (2.76,\,0.5) & 15.3 & (2.29,\,0.4) & 12.2 & (1.11,\,0.1) & 5861 & (22.5,\,0.6) & 125944 & (2.35,\,0.3) \\*
  F01 & s & {\textendash} &  & {\textendash} &  & {\textendash} &  & 5.99 & (22.9,\,\faultoverbc{1.0},\,0.6) & 275 & (3.95,\,\faultoverbc{2.2},\,0.7) \\*
  F1 & ms & 43.1 & (4.11,\,\faultoverf{\textendash},\,1.0) & 181 & (13.5,\,\faultoverf{\textendash},\,4.9) & 672 & (5.76,\,\faultoverf{\textendash},\,3.2) & 9533 & (35.8,\,\faultoverf{1.6},\,0.9) & 577977 & (7.20,\,\faultoverf{2.1},\,1.5) \\
  \midrule
  VI & s & 0.49 & (5.25) & 0.25 & (4.71) & 1.40 & (1.85) & 21.0 & (2.31) & 3132 & (0.82) \\*
  VE & s & 0.17 & (1.85,\,0.35) & 0.12 & (2.37,\,0.50) & 1.17 & (1.55,\,0.83) & 36.6 & (4.03,\,1.74) & 1560 & (0.41,\,0.50) \\*
  BC & ms & 102 & (4.44,\,0.6) & 49.2 & (2.13,\,0.4) & 33.4 & (1.07,\,0.0) & 18696 & (18.2,\,0.5) & 339684 & (2.42,\,0.2) \\*
  F01 & ms & {\textendash} &  & 123 & (3.54,\,\faultoverbc{2.5},\,1.0) & 77.3 & (1.14,\,\faultoverbc{2.3},\,0.1) & 19259 & (18.7,\,\faultoverbc{1.0},\,0.5) & 1622012 & (7.78,\,\faultoverbc{4.8},\,1.0) \\*
  F1 & s & 0.14 & (5.65,\,\faultoverf{\textendash},\,0.8) & 0.94 & (19.1,\,\faultoverf{7.6},\,7.6) & 7.05 & (11.5,\,\faultoverf{91.2},\,6.0) & 26.6 & (25.4,\,\faultoverf{1.4},\,0.7) & 2912 & (13.2,\,\faultoverf{1.8},\,1.9) \\
  \midrule
  VI & s & 1.95 & (5.43) & 0.90 & (4.66) & 6.30 & (1.72) & 56.5 & (2.77) &  &  \\*
  VE & s & 0.66 & (1.82,\,0.34) & 0.42 & (2.16,\,0.46) & 4.86 & (1.33,\,0.77) & 101 & (4.97,\,1.79) &  &  \\*
  BC & s & 0.33 & (8.24,\,0.5) & 0.15 & (1.89,\,0.4) & 0.11 & (1.06,\,0.0) & 66.2 & (37.8,\,0.7) &  &  \\*
  F01 & s & {\textendash} &  & 0.65 & (4.46,\,\faultoverbc{4.3},\,1.5) & 0.65 & (1.29,\,\faultoverbc{6.1},\,0.1) & 66.3 & (37.9,\,\faultoverbc{1.0},\,0.7) &  &  \\*
  F1 & s & 0.47 & (11.3,\,\faultoverf{\textendash},\,0.7) & 4.92 & (26.6,\,\faultoverf{7.6},\,11.8) & 41.2 & (18.4,\,\faultoverf{62.9},\,8.5) & 84.3 & (47.9,\,\faultoverf{1.3},\,0.8) &  &  \\
  \midrule
  VI & s & 7.53 & (5.43) & 3.43 & (4.79) & 31.3 & (1.57) & 193 & (2.10) &  &  \\*
  VE & s & 2.46 & (1.77,\,0.33) & 1.62 & (2.26,\,0.47) & 25.1 & (1.25,\,0.80) & 398 & (4.33,\,2.07) &  &  \\*
  BC & s & 1.40 & (18.5,\,0.6) & 0.59 & (1.92,\,0.4) & 0.30 & (1.04,\,0.0) & 183 & (29.3,\,0.5) &  &  \\*
  F01 & s & {\textendash} &  & 2.81 & (5.03,\,\faultoverbc{4.8},\,1.7) & 8.06 & (1.73,\,\faultoverbc{26.6},\,0.3) & 183 & (29.2,\,\faultoverbc{1.0},\,0.5) &  &  \\*
  F1 & s & 1.89 & (24.7,\,\faultoverf{\textendash},\,0.8) & 26.0 & (37.4,\,\faultoverf{9.2},\,16.1) & 306 & (28.4,\,\faultoverf{38.0},\,12.2) & 384 & (60.1,\,\faultoverf{2.1},\,1.0) &  &  \\
  \midrule
  VI & s & 29.8 & (5.57) & 13.5 & (5.31) & 353 & (1.56) &  &  &  &  \\*
  VE & s & 9.53 & (1.78,\,0.32) & 6.63 & (2.60,\,0.49) & 243 & (1.08,\,0.69) &  &  &  &  \\*
  BC & s & 5.57 & (41.4,\,0.6) & 1.93 & (1.81,\,0.3) & 0.95 & (1.03,\,0.0) &  &  &  &  \\*
  F01 & s & 5.97 & (44.2,\,\faultoverbc{1.1},\,0.6) & 17.5 & (7.94,\,\faultoverbc{9.1},\,2.6) & 128 & (3.68,\,\faultoverbc{134},\,0.5) &  &  &  &  \\*
  F1 & s & 7.11 & (52.5,\,\faultoverf{1.2},\,0.7) & 128 & (51.5,\,\faultoverf{7.3},\,19.4) & 3041 & (64.8,\,\faultoverf{23.8},\,12.5) &  &  &  &  \\
  \midrule
  VI & s & 120 & (5.62) & 57.3 & (5.37) & 1002 & (1.36) &  &  &  &  \\*
  VE & s & 38.0 & (1.78,\,0.32) & 25.7 & (2.40,\,0.45) & 673 & (0.92,\,0.67) &  &  &  &  \\*
  BC & s & 14.1 & (54.7,\,0.4) & 6.64 & (1.68,\,0.3) & 3.35 & (1.03,\,0.0) &  &  &  &  \\*
  F01 & s & 16.3 & (63.0,\,\faultoverbc{1.2},\,0.4) & 118 & (12.1,\,\faultoverbc{17.8},\,4.6) & 1293 & (9.12,\,\faultoverbc{386},\,1.9) &  &  &  &  \\*
  F1 & s & 19.9 & (76.6,\,\faultoverf{1.2},\,0.5) & 706 & (67.2,\,\faultoverf{6.0},\,27.5) & {\textsc{dnf}} &  &  &  &  &  \\
  \midrule
  VI & s & 483 & (5.60) &  &  &  &  &  &  &  &  \\*
  VE & s & 154 & (1.78,\,0.32) &  &  &  &  &  &  &  &  \\*
  BC & s & 26.8 & (47.1,\,0.2) &  &  &  &  &  &  &  &  \\*
  F01 & s & 33.7 & (59.1,\,\faultoverbc{1.3},\,0.2) &  &  &  &  &  &  &  &  \\*
  F1 & s & 51.9 & (90.4,\,\faultoverf{1.5},\,0.3) &  &  &  &  &  &  &  &  \\
  \midrule
  VI & s & 1982 & (5.70) &  &  &  &  &  &  &  &  \\*
  VE & s & 661 & (1.90,\,0.33) &  &  &  &  &  &  &  &  \\*
  BC & s & 51.7 & (37.9,\,0.1) &  &  &  &  &  &  &  &  \\*
  F01 & s & 89.3 & (64.8,\,\faultoverbc{1.7},\,0.1) &  &  &  &  &  &  &  &  \\*
  F1 & s & 164 & (118,\,\faultoverf{1.8},\,0.2) &  &  &  &  &  &  &  &  \\
  \bottomrule
\end{longtable}}

%% file: appendix_heuristics.tex
\section{Heuristics}\label{app:heuristics}

We measure per family the effect of the heuristics (\Cref{tab:heur:legend}) on the two fastest algorithms, excluding \texttt{netgen\_deg}, with numbers being the medians over the five instances.
We measured roughly every second size.
The baseline is our solver with default settings; times are the CPU time of initialisation and main loop.
A cell shows the median heuristic time, the median baseline time (\textit{Calib.}), and the median of the five per-instance quotients (\textit{Ratio}, $\neq$ ratio of median heuristic and baseline time).

A star marks ratios $\leq 1$ where at least four instances were faster by more than the noise of the baseline; the smallest starred ratio of a size is boxed.
The row \textit{stack} switches on all starred heuristics of that size.
A heuristic that did not help anywhere, i.e.\ without any star, is omitted from the table of that family and algorithm, unless the paper body explicitly refers to it.
The latter are marked with a dagger.
\Cref{tab:heur:legend} lists all heuristics tried.
Full data can be found in the extended version of this paper~\cite{AbdulazizAmmerMCFOlderVersion}.
Rows named \textit{no \ldots} switch a default setting off; \textendash{} means not measured and \textsc{dnf} not finished within two hours.

\input{baselines_solver_comparison/heuristics_latex/legend}

\begin{heuristictables}
\input{baselines_solver_comparison/heuristics_latex/netgen_8_ns}
\input{baselines_solver_comparison/heuristics_latex/netgen_8_cos}
\input{baselines_solver_comparison/heuristics_latex/netgen_sr_ns}
\input{baselines_solver_comparison/heuristics_latex/netgen_sr_cos}
\input{baselines_solver_comparison/heuristics_latex/goto_8_cos}
\input{baselines_solver_comparison/heuristics_latex/goto_sr_ns}
\input{baselines_solver_comparison/heuristics_latex/goto_sr_cos}
\input{baselines_solver_comparison/heuristics_latex/grid_wide_ns}
\input{baselines_solver_comparison/heuristics_latex/grid_wide_cos}
\input{baselines_solver_comparison/heuristics_latex/grid_square_ns}
\input{baselines_solver_comparison/heuristics_latex/grid_square_cos}
\input{baselines_solver_comparison/heuristics_latex/grid_long_cas}
\input{baselines_solver_comparison/heuristics_latex/grid_long_ssp}
\input{baselines_solver_comparison/heuristics_latex/road_paths_cas}
\input{baselines_solver_comparison/heuristics_latex/road_paths_ssp}
\input{baselines_solver_comparison/heuristics_latex/road_flow_cas}
\input{baselines_solver_comparison/heuristics_latex/road_flow_ssp}
\input{baselines_solver_comparison/heuristics_latex/vision_rnd_ns}
\input{baselines_solver_comparison/heuristics_latex/vision_rnd_cos}
\input{baselines_solver_comparison/heuristics_latex/vision_prop_ns}
\input{baselines_solver_comparison/heuristics_latex/vision_prop_cos}

\input{baselines_solver_comparison/heuristics_latex/gridgen_8_ns}
\input{baselines_solver_comparison/heuristics_latex/gridgen_8_cos}
\input{baselines_solver_comparison/heuristics_latex/gridgen_sr_ns}
\input{baselines_solver_comparison/heuristics_latex/gridgen_sr_cos}
\input{baselines_solver_comparison/heuristics_latex/gridgen_deg_ns}
\input{baselines_solver_comparison/heuristics_latex/gridgen_deg_cos}
\input{baselines_solver_comparison/heuristics_latex/netgen_lo_8_ns}
\input{baselines_solver_comparison/heuristics_latex/netgen_lo_8_cos}
\input{baselines_solver_comparison/heuristics_latex/netgen_lo_sr_ns}
\input{baselines_solver_comparison/heuristics_latex/netgen_lo_sr_cos}
\input{baselines_solver_comparison/heuristics_latex/vision_inv_ns}
\input{baselines_solver_comparison/heuristics_latex/vision_inv_cos}

\input{baselines_solver_comparison/heuristics_latex/goto_8_ns}
\heuristicpair{\input{baselines_solver_comparison/heuristics_latex/goto_8_cas}}%
              {\input{baselines_solver_comparison/heuristics_latex/grid_square_cas}}
\end{heuristictables}

%% file: baselines_solver_comparison/heuristics_latex/legend.tex
{\texttablesetup\setlength{\LTcapwidth}{\textwidth}
\begin{longtable}{@{}>{\tablefont\raggedright}p{0.18\textwidth} >{\tablefont}p{0.09\textwidth} >{\tablefont}p{0.69\textwidth}@{}}
  \caption{Heuristics for the oracles and their description.}
  \label{tab:heur:legend}\\
    \toprule
    {Name} & {Alg.} & {Setting} \\
    \midrule
  \endfirsthead
  discharge & COS & after a partial augmentation the active node is not abandoned but further paths are pushed out of it until its excess is gone, i.e.\ the discharge operation of push-relabel~\cite{GoldbergTarjanPushRelabel} applied to partial augment-relabel; this is the blocking augment-relabel of the main text \\ \addlinespace[2pt]
  highest excess & COS & discharge, but the next active node is the one with the largest excess instead of the next one in FIFO order~\cite{GoldbergTarjanPushRelabel} \\ \addlinespace[2pt]
  $\alpha = 12$, $\alpha = 20$ & COS & the factor by which the error bound $\varepsilon$ is divided after each scaling phase~\cite{GoldbergTarjanCostScaling}; LEMON uses $16$, so $12$ and $20$ are one step either side of it \\ \addlinespace[2pt]
  arc fixing & COS & speculative arc fixing~\cite{GoldbergCS2}: arcs whose reduced cost is far enough from zero are removed from the scan \\ \addlinespace[2pt]
  arc fixing + renumb. & COS & arc fixing, and the arcs that remain are periodically renumbered into contiguous memory \\ \addlinespace[2pt]
  path length $\ell = 2$, path length $\ell = 8$ & COS & partial augment-relabel~\cite{GoldbergPartialAugmentRelabel} builds admissible paths of at most $\ell$ arcs and pushes along them; LEMON fixes $\ell = 4$ \\ \addlinespace[2pt]
  cost GCD & COS & all costs are divided by their greatest common divisor before solving \\ \addlinespace[2pt]
  anti-stalling & NS & one of our own entering-arc rules, switched on as soon as one degenerate pivot has occurred, in place of the block search \\ \addlinespace[2pt]
  no arc mixing & NS & LEMON interleaves the arc array so that the block search samples arcs spread over the graph; this switches the interleaving off, and the block search scans the arcs in input order \\ \addlinespace[2pt]
  renumbering & all & the periodic vertex reordering of the implementation section: every so many iterations the nodes are renumbered in DFS order of the current spanning tree (NS) or of the search tree (COS, CAS, SSP), for cache locality \\ \addlinespace[2pt]
  factor $2$, factor $8$ & CAS & the factor by which the scaling parameter $\Delta$ is divided after each phase~\cite{EdmondsKarpScalingFlows}; LEMON uses $4$ \\ \addlinespace[2pt]
  radix heap & CAS, SSP & a radix heap as the priority queue of the shortest-path searches instead of LEMON's binary heap \\ \addlinespace[2pt]
  hot queue & CAS, SSP & a hot queue~\cite{CherkasskyPriorityQueues} as the priority queue of the shortest-path searches \\ \addlinespace[2pt]
  multi-source Dijkstra & CAS, SSP & one shortest-path search from all nodes with excess at once instead of one search per source \\ \addlinespace[2pt]
  blocking flow & CAS, SSP & after the search settles everything reachable, a blocking flow in the sense of Dinic~\cite{dinicsAlgorithm} is pushed over the tight arcs; it extends multi-source Dijkstra and is measured against that setting, not against the baseline \\ \addlinespace[2pt]
  label reuse & CAS, SSP & the distance labels of one phase are carried into the next phase as a starting potential instead of being recomputed \\ \addlinespace[2pt]
  node presolve & all & the node presolving of the implementation section, which contracts zero-supply nodes of degree at most two before the C++ core is entered \\ \addlinespace[2pt]
  arc presolve & all & the arc presolving of the implementation section, which removes zero-capacity arcs and merges parallel arcs of equal cost before the C++ core is entered \\ \addlinespace[2pt]
  reverse nodes & COS & the nodes are numbered in reverse input order; the COS baseline does not reverse the nodes \\ \addlinespace[2pt]
  reverse core arcs & COS & the arcs of the residual graph in CSR format are numbered in reverse order, in addition to the arc reversal of the baseline \\ \addlinespace[2pt]
  no node reversal & NS, CAS, SSP & the nodes keep their input order; the baselines of these algorithms number them in reverse \\ \addlinespace[2pt]
  no arc reversal & all & the arcs keep their input order; all four baselines number them in reverse \\ \addlinespace[2pt]
  stack & all & every heuristic that helped on its own at this size, switched on together; where two of them set the same parameter to different values, the faster one is kept \\ \addlinespace[2pt]
  \bottomrule
\end{longtable}}

%% file: baselines_solver_comparison/heuristics_latex/netgen_8_ns.tex
\heuristictable{Heuristics on \texttt{netgen\_8} under NS.}%
  {tab:heur:netgen_8:ns}%
  {@{}>{\tablefont}l@{\extracolsep{\heuristicgroupsep}}>{\tablefont}r@{\extracolsep{\heuristicgap{1}}}>{\tablefont}r@{\extracolsep{0pt}\hspace{\fullboxout}}>{\tablefont}l@{\extracolsep{\heuristicgap{1}}}>{\tablefont}r@{\extracolsep{\heuristicgroupsep}}>{\tablefont}r@{\extracolsep{\heuristicgap{2}}}>{\tablefont}r@{\extracolsep{0pt}\hspace{\fullboxout}}>{\tablefont}l@{\extracolsep{\heuristicgap{2}}}>{\tablefont}r@{\extracolsep{\heuristicgroupsep}}>{\tablefont}r@{\extracolsep{\heuristicgap{3}}}>{\tablefont}r@{\extracolsep{0pt}\hspace{\fullboxout}}>{\tablefont}l@{\extracolsep{\heuristicgap{3}}}>{\tablefont}r@{\extracolsep{\heuristicgroupsep}}>{\tablefont}r@{\extracolsep{\heuristicgap{4}}}>{\tablefont}r@{\extracolsep{0pt}\hspace{\fullboxout}}>{\tablefont}l@{\extracolsep{\heuristicgap{4}}}>{\tablefont}r@{}}{%
    \toprule
    $n$, $m$ & \multicolumn{4}{>{\tablefont}c}{\heuristichead{1}{$2^{13}$, $2^{16}$\,[ms]}} & \multicolumn{4}{>{\tablefont}c}{\heuristichead{2}{$2^{16}$, $2^{19}$\,[s]}} & \multicolumn{4}{>{\tablefont}c}{\heuristichead{3}{$2^{19}$, $2^{22}$\,[s]}} & \multicolumn{4}{>{\tablefont}c}{\heuristichead{4}{$2^{21}$, $2^{24}$\,[s]}} \\
    \cmidrule{2-5}\cmidrule{6-9}\cmidrule{10-13}\cmidrule{14-17}
    Heuristic & Time & \multicolumn{2}{>{\tablefont}c}{Ratio} & Calib. & Time & \multicolumn{2}{>{\tablefont}c}{Ratio} & Calib. & Time & \multicolumn{2}{>{\tablefont}c}{Ratio} & Calib. & Time & \multicolumn{2}{>{\tablefont}c}{Ratio} & Calib. \\
    \midrule
  }{%
  renumbering & 43.8 & \fullbox{0.941} & * & 45.7 & 1.003 & \fullbox{0.813} & * & 1.240 & 47.687 & 1.323 &  & 34.835 & 679.802 & 2.065 &  & 337.474 \\
  no node reversal & 45.8 & 1.002 &  & 45.7 & 1.129 & 0.975 &  & 1.240 & 36.070 & 1.006 &  & 34.835 & 309.593 & \fullbox{0.951} & * & 337.474 \\
  }

%% file: baselines_solver_comparison/heuristics_latex/netgen_8_cos.tex
\heuristictable{Heuristics on \texttt{netgen\_8} under COS.}%
  {tab:heur:netgen_8:cos}%
  {@{}>{\tablefont}l@{\extracolsep{\heuristicgroupsep}}>{\tablefont}r@{\extracolsep{\heuristicgap{1}}}>{\tablefont}r@{\extracolsep{0pt}\hspace{\fullboxout}}>{\tablefont}l@{\extracolsep{\heuristicgap{1}}}>{\tablefont}r@{\extracolsep{\heuristicgroupsep}}>{\tablefont}r@{\extracolsep{\heuristicgap{2}}}>{\tablefont}r@{\extracolsep{0pt}\hspace{\fullboxout}}>{\tablefont}l@{\extracolsep{\heuristicgap{2}}}>{\tablefont}r@{\extracolsep{\heuristicgroupsep}}>{\tablefont}r@{\extracolsep{\heuristicgap{3}}}>{\tablefont}r@{\extracolsep{0pt}\hspace{\fullboxout}}>{\tablefont}l@{\extracolsep{\heuristicgap{3}}}>{\tablefont}r@{\extracolsep{\heuristicgroupsep}}>{\tablefont}r@{\extracolsep{\heuristicgap{4}}}>{\tablefont}r@{\extracolsep{0pt}\hspace{\fullboxout}}>{\tablefont}l@{\extracolsep{\heuristicgap{4}}}>{\tablefont}r@{}}{%
    \toprule
    $n$, $m$ & \multicolumn{4}{>{\tablefont}c}{\heuristichead{1}{$2^{13}$, $2^{16}$\,[ms]}} & \multicolumn{4}{>{\tablefont}c}{\heuristichead{2}{$2^{16}$, $2^{19}$\,[ms]}} & \multicolumn{4}{>{\tablefont}c}{\heuristichead{3}{$2^{19}$, $2^{22}$\,[s]}} & \multicolumn{4}{>{\tablefont}c}{\heuristichead{4}{$2^{21}$, $2^{24}$\,[s]}} \\
    \cmidrule{2-5}\cmidrule{6-9}\cmidrule{10-13}\cmidrule{14-17}
    Heuristic & Time & \multicolumn{2}{>{\tablefont}c}{Ratio} & Calib. & Time & \multicolumn{2}{>{\tablefont}c}{Ratio} & Calib. & Time & \multicolumn{2}{>{\tablefont}c}{Ratio} & Calib. & Time & \multicolumn{2}{>{\tablefont}c}{Ratio} & Calib. \\
    \midrule
  }{%
  discharge & 58.9 & 1.000 &  & 58.5 & 649.0 & 1.021 &  & 635.5 & 9.512 & 1.012 &  & 9.582 & 54.889 & 0.926 & * & 54.897 \\
  $\alpha = 20$ & 56.2 & 0.925 & * & 58.5 & 560.0 & 0.876 & * & 635.5 & 8.987 & 0.938 &  & 9.582 & 55.947 & 1.019 &  & 54.897 \\
  $\alpha = 12$ & 57.5 & 1.024 &  & 58.5 & 551.4 & \fullbox{0.844} & * & 635.5 & 9.159 & 0.955 &  & 9.582 & 59.587 & 0.872 &  & 54.897 \\
  reverse nodes & 58.1 & 0.994 &  & 58.5 & 621.8 & 0.941 & * & 635.5 & 9.101 & 0.913 & * & 9.582 & 60.200 & 1.035 &  & 54.897 \\
  reverse core arcs & 58.8 & 0.976 & * & 58.5 & 618.1 & 0.954 & * & 635.5 & 8.667 & 0.922 & * & 9.582 & 58.491 & 1.013 &  & 54.897 \\
  path length $\ell = 8$ & 52.0 & \fullbox{0.900} & * & 58.2 & 543.8 & 0.869 & * & 638.3 & 9.024 & \fullbox{0.890} & * & 10.905 & 53.336 & 0.923 & * & 59.592 \\
  \heuristicrule{17}
  stack & 53.5 & 0.903 & * & 58.6 & 539.2 & 0.850 & * & 627.9 & 9.318 & 0.895 & * & 10.090 & 54.761 & \fullbox{0.892} & * & 67.272 \\
  \heuristicrule{17}
  \multicolumn{17}{@{}>{\tablefont}l}{\emph{Never helpful (ratio only):}} \\*
  path length $\ell = 2$ &  & 1.114 & \textdagger &  &  & 1.052 & \textdagger &  &  & 1.047 & \textdagger &  &  & 1.145 & \textdagger &  \\
  }

%% file: baselines_solver_comparison/heuristics_latex/netgen_sr_ns.tex
\heuristictable{Heuristics on \texttt{netgen\_sr} under NS.}%
  {tab:heur:netgen_sr:ns}%
  {@{}>{\tablefont}l@{\extracolsep{\heuristicgroupsep}}>{\tablefont}r@{\extracolsep{\heuristicgap{1}}}>{\tablefont}r@{\extracolsep{0pt}\hspace{\fullboxout}}>{\tablefont}l@{\extracolsep{\heuristicgap{1}}}>{\tablefont}r@{\extracolsep{\heuristicgroupsep}}>{\tablefont}r@{\extracolsep{\heuristicgap{2}}}>{\tablefont}r@{\extracolsep{0pt}\hspace{\fullboxout}}>{\tablefont}l@{\extracolsep{\heuristicgap{2}}}>{\tablefont}r@{\extracolsep{\heuristicgroupsep}}>{\tablefont}r@{\extracolsep{\heuristicgap{3}}}>{\tablefont}r@{\extracolsep{0pt}\hspace{\fullboxout}}>{\tablefont}l@{\extracolsep{\heuristicgap{3}}}>{\tablefont}r@{\extracolsep{\heuristicgroupsep}}>{\tablefont}r@{\extracolsep{\heuristicgap{4}}}>{\tablefont}r@{\extracolsep{0pt}\hspace{\fullboxout}}>{\tablefont}l@{\extracolsep{\heuristicgap{4}}}>{\tablefont}r@{}}{%
    \toprule
    $n$, $m$ & \multicolumn{4}{>{\tablefont}c}{\heuristichead{1}{$2^{10}$, $2^{15}$\,[ms]}} & \multicolumn{4}{>{\tablefont}c}{\heuristichead{2}{$2^{12}$, $2^{18}$\,[ms]}} & \multicolumn{4}{>{\tablefont}c}{\heuristichead{3}{$2^{14}$, $2^{21}$\,[ms]}} & \multicolumn{4}{>{\tablefont}c}{\heuristichead{4}{$2^{16}$, $2^{24}$\,[s]}} \\
    \cmidrule{2-5}\cmidrule{6-9}\cmidrule{10-13}\cmidrule{14-17}
    Heuristic & Time & \multicolumn{2}{>{\tablefont}c}{Ratio} & Calib. & Time & \multicolumn{2}{>{\tablefont}c}{Ratio} & Calib. & Time & \multicolumn{2}{>{\tablefont}c}{Ratio} & Calib. & Time & \multicolumn{2}{>{\tablefont}c}{Ratio} & Calib. \\
    \midrule
  }{%
  no arc reversal & 4.9 & 0.974 & * & 5.1 & 55.2 & 1.070 &  & 53.5 & 787.8 & 1.017 &  & 751.4 & 11.831 & 1.076 &  & 11.570 \\
  no arc mixing & 4.8 & 0.936 & * & 5.1 & 49.9 & \fullbox{0.946} & * & 53.5 & 704.8 & \fullbox{0.930} & * & 751.4 & 10.876 & \fullbox{0.957} & * & 11.570 \\
  \heuristicrule{17}
  stack & 4.4 & \fullbox{0.896} & * & 5.0 & \multicolumn{4}{>{\tablefont}c}{{\textendash}} & \multicolumn{4}{>{\tablefont}c}{{\textendash}} & \multicolumn{4}{>{\tablefont}c}{{\textendash}} \\
  }

%% file: baselines_solver_comparison/heuristics_latex/netgen_sr_cos.tex
\heuristictable{Heuristics on \texttt{netgen\_sr} under COS.}%
  {tab:heur:netgen_sr:cos}%
  {@{}>{\tablefont}l@{\extracolsep{\heuristicgroupsep}}>{\tablefont}r@{\extracolsep{\heuristicgap{1}}}>{\tablefont}r@{\extracolsep{0pt}\hspace{\fullboxout}}>{\tablefont}l@{\extracolsep{\heuristicgap{1}}}>{\tablefont}r@{\extracolsep{\heuristicgroupsep}}>{\tablefont}r@{\extracolsep{\heuristicgap{2}}}>{\tablefont}r@{\extracolsep{0pt}\hspace{\fullboxout}}>{\tablefont}l@{\extracolsep{\heuristicgap{2}}}>{\tablefont}r@{\extracolsep{\heuristicgroupsep}}>{\tablefont}r@{\extracolsep{\heuristicgap{3}}}>{\tablefont}r@{\extracolsep{0pt}\hspace{\fullboxout}}>{\tablefont}l@{\extracolsep{\heuristicgap{3}}}>{\tablefont}r@{\extracolsep{\heuristicgroupsep}}>{\tablefont}r@{\extracolsep{\heuristicgap{4}}}>{\tablefont}r@{\extracolsep{0pt}\hspace{\fullboxout}}>{\tablefont}l@{\extracolsep{\heuristicgap{4}}}>{\tablefont}r@{}}{%
    \toprule
    $n$, $m$ & \multicolumn{4}{>{\tablefont}c}{\heuristichead{1}{$2^{10}$, $2^{15}$\,[ms]}} & \multicolumn{4}{>{\tablefont}c}{\heuristichead{2}{$2^{12}$, $2^{18}$\,[ms]}} & \multicolumn{4}{>{\tablefont}c}{\heuristichead{3}{$2^{14}$, $2^{21}$\,[s]}} & \multicolumn{4}{>{\tablefont}c}{\heuristichead{4}{$2^{16}$, $2^{24}$\,[s]}} \\
    \cmidrule{2-5}\cmidrule{6-9}\cmidrule{10-13}\cmidrule{14-17}
    Heuristic & Time & \multicolumn{2}{>{\tablefont}c}{Ratio} & Calib. & Time & \multicolumn{2}{>{\tablefont}c}{Ratio} & Calib. & Time & \multicolumn{2}{>{\tablefont}c}{Ratio} & Calib. & Time & \multicolumn{2}{>{\tablefont}c}{Ratio} & Calib. \\
    \midrule
  }{%
  no arc reversal & 12.2 & 0.995 &  & 12.2 & 94.1 & 1.013 &  & 92.6 & 1.577 & 1.050 &  & 1.501 & 12.924 & \fullbox{0.972} & * & 13.397 \\
  path length $\ell = 2$ & 12.2 & 1.023 &  & 12.2 & 85.0 & \fullbox{0.935} & * & 92.3 & 1.481 & 1.012 &  & 1.524 & 14.650 & 1.053 &  & 13.795 \\
  \heuristicrule{17}
  \multicolumn{17}{@{}>{\tablefont}l}{\emph{Never helpful (ratio only):}} \\*
  path length $\ell = 8$ &  & 0.991 &  &  &  & 1.003 &  &  &  & 1.009 &  &  &  & 1.015 &  &  \\
  }

%% file: baselines_solver_comparison/heuristics_latex/goto_8_cos.tex
\heuristictable{Heuristics on \texttt{goto\_8} under COS.}%
  {tab:heur:goto_8:cos}%
  {@{}>{\tablefont}l@{\extracolsep{\heuristicgroupsep}}>{\tablefont}r@{\extracolsep{\heuristicgap{1}}}>{\tablefont}r@{\extracolsep{0pt}\hspace{\fullboxout}}>{\tablefont}l@{\extracolsep{\heuristicgap{1}}}>{\tablefont}r@{\extracolsep{\heuristicgroupsep}}>{\tablefont}r@{\extracolsep{\heuristicgap{2}}}>{\tablefont}r@{\extracolsep{0pt}\hspace{\fullboxout}}>{\tablefont}l@{\extracolsep{\heuristicgap{2}}}>{\tablefont}r@{\extracolsep{\heuristicgroupsep}}>{\tablefont}r@{\extracolsep{\heuristicgap{3}}}>{\tablefont}r@{\extracolsep{0pt}\hspace{\fullboxout}}>{\tablefont}l@{\extracolsep{\heuristicgap{3}}}>{\tablefont}r@{\extracolsep{\heuristicgroupsep}}>{\tablefont}r@{\extracolsep{\heuristicgap{4}}}>{\tablefont}r@{\extracolsep{0pt}\hspace{\fullboxout}}>{\tablefont}l@{\extracolsep{\heuristicgap{4}}}>{\tablefont}r@{}}{%
    \toprule
    $n$, $m$ & \multicolumn{4}{>{\tablefont}c}{\heuristichead{1}{$2^{13}$, $2^{16}$\,[ms]}} & \multicolumn{4}{>{\tablefont}c}{\heuristichead{2}{$2^{16}$, $2^{19}$\,[s]}} & \multicolumn{4}{>{\tablefont}c}{\heuristichead{3}{$2^{19}$, $2^{22}$\,[s]}} & \multicolumn{4}{>{\tablefont}c}{\heuristichead{4}{$2^{21}$, $2^{24}$\,[s]}} \\
    \cmidrule{2-5}\cmidrule{6-9}\cmidrule{10-13}\cmidrule{14-17}
    Heuristic & Time & \multicolumn{2}{>{\tablefont}c}{Ratio} & Calib. & Time & \multicolumn{2}{>{\tablefont}c}{Ratio} & Calib. & Time & \multicolumn{2}{>{\tablefont}c}{Ratio} & Calib. & Time & \multicolumn{2}{>{\tablefont}c}{Ratio} & Calib. \\
    \midrule
  }{%
  discharge & 284.6 & 1.000 &  & 284.6 & 5.229 & 0.997 &  & 5.322 & 362.635 & 0.876 & * & 414.385 & 851.367 & 0.968 &  & 822.708 \\
  $\alpha = 20$ & 287.0 & 1.037 &  & 284.6 & 5.293 & 0.985 &  & 5.322 & 308.083 & \fullbox{0.743} & * & 414.385 & 786.039 & 0.908 & * & 822.708 \\
  reverse nodes & 284.8 & 1.009 &  & 284.6 & 5.426 & 1.020 &  & 5.322 & 424.154 & 0.934 & * & 414.385 & 798.104 & 1.015 &  & 822.708 \\
  reverse core arcs & 264.8 & \fullbox{0.930} & * & 284.6 & 5.233 & 0.983 &  & 5.322 & 421.000 & 0.970 &  & 414.385 & 889.566 & 1.116 &  & 822.708 \\
  path length $\ell = 8$ & 304.0 & 1.097 &  & 279.5 & 5.701 & 1.004 &  & 5.366 & 388.730 & 0.930 & * & 422.067 & 748.474 & 0.920 & * & 813.137 \\
  \heuristicrule{17}
  stack & \multicolumn{4}{>{\tablefont}c}{{\textendash}} & \multicolumn{4}{>{\tablefont}c}{{\textendash}} & 291.743 & 0.779 & * & 379.935 & 705.467 & \fullbox{0.850} & * & 831.300 \\
  \heuristicrule{17}
  \multicolumn{17}{@{}>{\tablefont}l}{\emph{Never helpful (ratio only):}} \\*
  path length $\ell = 2$ &  & 1.054 & \textdagger &  &  & 1.097 & \textdagger &  &  & 1.029 & \textdagger &  &  & 1.320 & \textdagger &  \\
  }

%% file: baselines_solver_comparison/heuristics_latex/goto_sr_ns.tex
\heuristictable{Heuristics on \texttt{goto\_sr} under NS.}%
  {tab:heur:goto_sr:ns}%
  {@{}>{\tablefont}l@{\extracolsep{\heuristicgroupsep}}>{\tablefont}r@{\extracolsep{\heuristicgap{1}}}>{\tablefont}r@{\extracolsep{0pt}\hspace{\fullboxout}}>{\tablefont}l@{\extracolsep{\heuristicgap{1}}}>{\tablefont}r@{\extracolsep{\heuristicgroupsep}}>{\tablefont}r@{\extracolsep{\heuristicgap{2}}}>{\tablefont}r@{\extracolsep{0pt}\hspace{\fullboxout}}>{\tablefont}l@{\extracolsep{\heuristicgap{2}}}>{\tablefont}r@{\extracolsep{\heuristicgroupsep}}>{\tablefont}r@{\extracolsep{\heuristicgap{3}}}>{\tablefont}r@{\extracolsep{0pt}\hspace{\fullboxout}}>{\tablefont}l@{\extracolsep{\heuristicgap{3}}}>{\tablefont}r@{\extracolsep{\heuristicgroupsep}}>{\tablefont}r@{\extracolsep{\heuristicgap{4}}}>{\tablefont}r@{\extracolsep{0pt}\hspace{\fullboxout}}>{\tablefont}l@{\extracolsep{\heuristicgap{4}}}>{\tablefont}r@{}}{%
    \toprule
    $n$, $m$ & \multicolumn{4}{>{\tablefont}c}{\heuristichead{1}{$2^{10}$, $2^{15}$\,[ms]}} & \multicolumn{4}{>{\tablefont}c}{\heuristichead{2}{$2^{12}$, $2^{18}$\,[ms]}} & \multicolumn{4}{>{\tablefont}c}{\heuristichead{3}{$2^{14}$, $2^{21}$\,[s]}} & \multicolumn{4}{>{\tablefont}c}{\heuristichead{4}{$2^{16}$, $2^{24}$\,[s]}} \\
    \cmidrule{2-5}\cmidrule{6-9}\cmidrule{10-13}\cmidrule{14-17}
    Heuristic & Time & \multicolumn{2}{>{\tablefont}c}{Ratio} & Calib. & Time & \multicolumn{2}{>{\tablefont}c}{Ratio} & Calib. & Time & \multicolumn{2}{>{\tablefont}c}{Ratio} & Calib. & Time & \multicolumn{2}{>{\tablefont}c}{Ratio} & Calib. \\
    \midrule
  }{%
  arc presolve & 29.5 & 0.997 &  & 29.5 & 757.7 & 1.011 &  & 746.1 & 20.139 & 0.987 &  & 20.462 & 750.857 & 0.824 & * & 888.173 \\
  no arc mixing & 30.8 & 1.047 &  & 29.5 & 753.7 & 1.010 &  & 746.1 & 19.794 & \fullbox{0.968} & * & 20.462 & 657.247 & \fullbox{0.763} & * & 888.173 \\
  \heuristicrule{17}
  stack & \multicolumn{4}{>{\tablefont}c}{{\textendash}} & \multicolumn{4}{>{\tablefont}c}{{\textendash}} & \multicolumn{4}{>{\tablefont}c}{{\textendash}} & 705.479 & 0.802 & * & 877.634 \\
  }

%% file: baselines_solver_comparison/heuristics_latex/goto_sr_cos.tex
\heuristictable{Heuristics on \texttt{goto\_sr} under COS.}%
  {tab:heur:goto_sr:cos}%
  {@{}>{\tablefont}l@{\extracolsep{\heuristicgroupsep}}>{\tablefont}r@{\extracolsep{\heuristicgap{1}}}>{\tablefont}r@{\extracolsep{0pt}\hspace{\fullboxout}}>{\tablefont}l@{\extracolsep{\heuristicgap{1}}}>{\tablefont}r@{\extracolsep{\heuristicgroupsep}}>{\tablefont}r@{\extracolsep{\heuristicgap{2}}}>{\tablefont}r@{\extracolsep{0pt}\hspace{\fullboxout}}>{\tablefont}l@{\extracolsep{\heuristicgap{2}}}>{\tablefont}r@{\extracolsep{\heuristicgroupsep}}>{\tablefont}r@{\extracolsep{\heuristicgap{3}}}>{\tablefont}r@{\extracolsep{0pt}\hspace{\fullboxout}}>{\tablefont}l@{\extracolsep{\heuristicgap{3}}}>{\tablefont}r@{\extracolsep{\heuristicgroupsep}}>{\tablefont}r@{\extracolsep{\heuristicgap{4}}}>{\tablefont}r@{\extracolsep{0pt}\hspace{\fullboxout}}>{\tablefont}l@{\extracolsep{\heuristicgap{4}}}>{\tablefont}r@{}}{%
    \toprule
    $n$, $m$ & \multicolumn{4}{>{\tablefont}c}{\heuristichead{1}{$2^{10}$, $2^{15}$\,[ms]}} & \multicolumn{4}{>{\tablefont}c}{\heuristichead{2}{$2^{12}$, $2^{18}$\,[ms]}} & \multicolumn{4}{>{\tablefont}c}{\heuristichead{3}{$2^{14}$, $2^{21}$\,[s]}} & \multicolumn{4}{>{\tablefont}c}{\heuristichead{4}{$2^{16}$, $2^{24}$\,[s]}} \\
    \cmidrule{2-5}\cmidrule{6-9}\cmidrule{10-13}\cmidrule{14-17}
    Heuristic & Time & \multicolumn{2}{>{\tablefont}c}{Ratio} & Calib. & Time & \multicolumn{2}{>{\tablefont}c}{Ratio} & Calib. & Time & \multicolumn{2}{>{\tablefont}c}{Ratio} & Calib. & Time & \multicolumn{2}{>{\tablefont}c}{Ratio} & Calib. \\
    \midrule
  }{%
  arc fixing & 72.6 & 1.052 &  & 69.5 & 696.4 & 1.012 &  & 691.1 & 14.784 & 1.035 &  & 15.012 & 195.977 & 0.954 & * & 199.692 \\
  $\alpha = 12$ & 67.2 & \fullbox{0.967} & * & 69.5 & 635.1 & 0.919 & * & 691.1 & 13.878 & 0.959 & * & 15.012 & 187.560 & 0.939 & * & 199.692 \\
  reverse core arcs & 70.6 & 1.016 &  & 69.5 & 676.1 & 0.977 & * & 691.1 & 13.370 & 0.947 & * & 15.012 & 192.673 & 0.991 &  & 199.692 \\
  path length $\ell = 2$ & 68.5 & 1.001 &  & 69.1 & 654.2 & 0.968 &  & 690.3 & 15.168 & \fullbox{0.917} & * & 15.955 & 209.334 & 0.909 & * & 226.863 \\
  \heuristicrule{17}
  stack & \multicolumn{4}{>{\tablefont}c}{{\textendash}} & 631.8 & \fullbox{0.894} & * & 696.5 & 14.123 & 0.942 & * & 15.052 & 227.534 & \fullbox{0.905} & * & 251.355 \\
  \heuristicrule{17}
  \multicolumn{17}{@{}>{\tablefont}l}{\emph{Never helpful (ratio only):}} \\*
  arc fixing + renumb. &  & 1.111 & \textdagger &  &  & 1.069 & \textdagger &  &  & 1.018 &  &  &  & 1.062 & \textdagger &  \\
  path length $\ell = 8$ &  & 1.217 & \textdagger &  &  & 1.209 & \textdagger &  &  & 1.212 & \textdagger &  &  & 1.343 & \textdagger &  \\
  }

%% file: baselines_solver_comparison/heuristics_latex/grid_wide_ns.tex
\heuristictable{Heuristics on \texttt{grid\_wide} under NS.}%
  {tab:heur:grid_wide:ns}%
  {@{}>{\tablefont}l@{\extracolsep{\heuristicgroupsep}}>{\tablefont}c@{\extracolsep{\heuristicgroupsep}}>{\tablefont}c@{\extracolsep{\heuristicgroupsep}}>{\tablefont}c@{\extracolsep{\heuristicgroupsep}}>{\tablefont}c@{}}{%
    \toprule
    $n$, $m$ & $2^{13}+2$, $\num{16880}$ & $2^{16}+2$, $\num{135152}$ & $2^{18}+2$, $\num{540656}$ & $2^{19}+2$, $\num{1081328}$ \\
    \cmidrule{2-2}\cmidrule{3-3}\cmidrule{4-4}\cmidrule{5-5}
    Heuristic & Ratio & Ratio & Ratio & Ratio \\
    \midrule
  }{%
  \multicolumn{5}{@{}>{\tablefont}l}{\emph{Never helpful (ratio only):}} \\*
  no arc mixing & 1.045\rlap{\textdagger} & 1.130\rlap{\textdagger} & 1.148\rlap{\textdagger} & 1.109\rlap{\textdagger} \\
  }

%% file: baselines_solver_comparison/heuristics_latex/grid_wide_cos.tex
\heuristictable{Heuristics on \texttt{grid\_wide} under COS.}%
  {tab:heur:grid_wide:cos}%
  {@{}>{\tablefont}l@{\extracolsep{\heuristicgroupsep}}>{\tablefont}r@{\extracolsep{\heuristicgap{1}}}>{\tablefont}r@{\extracolsep{0pt}\hspace{\fullboxout}}>{\tablefont}l@{\extracolsep{\heuristicgap{1}}}>{\tablefont}r@{\extracolsep{\heuristicgroupsep}}>{\tablefont}r@{\extracolsep{\heuristicgap{2}}}>{\tablefont}r@{\extracolsep{0pt}\hspace{\fullboxout}}>{\tablefont}l@{\extracolsep{\heuristicgap{2}}}>{\tablefont}r@{\extracolsep{\heuristicgroupsep}}>{\tablefont}r@{\extracolsep{\heuristicgap{3}}}>{\tablefont}r@{\extracolsep{0pt}\hspace{\fullboxout}}>{\tablefont}l@{\extracolsep{\heuristicgap{3}}}>{\tablefont}r@{\extracolsep{\heuristicgroupsep}}>{\tablefont}r@{\extracolsep{\heuristicgap{4}}}>{\tablefont}r@{\extracolsep{0pt}\hspace{\fullboxout}}>{\tablefont}l@{\extracolsep{\heuristicgap{4}}}>{\tablefont}r@{}}{%
    \toprule
    $n$, $m$ & \multicolumn{4}{>{\tablefont}c}{\heuristichead{1}{$2^{13}+2$, $\num{16880}$\,[ms]}} & \multicolumn{4}{>{\tablefont}c}{\heuristichead{2}{$2^{16}+2$, $\num{135152}$\,[s]}} & \multicolumn{4}{>{\tablefont}c}{\heuristichead{3}{$2^{18}+2$, $\num{540656}$\,[s]}} & \multicolumn{4}{>{\tablefont}c}{\heuristichead{4}{$2^{19}+2$, $\num{1081328}$\,[s]}} \\
    \cmidrule{2-5}\cmidrule{6-9}\cmidrule{10-13}\cmidrule{14-17}
    Heuristic & Time & \multicolumn{2}{>{\tablefont}c}{Ratio} & Calib. & Time & \multicolumn{2}{>{\tablefont}c}{Ratio} & Calib. & Time & \multicolumn{2}{>{\tablefont}c}{Ratio} & Calib. & Time & \multicolumn{2}{>{\tablefont}c}{Ratio} & Calib. \\
    \midrule
  }{%
  arc fixing + renumb. & 78.4 & 1.124 &  & 67.3 & 1.159 & 1.102 &  & 1.068 & 13.432 & 0.974 &  & 13.851 & 49.184 & 0.915 & * & 53.307 \\
  $\alpha = 12$ & 66.7 & 0.975 &  & 67.3 & 1.027 & 0.967 & * & 1.068 & 13.200 & 0.951 & * & 13.851 & 55.834 & 0.941 &  & 53.307 \\
  cost GCD & 66.6 & 0.990 &  & 67.3 & 0.997 & 0.950 & * & 1.068 & 13.213 & 0.954 & * & 13.851 & 51.727 & 0.964 & * & 53.307 \\
  node presolve & 67.3 & 0.985 &  & 67.3 & 1.216 & 0.936 & * & 1.068 & 12.319 & 0.939 & * & 13.851 & 53.236 & 0.972 & * & 53.307 \\
  arc presolve & 66.5 & 0.987 &  & 67.3 & 0.998 & 0.945 & * & 1.068 & 13.072 & 0.921 & * & 13.851 & 53.508 & 0.937 & * & 53.307 \\
  no arc reversal & 64.7 & 0.954 & * & 67.3 & 0.979 & 0.911 & * & 1.068 & 12.443 & 0.889 & * & 13.851 & 48.154 & 0.850 & * & 53.307 \\
  path length $\ell = 8$ & 64.8 & 0.936 & * & 66.9 & 1.462 & 1.173 &  & 1.052 & 12.639 & 1.092 &  & 12.532 & 70.803 & 1.292 &  & 54.897 \\
  renumbering & 72.4 & 1.025 &  & 66.9 & 1.107 & 1.016 &  & 1.052 & 14.162 & 0.984 &  & 12.532 & 49.375 & 0.888 & * & 54.897 \\
  \heuristicrule{17}
  stack & 60.3 & \fullbox{0.887} & * & 66.7 & 0.902 & \fullbox{0.806} & * & 1.061 & 9.901 & \fullbox{0.740} & * & 13.467 & 42.662 & \fullbox{0.785} & * & 54.013 \\
  \heuristicrule{17}
  \multicolumn{17}{@{}>{\tablefont}l}{\emph{Never helpful (ratio only):}} \\*
  arc fixing &  & 1.059 & \textdagger &  &  & 1.074 & \textdagger &  &  & 1.056 & \textdagger &  &  & 1.017 &  &  \\
  path length $\ell = 2$ &  & 1.112 & \textdagger &  &  & 1.144 & \textdagger &  &  & 1.104 & \textdagger &  &  & 1.132 & \textdagger &  \\
  }

%% file: baselines_solver_comparison/heuristics_latex/grid_square_ns.tex
\heuristictable{Heuristics on \texttt{grid\_square} under NS.}%
  {tab:heur:grid_square:ns}%
  {@{}>{\tablefont}l@{\extracolsep{\heuristicgroupsep}}>{\tablefont}r@{\extracolsep{\heuristicgap{1}}}>{\tablefont}r@{\extracolsep{0pt}\hspace{\fullboxout}}>{\tablefont}l@{\extracolsep{\heuristicgap{1}}}>{\tablefont}r@{\extracolsep{\heuristicgroupsep}}>{\tablefont}r@{\extracolsep{\heuristicgap{2}}}>{\tablefont}r@{\extracolsep{0pt}\hspace{\fullboxout}}>{\tablefont}l@{\extracolsep{\heuristicgap{2}}}>{\tablefont}r@{\extracolsep{\heuristicgroupsep}}>{\tablefont}r@{\extracolsep{\heuristicgap{3}}}>{\tablefont}r@{\extracolsep{0pt}\hspace{\fullboxout}}>{\tablefont}l@{\extracolsep{\heuristicgap{3}}}>{\tablefont}r@{\extracolsep{\heuristicgroupsep}}>{\tablefont}r@{\extracolsep{\heuristicgap{4}}}>{\tablefont}r@{\extracolsep{0pt}\hspace{\fullboxout}}>{\tablefont}l@{\extracolsep{\heuristicgap{4}}}>{\tablefont}r@{}}{%
    \toprule
    $n$, $m$ & \multicolumn{4}{>{\tablefont}c}{\heuristichead{1}{$\num{8283}$, $\num{16562}$\,[ms]}} & \multicolumn{4}{>{\tablefont}c}{\heuristichead{2}{$2^{16}+2$, $2^{17}$\,[s]}} & \multicolumn{4}{>{\tablefont}c}{\heuristichead{3}{$2^{18}+2$, $2^{19}$\,[s]}} & \multicolumn{4}{>{\tablefont}c}{\heuristichead{4}{$\num{524178}$, $\num{1048352}$\,[s]}} \\
    \cmidrule{2-5}\cmidrule{6-9}\cmidrule{10-13}\cmidrule{14-17}
    Heuristic & Time & \multicolumn{2}{>{\tablefont}c}{Ratio} & Calib. & Time & \multicolumn{2}{>{\tablefont}c}{Ratio} & Calib. & Time & \multicolumn{2}{>{\tablefont}c}{Ratio} & Calib. & Time & \multicolumn{2}{>{\tablefont}c}{Ratio} & Calib. \\
    \midrule
  }{%
  arc presolve & 27.5 & 1.018 &  & 27.0 & 1.397 & 0.993 &  & 1.407 & 28.829 & 0.992 &  & 29.041 & 124.449 & 0.965 & * & 128.851 \\
  no arc reversal & 28.2 & 1.052 &  & 27.0 & 1.415 & 1.017 &  & 1.407 & 26.981 & \fullbox{0.932} & * & 29.041 & 111.554 & 0.858 & * & 128.851 \\
  \heuristicrule{17}
  stack & \multicolumn{4}{>{\tablefont}c}{{\textendash}} & \multicolumn{4}{>{\tablefont}c}{{\textendash}} & \multicolumn{4}{>{\tablefont}c}{{\textendash}} & 107.826 & \fullbox{0.821} & * & 129.009 \\
  \heuristicrule{17}
  \multicolumn{17}{@{}>{\tablefont}l}{\emph{Never helpful (ratio only):}} \\*
  no arc mixing &  & 1.047 & \textdagger &  &  & 1.100 & \textdagger &  &  & 1.169 & \textdagger &  &  & 1.141 & \textdagger &  \\
  }

%% file: baselines_solver_comparison/heuristics_latex/grid_square_cos.tex
\heuristictable{Heuristics on \texttt{grid\_square} under COS.}%
  {tab:heur:grid_square:cos}%
  {@{}>{\tablefont}l@{\extracolsep{\heuristicgroupsep}}>{\tablefont}r@{\extracolsep{\heuristicgap{1}}}>{\tablefont}r@{\extracolsep{0pt}\hspace{\fullboxout}}>{\tablefont}l@{\extracolsep{\heuristicgap{1}}}>{\tablefont}r@{\extracolsep{\heuristicgroupsep}}>{\tablefont}r@{\extracolsep{\heuristicgap{2}}}>{\tablefont}r@{\extracolsep{0pt}\hspace{\fullboxout}}>{\tablefont}l@{\extracolsep{\heuristicgap{2}}}>{\tablefont}r@{\extracolsep{\heuristicgroupsep}}>{\tablefont}r@{\extracolsep{\heuristicgap{3}}}>{\tablefont}r@{\extracolsep{0pt}\hspace{\fullboxout}}>{\tablefont}l@{\extracolsep{\heuristicgap{3}}}>{\tablefont}r@{\extracolsep{\heuristicgroupsep}}>{\tablefont}r@{\extracolsep{\heuristicgap{4}}}>{\tablefont}r@{\extracolsep{0pt}\hspace{\fullboxout}}>{\tablefont}l@{\extracolsep{\heuristicgap{4}}}>{\tablefont}r@{}}{%
    \toprule
    $n$, $m$ & \multicolumn{4}{>{\tablefont}c}{\heuristichead{1}{$\num{8283}$, $\num{16562}$\,[ms]}} & \multicolumn{4}{>{\tablefont}c}{\heuristichead{2}{$2^{16}+2$, $2^{17}$\,[s]}} & \multicolumn{4}{>{\tablefont}c}{\heuristichead{3}{$2^{18}+2$, $2^{19}$\,[s]}} & \multicolumn{4}{>{\tablefont}c}{\heuristichead{4}{$\num{524178}$, $\num{1048352}$\,[s]}} \\
    \cmidrule{2-5}\cmidrule{6-9}\cmidrule{10-13}\cmidrule{14-17}
    Heuristic & Time & \multicolumn{2}{>{\tablefont}c}{Ratio} & Calib. & Time & \multicolumn{2}{>{\tablefont}c}{Ratio} & Calib. & Time & \multicolumn{2}{>{\tablefont}c}{Ratio} & Calib. & Time & \multicolumn{2}{>{\tablefont}c}{Ratio} & Calib. \\
    \midrule
  }{%
  $\alpha = 12$ & 68.8 & 1.069 &  & 68.4 & 1.308 & 1.188 &  & 1.137 & 10.445 & 0.960 & * & 10.845 & 30.752 & 0.991 &  & 30.346 \\
  node presolve & 67.6 & 0.992 &  & 68.4 & 1.114 & \fullbox{0.980} & * & 1.137 & 10.766 & 0.994 &  & 10.845 & 30.728 & 1.013 &  & 30.346 \\
  no arc reversal & 63.6 & 0.956 & * & 68.4 & 1.079 & 0.968 &  & 1.137 & 10.886 & 1.006 &  & 10.845 & 30.569 & 1.007 &  & 30.346 \\
  reverse nodes & 65.7 & 0.969 & * & 68.4 & 1.135 & 1.024 &  & 1.137 & 10.978 & 1.006 &  & 10.845 & 29.928 & 0.992 &  & 30.346 \\
  reverse core arcs & 71.7 & 1.010 &  & 68.4 & 1.186 & 1.025 &  & 1.137 & 10.852 & 0.977 & * & 10.845 & 31.240 & 1.009 &  & 30.346 \\
  path length $\ell = 8$ & 65.3 & 0.945 & * & 69.0 & 1.072 & 0.993 &  & 1.123 & 9.647 & \fullbox{0.909} & * & 10.492 & 31.392 & 0.991 &  & 30.013 \\
  \heuristicrule{17}
  stack & 62.2 & \fullbox{0.936} & * & 68.5 & \multicolumn{4}{>{\tablefont}c}{{\textendash}} & 9.575 & 0.918 & * & 10.402 & \multicolumn{4}{>{\tablefont}c}{{\textendash}} \\
  \heuristicrule{17}
  \multicolumn{17}{@{}>{\tablefont}l}{\emph{Never helpful (ratio only):}} \\*
  path length $\ell = 2$ &  & 1.114 & \textdagger &  &  & 1.086 &  &  &  & 1.140 & \textdagger &  &  & 1.188 & \textdagger &  \\
  }

%% file: baselines_solver_comparison/heuristics_latex/grid_long_cas.tex
\heuristictable{Heuristics on \texttt{grid\_long} under CAS.}%
  {tab:heur:grid_long:cas}%
  {@{}>{\tablefont}l@{\extracolsep{\heuristicgroupsep}}>{\tablefont}r@{\extracolsep{\heuristicgap{1}}}>{\tablefont}r@{\extracolsep{0pt}\hspace{\fullboxout}}>{\tablefont}l@{\extracolsep{\heuristicgap{1}}}>{\tablefont}r@{\extracolsep{\heuristicgroupsep}}>{\tablefont}r@{\extracolsep{\heuristicgap{2}}}>{\tablefont}r@{\extracolsep{0pt}\hspace{\fullboxout}}>{\tablefont}l@{\extracolsep{\heuristicgap{2}}}>{\tablefont}r@{\extracolsep{\heuristicgroupsep}}>{\tablefont}r@{\extracolsep{\heuristicgap{3}}}>{\tablefont}r@{\extracolsep{0pt}\hspace{\fullboxout}}>{\tablefont}l@{\extracolsep{\heuristicgap{3}}}>{\tablefont}r@{\extracolsep{\heuristicgroupsep}}>{\tablefont}r@{\extracolsep{\heuristicgap{4}}}>{\tablefont}r@{\extracolsep{0pt}\hspace{\fullboxout}}>{\tablefont}l@{\extracolsep{\heuristicgap{4}}}>{\tablefont}r@{}}{%
    \toprule
    $n$, $m$ & \multicolumn{4}{>{\tablefont}c}{\heuristichead{1}{$2^{13}+2$, $\num{15888}$\,[ms]}} & \multicolumn{4}{>{\tablefont}c}{\heuristichead{2}{$2^{16}+2$, $\num{126992}$\,[ms]}} & \multicolumn{4}{>{\tablefont}c}{\heuristichead{3}{$2^{18}+2$, $\num{507920}$\,[ms]}} & \multicolumn{4}{>{\tablefont}c}{\heuristichead{4}{$2^{19}+2$, $\num{1015824}$\,[ms]}} \\
    \cmidrule{2-5}\cmidrule{6-9}\cmidrule{10-13}\cmidrule{14-17}
    Heuristic & Time & \multicolumn{2}{>{\tablefont}c}{Ratio} & Calib. & Time & \multicolumn{2}{>{\tablefont}c}{Ratio} & Calib. & Time & \multicolumn{2}{>{\tablefont}c}{Ratio} & Calib. & Time & \multicolumn{2}{>{\tablefont}c}{Ratio} & Calib. \\
    \midrule
  }{%
  radix heap & 10.2 & \fullbox{0.647} & * & 14.5 & 55.0 & \fullbox{0.697} & * & 78.8 & 172.3 & 0.613 & * & 272.9 & 337.6 & \fullbox{0.514} & * & 650.8 \\
  hot queue & 15.7 & 0.991 &  & 14.5 & 83.2 & 1.040 &  & 78.8 & 258.5 & 0.942 & * & 272.9 & 517.3 & 0.795 & * & 650.8 \\
  multi-source Dijkstra & 13.8 & 0.960 & * & 14.5 & 78.3 & 0.993 &  & 78.8 & 271.9 & 0.997 &  & 272.9 & 653.7 & 0.975 & * & 650.8 \\
  label reuse & 15.3 & 0.965 & * & 14.5 & 76.6 & 0.981 &  & 78.8 & 267.7 & 1.006 &  & 272.9 & 649.8 & 0.958 & * & 650.8 \\
  node presolve & 14.6 & 0.999 &  & 14.5 & 77.1 & 0.988 &  & 78.8 & 274.6 & 0.999 &  & 272.9 & 650.4 & 0.977 & * & 650.8 \\
  factor $8$ & 15.3 & 1.081 &  & 14.5 & 69.5 & 0.885 &  & 79.2 & 248.3 & 0.893 & * & 265.2 & 705.5 & 1.017 &  & 707.7 \\
  \heuristicrule{17}
  stack & 9.7 & 0.669 & * & 14.4 & \multicolumn{4}{>{\tablefont}c}{{\textendash}} & 144.3 & \fullbox{0.501} & * & 263.3 & 355.7 & 0.531 & * & 659.7 \\
  }

%% file: baselines_solver_comparison/heuristics_latex/grid_long_ssp.tex
\heuristictable{Heuristics on \texttt{grid\_long} under SSP.}%
  {tab:heur:grid_long:ssp}%
  {@{}>{\tablefont}l@{\extracolsep{\heuristicgroupsep}}>{\tablefont}r@{\extracolsep{\heuristicgap{1}}}>{\tablefont}r@{\extracolsep{0pt}\hspace{\fullboxout}}>{\tablefont}l@{\extracolsep{\heuristicgap{1}}}>{\tablefont}r@{\extracolsep{\heuristicgroupsep}}>{\tablefont}r@{\extracolsep{\heuristicgap{2}}}>{\tablefont}r@{\extracolsep{0pt}\hspace{\fullboxout}}>{\tablefont}l@{\extracolsep{\heuristicgap{2}}}>{\tablefont}r@{\extracolsep{\heuristicgroupsep}}>{\tablefont}r@{\extracolsep{\heuristicgap{3}}}>{\tablefont}r@{\extracolsep{0pt}\hspace{\fullboxout}}>{\tablefont}l@{\extracolsep{\heuristicgap{3}}}>{\tablefont}r@{\extracolsep{\heuristicgroupsep}}>{\tablefont}r@{\extracolsep{\heuristicgap{4}}}>{\tablefont}r@{\extracolsep{0pt}\hspace{\fullboxout}}>{\tablefont}l@{\extracolsep{\heuristicgap{4}}}>{\tablefont}r@{}}{%
    \toprule
    $n$, $m$ & \multicolumn{4}{>{\tablefont}c}{\heuristichead{1}{$2^{13}+2$, $\num{15888}$\,[ms]}} & \multicolumn{4}{>{\tablefont}c}{\heuristichead{2}{$2^{16}+2$, $\num{126992}$\,[ms]}} & \multicolumn{4}{>{\tablefont}c}{\heuristichead{3}{$2^{18}+2$, $\num{507920}$\,[ms]}} & \multicolumn{4}{>{\tablefont}c}{\heuristichead{4}{$2^{19}+2$, $\num{1015824}$\,[ms]}} \\
    \cmidrule{2-5}\cmidrule{6-9}\cmidrule{10-13}\cmidrule{14-17}
    Heuristic & Time & \multicolumn{2}{>{\tablefont}c}{Ratio} & Calib. & Time & \multicolumn{2}{>{\tablefont}c}{Ratio} & Calib. & Time & \multicolumn{2}{>{\tablefont}c}{Ratio} & Calib. & Time & \multicolumn{2}{>{\tablefont}c}{Ratio} & Calib. \\
    \midrule
  }{%
  radix heap & 19.6 & 0.619 & * & 30.6 & 67.3 & \fullbox{0.631} & * & 111.0 & 168.1 & \fullbox{0.633} & * & 262.8 & 346.2 & \fullbox{0.516} & * & 659.8 \\
  hot queue & 32.7 & 0.973 &  & 30.6 & 102.0 & 0.968 & * & 111.0 & 264.0 & 0.948 & * & 262.8 & 529.8 & 0.780 & * & 659.8 \\
  label reuse & 30.9 & 0.964 & * & 30.6 & 109.0 & 0.992 &  & 111.0 & 260.3 & 0.997 &  & 262.8 & 656.4 & 0.971 &  & 659.8 \\
  \heuristicrule{17}
  stack & 19.1 & \fullbox{0.596} & * & 30.5 & \multicolumn{4}{>{\tablefont}c}{{\textendash}} & \multicolumn{4}{>{\tablefont}c}{{\textendash}} & \multicolumn{4}{>{\tablefont}c}{{\textendash}} \\
  }

%% file: baselines_solver_comparison/heuristics_latex/road_paths_cas.tex
\heuristictable{Heuristics on \texttt{road\_paths} under CAS.}%
  {tab:heur:road_paths:cas}%
  {@{}>{\tablefont}l@{\extracolsep{\heuristicgroupsep}}>{\tablefont}r@{\extracolsep{\heuristicgap{1}}}>{\tablefont}r@{\extracolsep{0pt}\hspace{\fullboxout}}>{\tablefont}l@{\extracolsep{\heuristicgap{1}}}>{\tablefont}r@{\extracolsep{\heuristicgroupsep}}>{\tablefont}r@{\extracolsep{\heuristicgap{2}}}>{\tablefont}r@{\extracolsep{0pt}\hspace{\fullboxout}}>{\tablefont}l@{\extracolsep{\heuristicgap{2}}}>{\tablefont}r@{\extracolsep{\heuristicgroupsep}}>{\tablefont}r@{\extracolsep{\heuristicgap{3}}}>{\tablefont}r@{\extracolsep{0pt}\hspace{\fullboxout}}>{\tablefont}l@{\extracolsep{\heuristicgap{3}}}>{\tablefont}r@{\extracolsep{\heuristicgroupsep}}>{\tablefont}r@{\extracolsep{\heuristicgap{4}}}>{\tablefont}r@{\extracolsep{0pt}\hspace{\fullboxout}}>{\tablefont}l@{\extracolsep{\heuristicgap{4}}}>{\tablefont}r@{}}{%
    \toprule
    & \multicolumn{4}{>{\tablefont}c}{\heuristichead{1}{\texttt{NH}\,[ms]}} & \multicolumn{4}{>{\tablefont}c}{\heuristichead{2}{\texttt{NV}\,[ms]}} & \multicolumn{4}{>{\tablefont}c}{\heuristichead{3}{\texttt{WI}\,[s]}} & \multicolumn{4}{>{\tablefont}c}{\heuristichead{4}{\texttt{TX}\,[s]}} \\
    $n$, $m$ & \multicolumn{4}{>{\tablefont}c}{\heuristichead{1}{$\num{116920}$, $\num{265402}$}} & \multicolumn{4}{>{\tablefont}c}{\heuristichead{2}{$\num{261155}$, $\num{620924}$}} & \multicolumn{4}{>{\tablefont}c}{\heuristichead{3}{$\num{519157}$, $\num{1266876}$}} & \multicolumn{4}{>{\tablefont}c}{\heuristichead{4}{$\num{2073870}$, $\num{5156088}$}} \\
    \cmidrule{2-5}\cmidrule{6-9}\cmidrule{10-13}\cmidrule{14-17}
    Heuristic & Time & \multicolumn{2}{>{\tablefont}c}{Ratio} & Calib. & Time & \multicolumn{2}{>{\tablefont}c}{Ratio} & Calib. & Time & \multicolumn{2}{>{\tablefont}c}{Ratio} & Calib. & Time & \multicolumn{2}{>{\tablefont}c}{Ratio} & Calib. \\
    \midrule
  }{%
  radix heap & 51.4 & 0.888 & * & 57.9 & 201.1 & 0.834 & * & 231.1 & 1.120 & 0.853 & * & 1.328 & 5.058 & 0.745 & * & 6.903 \\
  multi-source Dijkstra & 55.8 & 0.977 & * & 57.9 & 228.8 & 1.007 &  & 231.1 & 1.229 & 0.962 & * & 1.328 & 6.452 & 0.963 & * & 6.903 \\
  node presolve & 55.8 & 0.969 & * & 57.9 & 224.8 & 0.973 & * & 231.1 & 1.325 & 1.016 &  & 1.328 & 7.072 & 1.016 &  & 6.903 \\
  arc presolve & 58.7 & 0.998 &  & 57.9 & 228.3 & 0.980 & * & 231.1 & 1.326 & 1.007 &  & 1.328 & 7.253 & 1.050 &  & 6.903 \\
  no node reversal & 69.3 & 1.097 &  & 57.9 & 238.2 & 1.068 &  & 231.1 & 1.134 & 0.920 & * & 1.328 & 6.982 & 1.031 &  & 6.903 \\
  \heuristicrule{17}
  stack & 49.3 & \fullbox{0.832} & * & 59.6 & 193.1 & \fullbox{0.807} & * & 239.2 & 0.836 & \fullbox{0.761} & * & 1.238 & 5.623 & \fullbox{0.726} & * & 7.904 \\
  \heuristicrule{17}
  \multicolumn{17}{@{}>{\tablefont}l}{\emph{Never helpful (ratio only):}} \\*
  hot queue &  & 1.138 & \textdagger &  &  & 1.288 & \textdagger &  &  & 1.334 & \textdagger &  &  & 1.216 & \textdagger &  \\
  }

%% file: baselines_solver_comparison/heuristics_latex/road_paths_ssp.tex
\heuristictable{Heuristics on \texttt{road\_paths} under SSP.}%
  {tab:heur:road_paths:ssp}%
  {@{}>{\tablefont}l@{\extracolsep{\heuristicgroupsep}}>{\tablefont}r@{\extracolsep{\heuristicgap{1}}}>{\tablefont}r@{\extracolsep{0pt}\hspace{\fullboxout}}>{\tablefont}l@{\extracolsep{\heuristicgap{1}}}>{\tablefont}r@{\extracolsep{\heuristicgroupsep}}>{\tablefont}r@{\extracolsep{\heuristicgap{2}}}>{\tablefont}r@{\extracolsep{0pt}\hspace{\fullboxout}}>{\tablefont}l@{\extracolsep{\heuristicgap{2}}}>{\tablefont}r@{\extracolsep{\heuristicgroupsep}}>{\tablefont}r@{\extracolsep{\heuristicgap{3}}}>{\tablefont}r@{\extracolsep{0pt}\hspace{\fullboxout}}>{\tablefont}l@{\extracolsep{\heuristicgap{3}}}>{\tablefont}r@{\extracolsep{\heuristicgroupsep}}>{\tablefont}r@{\extracolsep{\heuristicgap{4}}}>{\tablefont}r@{\extracolsep{0pt}\hspace{\fullboxout}}>{\tablefont}l@{\extracolsep{\heuristicgap{4}}}>{\tablefont}r@{}}{%
    \toprule
    & \multicolumn{4}{>{\tablefont}c}{\heuristichead{1}{\texttt{NH}\,[ms]}} & \multicolumn{4}{>{\tablefont}c}{\heuristichead{2}{\texttt{NV}\,[ms]}} & \multicolumn{4}{>{\tablefont}c}{\heuristichead{3}{\texttt{WI}\,[s]}} & \multicolumn{4}{>{\tablefont}c}{\heuristichead{4}{\texttt{TX}\,[s]}} \\
    $n$, $m$ & \multicolumn{4}{>{\tablefont}c}{\heuristichead{1}{$\num{116920}$, $\num{265402}$}} & \multicolumn{4}{>{\tablefont}c}{\heuristichead{2}{$\num{261155}$, $\num{620924}$}} & \multicolumn{4}{>{\tablefont}c}{\heuristichead{3}{$\num{519157}$, $\num{1266876}$}} & \multicolumn{4}{>{\tablefont}c}{\heuristichead{4}{$\num{2073870}$, $\num{5156088}$}} \\
    \cmidrule{2-5}\cmidrule{6-9}\cmidrule{10-13}\cmidrule{14-17}
    Heuristic & Time & \multicolumn{2}{>{\tablefont}c}{Ratio} & Calib. & Time & \multicolumn{2}{>{\tablefont}c}{Ratio} & Calib. & Time & \multicolumn{2}{>{\tablefont}c}{Ratio} & Calib. & Time & \multicolumn{2}{>{\tablefont}c}{Ratio} & Calib. \\
    \midrule
  }{%
  radix heap & 52.2 & 0.891 & * & 58.6 & 195.2 & 0.833 & * & 234.3 & 1.119 & 0.854 & * & 1.294 & 5.544 & \fullbox{0.812} & * & 7.080 \\
  multi-source Dijkstra & 56.3 & 0.965 & * & 58.6 & 245.2 & 1.039 &  & 234.3 & 1.227 & 0.971 & * & 1.294 & 6.851 & 0.988 &  & 7.080 \\
  node presolve & 56.3 & 0.955 & * & 58.6 & 233.6 & 0.982 &  & 234.3 & 1.353 & 1.019 &  & 1.294 & 7.370 & 1.023 &  & 7.080 \\
  arc presolve & 56.4 & 0.963 & * & 58.6 & 229.6 & 0.977 & * & 234.3 & 1.329 & 1.027 &  & 1.294 & 7.145 & 1.009 &  & 7.080 \\
  no node reversal & 69.0 & 1.088 &  & 58.6 & 240.1 & 1.068 &  & 234.3 & 1.128 & 0.926 & * & 1.294 & 7.422 & 0.989 &  & 7.080 \\
  \heuristicrule{17}
  stack & 49.0 & \fullbox{0.821} & * & 59.1 & 198.2 & \fullbox{0.807} & * & 236.2 & 0.814 & \fullbox{0.754} & * & 1.134 & \multicolumn{4}{>{\tablefont}c}{{\textendash}} \\
  \heuristicrule{17}
  \multicolumn{17}{@{}>{\tablefont}l}{\emph{Never helpful (ratio only):}} \\*
  hot queue &  & 1.109 & \textdagger &  &  & 1.279 & \textdagger &  &  & 1.310 & \textdagger &  &  & 1.277 & \textdagger &  \\
  }

%% file: baselines_solver_comparison/heuristics_latex/road_flow_cas.tex
\heuristictable{Heuristics on \texttt{road\_flow} under CAS.}%
  {tab:heur:road_flow:cas}%
  {@{}>{\tablefont}l@{\extracolsep{\heuristicgroupsep}}>{\tablefont}r@{\extracolsep{\heuristicgap{1}}}>{\tablefont}r@{\extracolsep{0pt}\hspace{\fullboxout}}>{\tablefont}l@{\extracolsep{\heuristicgap{1}}}>{\tablefont}r@{\extracolsep{\heuristicgroupsep}}>{\tablefont}r@{\extracolsep{\heuristicgap{2}}}>{\tablefont}r@{\extracolsep{0pt}\hspace{\fullboxout}}>{\tablefont}l@{\extracolsep{\heuristicgap{2}}}>{\tablefont}r@{\extracolsep{\heuristicgroupsep}}>{\tablefont}r@{\extracolsep{\heuristicgap{3}}}>{\tablefont}r@{\extracolsep{0pt}\hspace{\fullboxout}}>{\tablefont}l@{\extracolsep{\heuristicgap{3}}}>{\tablefont}r@{\extracolsep{\heuristicgroupsep}}>{\tablefont}r@{\extracolsep{\heuristicgap{4}}}>{\tablefont}r@{\extracolsep{0pt}\hspace{\fullboxout}}>{\tablefont}l@{\extracolsep{\heuristicgap{4}}}>{\tablefont}r@{}}{%
    \toprule
    & \multicolumn{4}{>{\tablefont}c}{\heuristichead{1}{\texttt{NH}\,[ms]}} & \multicolumn{4}{>{\tablefont}c}{\heuristichead{2}{\texttt{NV}\,[ms]}} & \multicolumn{4}{>{\tablefont}c}{\heuristichead{3}{\texttt{WI}\,[s]}} & \multicolumn{4}{>{\tablefont}c}{\heuristichead{4}{\texttt{TX}\,[s]}} \\
    $n$, $m$ & \multicolumn{4}{>{\tablefont}c}{\heuristichead{1}{$\num{116920}$, $\num{265402}$}} & \multicolumn{4}{>{\tablefont}c}{\heuristichead{2}{$\num{261155}$, $\num{620924}$}} & \multicolumn{4}{>{\tablefont}c}{\heuristichead{3}{$\num{519157}$, $\num{1266876}$}} & \multicolumn{4}{>{\tablefont}c}{\heuristichead{4}{$\num{2073870}$, $\num{5156088}$}} \\
    \cmidrule{2-5}\cmidrule{6-9}\cmidrule{10-13}\cmidrule{14-17}
    Heuristic & Time & \multicolumn{2}{>{\tablefont}c}{Ratio} & Calib. & Time & \multicolumn{2}{>{\tablefont}c}{Ratio} & Calib. & Time & \multicolumn{2}{>{\tablefont}c}{Ratio} & Calib. & Time & \multicolumn{2}{>{\tablefont}c}{Ratio} & Calib. \\
    \midrule
  }{%
  radix heap & 242.8 & \fullbox{0.809} & * & 301.6 & 629.8 & 0.850 & * & 740.7 & 1.898 & 0.885 & * & 2.191 & 18.386 & \fullbox{0.825} & * & 20.919 \\
  multi-source Dijkstra & 280.7 & 0.947 &  & 301.6 & 752.3 & 0.962 &  & 740.7 & 2.234 & 0.971 & * & 2.191 & 20.222 & 1.011 &  & 20.919 \\
  factor $2$ & 267.0 & 0.893 &  & 299.9 & 638.7 & 0.861 & * & 747.4 & 2.556 & 1.231 &  & 2.128 & 26.058 & 1.265 &  & 21.401 \\
  \heuristicrule{17}
  stack & \multicolumn{4}{>{\tablefont}c}{{\textendash}} & 506.9 & \fullbox{0.704} & * & 762.2 & 1.782 & \fullbox{0.824} & * & 2.164 & \multicolumn{4}{>{\tablefont}c}{{\textendash}} \\
  \heuristicrule{17}
  \multicolumn{17}{@{}>{\tablefont}l}{\emph{Never helpful (ratio only):}} \\*
  hot queue &  & 1.463 & \textdagger &  &  & 1.660 & \textdagger &  &  & 1.618 & \textdagger &  &  & 1.894 & \textdagger &  \\
  }

%% file: baselines_solver_comparison/heuristics_latex/road_flow_ssp.tex
\heuristictable{Heuristics on \texttt{road\_flow} under SSP.}%
  {tab:heur:road_flow:ssp}%
  {@{}>{\tablefont}l@{\extracolsep{\heuristicgroupsep}}>{\tablefont}r@{\extracolsep{\heuristicgap{1}}}>{\tablefont}r@{\extracolsep{0pt}\hspace{\fullboxout}}>{\tablefont}l@{\extracolsep{\heuristicgap{1}}}>{\tablefont}r@{\extracolsep{\heuristicgroupsep}}>{\tablefont}r@{\extracolsep{\heuristicgap{2}}}>{\tablefont}r@{\extracolsep{0pt}\hspace{\fullboxout}}>{\tablefont}l@{\extracolsep{\heuristicgap{2}}}>{\tablefont}r@{\extracolsep{\heuristicgroupsep}}>{\tablefont}r@{\extracolsep{\heuristicgap{3}}}>{\tablefont}r@{\extracolsep{0pt}\hspace{\fullboxout}}>{\tablefont}l@{\extracolsep{\heuristicgap{3}}}>{\tablefont}r@{\extracolsep{\heuristicgroupsep}}>{\tablefont}r@{\extracolsep{\heuristicgap{4}}}>{\tablefont}r@{\extracolsep{0pt}\hspace{\fullboxout}}>{\tablefont}l@{\extracolsep{\heuristicgap{4}}}>{\tablefont}r@{}}{%
    \toprule
    & \multicolumn{4}{>{\tablefont}c}{\heuristichead{1}{\texttt{NH}\,[ms]}} & \multicolumn{4}{>{\tablefont}c}{\heuristichead{2}{\texttt{NV}\,[ms]}} & \multicolumn{4}{>{\tablefont}c}{\heuristichead{3}{\texttt{WI}\,[s]}} & \multicolumn{4}{>{\tablefont}c}{\heuristichead{4}{\texttt{TX}\,[s]}} \\
    $n$, $m$ & \multicolumn{4}{>{\tablefont}c}{\heuristichead{1}{$\num{116920}$, $\num{265402}$}} & \multicolumn{4}{>{\tablefont}c}{\heuristichead{2}{$\num{261155}$, $\num{620924}$}} & \multicolumn{4}{>{\tablefont}c}{\heuristichead{3}{$\num{519157}$, $\num{1266876}$}} & \multicolumn{4}{>{\tablefont}c}{\heuristichead{4}{$\num{2073870}$, $\num{5156088}$}} \\
    \cmidrule{2-5}\cmidrule{6-9}\cmidrule{10-13}\cmidrule{14-17}
    Heuristic & Time & \multicolumn{2}{>{\tablefont}c}{Ratio} & Calib. & Time & \multicolumn{2}{>{\tablefont}c}{Ratio} & Calib. & Time & \multicolumn{2}{>{\tablefont}c}{Ratio} & Calib. & Time & \multicolumn{2}{>{\tablefont}c}{Ratio} & Calib. \\
    \midrule
  }{%
  radix heap & 171.7 & \fullbox{0.801} & * & 214.4 & 512.2 & \fullbox{0.804} & * & 630.1 & 2.950 & \fullbox{0.801} & * & 3.526 & 19.046 & 0.758 & * & 25.870 \\
  multi-source Dijkstra & 212.1 & 0.987 &  & 214.4 & 609.7 & 0.996 &  & 630.1 & 3.699 & 1.003 &  & 3.526 & 24.202 & 0.946 & * & 25.870 \\
  \heuristicrule{17}
  stack & \multicolumn{4}{>{\tablefont}c}{{\textendash}} & \multicolumn{4}{>{\tablefont}c}{{\textendash}} & \multicolumn{4}{>{\tablefont}c}{{\textendash}} & 20.470 & \fullbox{0.720} & * & 28.449 \\
  \heuristicrule{17}
  \multicolumn{17}{@{}>{\tablefont}l}{\emph{Never helpful (ratio only):}} \\*
  hot queue &  & 1.326 & \textdagger &  &  & 1.415 & \textdagger &  &  & 1.338 & \textdagger &  &  & 1.195 & \textdagger &  \\
  }

%% file: baselines_solver_comparison/heuristics_latex/vision_rnd_ns.tex
\heuristictable{Heuristics on \texttt{vision\_rnd} under NS.}%
  {tab:heur:vision_rnd:ns}%
  {@{}>{\tablefont}l@{\extracolsep{\heuristicgroupsep}}>{\tablefont}r@{\extracolsep{\heuristicgap{1}}}>{\tablefont}r@{\extracolsep{0pt}\hspace{\fullboxout}}>{\tablefont}l@{\extracolsep{\heuristicgap{1}}}>{\tablefont}r@{\extracolsep{\heuristicgroupsep}}>{\tablefont}r@{\extracolsep{\heuristicgap{2}}}>{\tablefont}r@{\extracolsep{0pt}\hspace{\fullboxout}}>{\tablefont}l@{\extracolsep{\heuristicgap{2}}}>{\tablefont}r@{\extracolsep{\heuristicgroupsep}}>{\tablefont}r@{\extracolsep{\heuristicgap{3}}}>{\tablefont}r@{\extracolsep{0pt}\hspace{\fullboxout}}>{\tablefont}l@{\extracolsep{\heuristicgap{3}}}>{\tablefont}r@{\extracolsep{\heuristicgroupsep}}>{\tablefont}r@{\extracolsep{\heuristicgap{4}}}>{\tablefont}r@{\extracolsep{0pt}\hspace{\fullboxout}}>{\tablefont}l@{\extracolsep{\heuristicgap{4}}}>{\tablefont}r@{}}{%
    \toprule
    & \multicolumn{4}{>{\tablefont}c}{\heuristichead{1}{\texttt{bone\_subxyz\_subx}\,[s]}} & \multicolumn{4}{>{\tablefont}c}{\heuristichead{2}{\texttt{bone\_subxyz}\,[s]}} & \multicolumn{4}{>{\tablefont}c}{\heuristichead{3}{\texttt{bone\_subxy}\,[s]}} & \multicolumn{4}{>{\tablefont}c}{\heuristichead{4}{\texttt{bone\_subx}\,[s]}} \\
    $n$, $m$ & \multicolumn{4}{>{\tablefont}c}{\heuristichead{1}{$\num{491522}$, $\num{2877382}$}} & \multicolumn{4}{>{\tablefont}c}{\heuristichead{2}{$\num{983042}$, $\num{5776516}$}} & \multicolumn{4}{>{\tablefont}c}{\heuristichead{3}{$\num{1949698}$, $\num{11520153}$}} & \multicolumn{4}{>{\tablefont}c}{\heuristichead{4}{$\num{3899394}$, $\num{23091149}$}} \\
    \cmidrule{2-5}\cmidrule{6-9}\cmidrule{10-13}\cmidrule{14-17}
    Heuristic & Time & \multicolumn{2}{>{\tablefont}c}{Ratio} & Calib. & Time & \multicolumn{2}{>{\tablefont}c}{Ratio} & Calib. & Time & \multicolumn{2}{>{\tablefont}c}{Ratio} & Calib. & Time & \multicolumn{2}{>{\tablefont}c}{Ratio} & Calib. \\
    \midrule
  }{%
  node presolve & 13.700 & 0.944 & * & 14.498 & 107.423 & 1.012 &  & 102.276 & 686.535 & 1.004 &  & 684.818 & 3955.816 & 0.988 &  & 4010.470 \\
  no arc reversal & 14.396 & 0.989 &  & 14.498 & 103.332 & 0.987 &  & 102.276 & 665.119 & 0.981 &  & 684.818 & 3779.049 & 0.919 & * & 4010.470 \\
  no arc mixing & 9.975 & 0.688 & * & 14.498 & 63.152 & \fullbox{0.582} & * & 102.276 & 212.398 & \fullbox{0.310} & * & 684.818 & 762.235 & 0.188 & * & 4010.470 \\
  \heuristicrule{17}
  stack & 10.007 & \fullbox{0.668} & * & 14.468 & \multicolumn{4}{>{\tablefont}c}{{\textendash}} & \multicolumn{4}{>{\tablefont}c}{{\textendash}} & 764.012 & \fullbox{0.174} & * & 4242.629 \\
  }

%% file: baselines_solver_comparison/heuristics_latex/vision_rnd_cos.tex
\heuristictable{Heuristics on \texttt{vision\_rnd} under COS.}%
  {tab:heur:vision_rnd:cos}%
  {@{}>{\tablefont}l@{\extracolsep{\heuristicgroupsep}}>{\tablefont}r@{\extracolsep{\heuristicgap{1}}}>{\tablefont}r@{\extracolsep{0pt}\hspace{\fullboxout}}>{\tablefont}l@{\extracolsep{\heuristicgap{1}}}>{\tablefont}r@{\extracolsep{\heuristicgroupsep}}>{\tablefont}r@{\extracolsep{\heuristicgap{2}}}>{\tablefont}r@{\extracolsep{0pt}\hspace{\fullboxout}}>{\tablefont}l@{\extracolsep{\heuristicgap{2}}}>{\tablefont}r@{\extracolsep{\heuristicgroupsep}}>{\tablefont}r@{\extracolsep{\heuristicgap{3}}}>{\tablefont}r@{\extracolsep{0pt}\hspace{\fullboxout}}>{\tablefont}l@{\extracolsep{\heuristicgap{3}}}>{\tablefont}r@{\extracolsep{\heuristicgroupsep}}>{\tablefont}r@{\extracolsep{\heuristicgap{4}}}>{\tablefont}r@{\extracolsep{0pt}\hspace{\fullboxout}}>{\tablefont}l@{\extracolsep{\heuristicgap{4}}}>{\tablefont}r@{}}{%
    \toprule
    & \multicolumn{4}{>{\tablefont}c}{\heuristichead{1}{\texttt{bone\_subxyz\_subx}\,[s]}} & \multicolumn{4}{>{\tablefont}c}{\heuristichead{2}{\texttt{bone\_subxyz}\,[s]}} & \multicolumn{4}{>{\tablefont}c}{\heuristichead{3}{\texttt{bone\_subxy}\,[s]}} & \multicolumn{4}{>{\tablefont}c}{\heuristichead{4}{\texttt{bone\_subx}\,[s]}} \\
    $n$, $m$ & \multicolumn{4}{>{\tablefont}c}{\heuristichead{1}{$\num{491522}$, $\num{2877382}$}} & \multicolumn{4}{>{\tablefont}c}{\heuristichead{2}{$\num{983042}$, $\num{5776516}$}} & \multicolumn{4}{>{\tablefont}c}{\heuristichead{3}{$\num{1949698}$, $\num{11520153}$}} & \multicolumn{4}{>{\tablefont}c}{\heuristichead{4}{$\num{3899394}$, $\num{23091149}$}} \\
    \cmidrule{2-5}\cmidrule{6-9}\cmidrule{10-13}\cmidrule{14-17}
    Heuristic & Time & \multicolumn{2}{>{\tablefont}c}{Ratio} & Calib. & Time & \multicolumn{2}{>{\tablefont}c}{Ratio} & Calib. & Time & \multicolumn{2}{>{\tablefont}c}{Ratio} & Calib. & Time & \multicolumn{2}{>{\tablefont}c}{Ratio} & Calib. \\
    \midrule
  }{%
  discharge & 13.947 & 1.009 &  & 13.903 & 51.106 & \fullbox{0.960} & * & 58.660 & 117.496 & 0.966 &  & 116.900 & 309.990 & 1.000 &  & 310.042 \\
  path length $\ell = 8$ & 13.939 & 0.981 &  & 14.329 & 59.246 & 0.971 & * & 58.263 & 131.766 & \fullbox{0.953} & * & 141.582 & 323.776 & 0.930 &  & 329.258 \\
  \heuristicrule{17}
  stack & \multicolumn{4}{>{\tablefont}c}{{\textendash}} & 58.289 & 0.964 & * & 60.325 & \multicolumn{4}{>{\tablefont}c}{{\textendash}} & \multicolumn{4}{>{\tablefont}c}{{\textendash}} \\
  \heuristicrule{17}
  \multicolumn{17}{@{}>{\tablefont}l}{\emph{Never helpful (ratio only):}} \\*
  path length $\ell = 2$ &  & 1.441 & \textdagger &  &  & 1.175 & \textdagger &  &  & 1.185 & \textdagger &  &  & 1.275 & \textdagger &  \\
  }

%% file: baselines_solver_comparison/heuristics_latex/vision_prop_ns.tex
\heuristictable{Heuristics on \texttt{vision\_prop} under NS.}%
  {tab:heur:vision_prop:ns}%
  {@{}>{\tablefont}l@{\extracolsep{\heuristicgroupsep}}>{\tablefont}r@{\extracolsep{\heuristicgap{1}}}>{\tablefont}r@{\extracolsep{0pt}\hspace{\fullboxout}}>{\tablefont}l@{\extracolsep{\heuristicgap{1}}}>{\tablefont}r@{\extracolsep{\heuristicgroupsep}}>{\tablefont}r@{\extracolsep{\heuristicgap{2}}}>{\tablefont}r@{\extracolsep{0pt}\hspace{\fullboxout}}>{\tablefont}l@{\extracolsep{\heuristicgap{2}}}>{\tablefont}r@{\extracolsep{\heuristicgroupsep}}>{\tablefont}r@{\extracolsep{\heuristicgap{3}}}>{\tablefont}r@{\extracolsep{0pt}\hspace{\fullboxout}}>{\tablefont}l@{\extracolsep{\heuristicgap{3}}}>{\tablefont}r@{\extracolsep{\heuristicgroupsep}}>{\tablefont}r@{\extracolsep{\heuristicgap{4}}}>{\tablefont}r@{\extracolsep{0pt}\hspace{\fullboxout}}>{\tablefont}l@{\extracolsep{\heuristicgap{4}}}>{\tablefont}r@{}}{%
    \toprule
    & \multicolumn{4}{>{\tablefont}c}{\heuristichead{1}{\texttt{bone\_subxyz\_subx}\,[s]}} & \multicolumn{4}{>{\tablefont}c}{\heuristichead{2}{\texttt{bone\_subxyz}\,[s]}} & \multicolumn{4}{>{\tablefont}c}{\heuristichead{3}{\texttt{bone\_subxy}\,[s]}} & \multicolumn{4}{>{\tablefont}c}{\heuristichead{4}{\texttt{bone\_subx}\,[s]}} \\
    $n$, $m$ & \multicolumn{4}{>{\tablefont}c}{\heuristichead{1}{$\num{491522}$, $\num{2877382}$}} & \multicolumn{4}{>{\tablefont}c}{\heuristichead{2}{$\num{983042}$, $\num{5776516}$}} & \multicolumn{4}{>{\tablefont}c}{\heuristichead{3}{$\num{1949698}$, $\num{11520153}$}} & \multicolumn{4}{>{\tablefont}c}{\heuristichead{4}{$\num{3899394}$, $\num{23091149}$}} \\
    \cmidrule{2-5}\cmidrule{6-9}\cmidrule{10-13}\cmidrule{14-17}
    Heuristic & Time & \multicolumn{2}{>{\tablefont}c}{Ratio} & Calib. & Time & \multicolumn{2}{>{\tablefont}c}{Ratio} & Calib. & Time & \multicolumn{2}{>{\tablefont}c}{Ratio} & Calib. & Time & \multicolumn{2}{>{\tablefont}c}{Ratio} & Calib. \\
    \midrule
  }{%
  node presolve & 14.376 & 0.975 & * & 14.949 & 83.455 & 1.005 &  & 81.956 & 411.926 & 0.989 &  & 413.130 & 1922.267 & 0.945 &  & 2078.986 \\
  no arc reversal & 13.816 & 0.937 & * & 14.949 & 78.327 & 0.976 & * & 81.956 & 407.482 & 0.986 &  & 413.130 & 1998.093 & 0.992 &  & 2078.986 \\
  no arc mixing & 12.718 & 0.859 & * & 14.949 & 65.962 & 0.792 & * & 81.956 & 170.917 & \fullbox{0.393} & * & 413.130 & 535.636 & \fullbox{0.259} & * & 2078.986 \\
  \heuristicrule{17}
  stack & 12.172 & \fullbox{0.816} & * & 14.845 & 55.182 & \fullbox{0.696} & * & 83.454 & \multicolumn{4}{>{\tablefont}c}{{\textendash}} & \multicolumn{4}{>{\tablefont}c}{{\textendash}} \\
  }

%% file: baselines_solver_comparison/heuristics_latex/vision_prop_cos.tex
\heuristictable{Heuristics on \texttt{vision\_prop} under COS.}%
  {tab:heur:vision_prop:cos}%
  {@{}>{\tablefont}l@{\extracolsep{\heuristicgroupsep}}>{\tablefont}r@{\extracolsep{\heuristicgap{1}}}>{\tablefont}r@{\extracolsep{0pt}\hspace{\fullboxout}}>{\tablefont}l@{\extracolsep{\heuristicgap{1}}}>{\tablefont}r@{\extracolsep{\heuristicgroupsep}}>{\tablefont}r@{\extracolsep{\heuristicgap{2}}}>{\tablefont}r@{\extracolsep{0pt}\hspace{\fullboxout}}>{\tablefont}l@{\extracolsep{\heuristicgap{2}}}>{\tablefont}r@{\extracolsep{\heuristicgroupsep}}>{\tablefont}r@{\extracolsep{\heuristicgap{3}}}>{\tablefont}r@{\extracolsep{0pt}\hspace{\fullboxout}}>{\tablefont}l@{\extracolsep{\heuristicgap{3}}}>{\tablefont}r@{\extracolsep{\heuristicgroupsep}}>{\tablefont}r@{\extracolsep{\heuristicgap{4}}}>{\tablefont}r@{\extracolsep{0pt}\hspace{\fullboxout}}>{\tablefont}l@{\extracolsep{\heuristicgap{4}}}>{\tablefont}r@{}}{%
    \toprule
    & \multicolumn{4}{>{\tablefont}c}{\heuristichead{1}{\texttt{bone\_subxyz\_subx}\,[s]}} & \multicolumn{4}{>{\tablefont}c}{\heuristichead{2}{\texttt{bone\_subxyz}\,[s]}} & \multicolumn{4}{>{\tablefont}c}{\heuristichead{3}{\texttt{bone\_subxy}\,[s]}} & \multicolumn{4}{>{\tablefont}c}{\heuristichead{4}{\texttt{bone\_subx}\,[s]}} \\
    $n$, $m$ & \multicolumn{4}{>{\tablefont}c}{\heuristichead{1}{$\num{491522}$, $\num{2877382}$}} & \multicolumn{4}{>{\tablefont}c}{\heuristichead{2}{$\num{983042}$, $\num{5776516}$}} & \multicolumn{4}{>{\tablefont}c}{\heuristichead{3}{$\num{1949698}$, $\num{11520153}$}} & \multicolumn{4}{>{\tablefont}c}{\heuristichead{4}{$\num{3899394}$, $\num{23091149}$}} \\
    \cmidrule{2-5}\cmidrule{6-9}\cmidrule{10-13}\cmidrule{14-17}
    Heuristic & Time & \multicolumn{2}{>{\tablefont}c}{Ratio} & Calib. & Time & \multicolumn{2}{>{\tablefont}c}{Ratio} & Calib. & Time & \multicolumn{2}{>{\tablefont}c}{Ratio} & Calib. & Time & \multicolumn{2}{>{\tablefont}c}{Ratio} & Calib. \\
    \midrule
  }{%
  $\alpha = 12$ & 29.482 & \fullbox{0.958} & * & 30.525 & 102.605 & 0.937 &  & 103.090 & 252.310 & \fullbox{0.939} & * & 268.683 & 575.585 & 0.969 &  & 594.070 \\
  }

%% file: baselines_solver_comparison/heuristics_latex/gridgen_8_ns.tex
\heuristictable{Heuristics on \texttt{gridgen\_8} under NS.}%
  {tab:heur:gridgen_8:ns}%
  {@{}>{\tablefont}l@{\extracolsep{\heuristicgroupsep}}>{\tablefont}r@{\extracolsep{\heuristicgap{1}}}>{\tablefont}r@{\extracolsep{0pt}\hspace{\fullboxout}}>{\tablefont}l@{\extracolsep{\heuristicgap{1}}}>{\tablefont}r@{\extracolsep{\heuristicgroupsep}}>{\tablefont}r@{\extracolsep{\heuristicgap{2}}}>{\tablefont}r@{\extracolsep{0pt}\hspace{\fullboxout}}>{\tablefont}l@{\extracolsep{\heuristicgap{2}}}>{\tablefont}r@{\extracolsep{\heuristicgroupsep}}>{\tablefont}r@{\extracolsep{\heuristicgap{3}}}>{\tablefont}r@{\extracolsep{0pt}\hspace{\fullboxout}}>{\tablefont}l@{\extracolsep{\heuristicgap{3}}}>{\tablefont}r@{\extracolsep{\heuristicgroupsep}}>{\tablefont}r@{\extracolsep{\heuristicgap{4}}}>{\tablefont}r@{\extracolsep{0pt}\hspace{\fullboxout}}>{\tablefont}l@{\extracolsep{\heuristicgap{4}}}>{\tablefont}r@{}}{%
    \toprule
    $n$, $m$ & \multicolumn{4}{>{\tablefont}c}{\heuristichead{1}{$2^{13}-1$, $2^{16}-8$\,[ms]}} & \multicolumn{4}{>{\tablefont}c}{\heuristichead{2}{$2^{16}+1$, $2^{19}+8$\,[ms]}} & \multicolumn{4}{>{\tablefont}c}{\heuristichead{3}{$\num{524177}$, $\num{4193416}$\,[s]}} & \multicolumn{4}{>{\tablefont}c}{\heuristichead{4}{$\num{2096705}$, $\num{16773640}$\,[s]}} \\
    \cmidrule{2-5}\cmidrule{6-9}\cmidrule{10-13}\cmidrule{14-17}
    Heuristic & Time & \multicolumn{2}{>{\tablefont}c}{Ratio} & Calib. & Time & \multicolumn{2}{>{\tablefont}c}{Ratio} & Calib. & Time & \multicolumn{2}{>{\tablefont}c}{Ratio} & Calib. & Time & \multicolumn{2}{>{\tablefont}c}{Ratio} & Calib. \\
    \midrule
  }{%
  no arc reversal & 39.5 & 0.957 &  & 39.9 & 778.3 & \fullbox{0.977} & * & 802.0 & 23.655 & 0.990 &  & 22.609 & 191.906 & 0.958 &  & 192.388 \\
  no arc mixing & 39.2 & \fullbox{0.976} & * & 39.9 & 822.1 & 1.036 &  & 802.0 & 23.414 & 1.042 &  & 22.609 & 185.001 & \fullbox{0.916} & * & 192.388 \\
  }

%% file: baselines_solver_comparison/heuristics_latex/gridgen_8_cos.tex
\heuristictable{Heuristics on \texttt{gridgen\_8} under COS.}%
  {tab:heur:gridgen_8:cos}%
  {@{}>{\tablefont}l@{\extracolsep{\heuristicgroupsep}}>{\tablefont}r@{\extracolsep{\heuristicgap{1}}}>{\tablefont}r@{\extracolsep{0pt}\hspace{\fullboxout}}>{\tablefont}l@{\extracolsep{\heuristicgap{1}}}>{\tablefont}r@{\extracolsep{\heuristicgroupsep}}>{\tablefont}r@{\extracolsep{\heuristicgap{2}}}>{\tablefont}r@{\extracolsep{0pt}\hspace{\fullboxout}}>{\tablefont}l@{\extracolsep{\heuristicgap{2}}}>{\tablefont}r@{\extracolsep{\heuristicgroupsep}}>{\tablefont}r@{\extracolsep{\heuristicgap{3}}}>{\tablefont}r@{\extracolsep{0pt}\hspace{\fullboxout}}>{\tablefont}l@{\extracolsep{\heuristicgap{3}}}>{\tablefont}r@{\extracolsep{\heuristicgroupsep}}>{\tablefont}r@{\extracolsep{\heuristicgap{4}}}>{\tablefont}r@{\extracolsep{0pt}\hspace{\fullboxout}}>{\tablefont}l@{\extracolsep{\heuristicgap{4}}}>{\tablefont}r@{}}{%
    \toprule
    $n$, $m$ & \multicolumn{4}{>{\tablefont}c}{\heuristichead{1}{$2^{13}-1$, $2^{16}-8$\,[ms]}} & \multicolumn{4}{>{\tablefont}c}{\heuristichead{2}{$2^{16}+1$, $2^{19}+8$\,[ms]}} & \multicolumn{4}{>{\tablefont}c}{\heuristichead{3}{$\num{524177}$, $\num{4193416}$\,[s]}} & \multicolumn{4}{>{\tablefont}c}{\heuristichead{4}{$\num{2096705}$, $\num{16773640}$\,[s]}} \\
    \cmidrule{2-5}\cmidrule{6-9}\cmidrule{10-13}\cmidrule{14-17}
    Heuristic & Time & \multicolumn{2}{>{\tablefont}c}{Ratio} & Calib. & Time & \multicolumn{2}{>{\tablefont}c}{Ratio} & Calib. & Time & \multicolumn{2}{>{\tablefont}c}{Ratio} & Calib. & Time & \multicolumn{2}{>{\tablefont}c}{Ratio} & Calib. \\
    \midrule
  }{%
  $\alpha = 20$ & 59.5 & 1.016 &  & 58.5 & 585.6 & 1.042 &  & 554.6 & 8.992 & 1.140 &  & 7.886 & 47.763 & 0.952 & * & 51.581 \\
  $\alpha = 12$ & 57.2 & 0.977 &  & 58.5 & 567.5 & 0.985 &  & 554.6 & 7.771 & 0.983 &  & 7.886 & 47.836 & 0.932 & * & 51.581 \\
  no arc reversal & 57.1 & \fullbox{0.976} & * & 58.5 & 553.6 & 0.978 & * & 554.6 & 7.206 & \fullbox{0.911} & * & 7.886 & 46.304 & 0.898 & * & 51.581 \\
  path length $\ell = 8$ & 58.3 & 1.003 &  & 58.3 & 522.3 & 0.976 & * & 551.9 & 8.746 & 0.991 &  & 8.962 & 40.825 & 0.874 & * & 47.855 \\
  \heuristicrule{17}
  stack & \multicolumn{4}{>{\tablefont}c}{{\textendash}} & 531.3 & \fullbox{0.933} & * & 569.2 & \multicolumn{4}{>{\tablefont}c}{{\textendash}} & 40.765 & \fullbox{0.818} & * & 49.834 \\
  \heuristicrule{17}
  \multicolumn{17}{@{}>{\tablefont}l}{\emph{Never helpful (ratio only):}} \\*
  path length $\ell = 2$ &  & 1.114 & \textdagger &  &  & 1.055 &  &  &  & 1.198 & \textdagger &  &  & 1.061 & \textdagger &  \\
  }

%% file: baselines_solver_comparison/heuristics_latex/gridgen_sr_ns.tex
\heuristictable{Heuristics on \texttt{gridgen\_sr} under NS.}%
  {tab:heur:gridgen_sr:ns}%
  {@{}>{\tablefont}l@{\extracolsep{\heuristicgroupsep}}>{\tablefont}r@{\extracolsep{\heuristicgap{1}}}>{\tablefont}r@{\extracolsep{0pt}\hspace{\fullboxout}}>{\tablefont}l@{\extracolsep{\heuristicgap{1}}}>{\tablefont}r@{\extracolsep{\heuristicgroupsep}}>{\tablefont}r@{\extracolsep{\heuristicgap{2}}}>{\tablefont}r@{\extracolsep{0pt}\hspace{\fullboxout}}>{\tablefont}l@{\extracolsep{\heuristicgap{2}}}>{\tablefont}r@{\extracolsep{\heuristicgroupsep}}>{\tablefont}r@{\extracolsep{\heuristicgap{3}}}>{\tablefont}r@{\extracolsep{0pt}\hspace{\fullboxout}}>{\tablefont}l@{\extracolsep{\heuristicgap{3}}}>{\tablefont}r@{\extracolsep{\heuristicgroupsep}}>{\tablefont}r@{\extracolsep{\heuristicgap{4}}}>{\tablefont}r@{\extracolsep{0pt}\hspace{\fullboxout}}>{\tablefont}l@{\extracolsep{\heuristicgap{4}}}>{\tablefont}r@{}}{%
    \toprule
    $n$, $m$ & \multicolumn{4}{>{\tablefont}c}{\heuristichead{1}{$2^{10}+1$, $\num{32800}$\,[ms]}} & \multicolumn{4}{>{\tablefont}c}{\heuristichead{2}{$2^{12}+1$, $\num{262208}$\,[ms]}} & \multicolumn{4}{>{\tablefont}c}{\heuristichead{3}{$2^{14}+1$, $\num{2097280}$\,[ms]}} & \multicolumn{4}{>{\tablefont}c}{\heuristichead{4}{$2^{16}+1$, $\num{16777472}$\,[s]}} \\
    \cmidrule{2-5}\cmidrule{6-9}\cmidrule{10-13}\cmidrule{14-17}
    Heuristic & Time & \multicolumn{2}{>{\tablefont}c}{Ratio} & Calib. & Time & \multicolumn{2}{>{\tablefont}c}{Ratio} & Calib. & Time & \multicolumn{2}{>{\tablefont}c}{Ratio} & Calib. & Time & \multicolumn{2}{>{\tablefont}c}{Ratio} & Calib. \\
    \midrule
  }{%
  no arc mixing & 5.2 & 0.985 &  & 5.3 & 48.2 & \fullbox{0.935} & * & 48.7 & 572.2 & 1.020 &  & 597.9 & 8.297 & 1.035 &  & 8.017 \\
  }

%% file: baselines_solver_comparison/heuristics_latex/gridgen_sr_cos.tex
\heuristictable{Heuristics on \texttt{gridgen\_sr} under COS.}%
  {tab:heur:gridgen_sr:cos}%
  {@{}>{\tablefont}l@{\extracolsep{\heuristicgroupsep}}>{\tablefont}r@{\extracolsep{\heuristicgap{1}}}>{\tablefont}r@{\extracolsep{0pt}\hspace{\fullboxout}}>{\tablefont}l@{\extracolsep{\heuristicgap{1}}}>{\tablefont}r@{\extracolsep{\heuristicgroupsep}}>{\tablefont}r@{\extracolsep{\heuristicgap{2}}}>{\tablefont}r@{\extracolsep{0pt}\hspace{\fullboxout}}>{\tablefont}l@{\extracolsep{\heuristicgap{2}}}>{\tablefont}r@{\extracolsep{\heuristicgroupsep}}>{\tablefont}r@{\extracolsep{\heuristicgap{3}}}>{\tablefont}r@{\extracolsep{0pt}\hspace{\fullboxout}}>{\tablefont}l@{\extracolsep{\heuristicgap{3}}}>{\tablefont}r@{\extracolsep{\heuristicgroupsep}}>{\tablefont}r@{\extracolsep{\heuristicgap{4}}}>{\tablefont}r@{\extracolsep{0pt}\hspace{\fullboxout}}>{\tablefont}l@{\extracolsep{\heuristicgap{4}}}>{\tablefont}r@{}}{%
    \toprule
    $n$, $m$ & \multicolumn{4}{>{\tablefont}c}{\heuristichead{1}{$2^{10}+1$, $\num{32800}$\,[ms]}} & \multicolumn{4}{>{\tablefont}c}{\heuristichead{2}{$2^{12}+1$, $\num{262208}$\,[ms]}} & \multicolumn{4}{>{\tablefont}c}{\heuristichead{3}{$2^{14}+1$, $\num{2097280}$\,[s]}} & \multicolumn{4}{>{\tablefont}c}{\heuristichead{4}{$2^{16}+1$, $\num{16777472}$\,[s]}} \\
    \cmidrule{2-5}\cmidrule{6-9}\cmidrule{10-13}\cmidrule{14-17}
    Heuristic & Time & \multicolumn{2}{>{\tablefont}c}{Ratio} & Calib. & Time & \multicolumn{2}{>{\tablefont}c}{Ratio} & Calib. & Time & \multicolumn{2}{>{\tablefont}c}{Ratio} & Calib. & Time & \multicolumn{2}{>{\tablefont}c}{Ratio} & Calib. \\
    \midrule
  }{%
  discharge & 12.8 & 0.980 & * & 13.1 & 99.2 & 0.979 &  & 99.5 & 1.477 & 0.961 & * & 1.537 & 15.451 & 1.003 &  & 15.060 \\
  $\alpha = 20$ & 13.1 & 0.994 &  & 13.1 & 96.2 & 0.954 & * & 99.5 & 1.485 & 0.966 &  & 1.537 & 15.245 & 1.009 &  & 15.060 \\
  cost GCD & 12.8 & 0.979 & * & 13.1 & 98.3 & 0.985 &  & 99.5 & 1.496 & 0.972 &  & 1.537 & 15.339 & 1.016 &  & 15.060 \\
  node presolve & 12.9 & 0.983 &  & 13.1 & 98.2 & 0.990 &  & 99.5 & 1.591 & 0.989 &  & 1.537 & 15.207 & \fullbox{0.961} & * & 15.060 \\
  arc presolve & 12.8 & 0.975 & * & 13.1 & 97.5 & 0.979 & * & 99.5 & 1.564 & 0.972 &  & 1.537 & 15.356 & 1.008 &  & 15.060 \\
  reverse core arcs & 13.3 & 0.940 & * & 13.1 & 101.2 & 0.978 &  & 99.5 & 1.409 & \fullbox{0.917} & * & 1.537 & 15.216 & 1.038 &  & 15.060 \\
  path length $\ell = 2$ & 13.0 & 0.955 &  & 13.0 & 101.0 & 0.988 &  & 100.0 & 1.595 & 0.952 & * & 1.765 & 15.031 & 0.962 &  & 15.287 \\
  \heuristicrule{17}
  stack & 13.2 & \fullbox{0.932} & * & 12.9 & 95.7 & \fullbox{0.953} & * & 100.0 & 1.452 & 0.953 & * & 1.524 & \multicolumn{4}{>{\tablefont}c}{{\textendash}} \\
  \heuristicrule{17}
  \multicolumn{17}{@{}>{\tablefont}l}{\emph{Never helpful (ratio only):}} \\*
  path length $\ell = 8$ &  & 0.982 &  &  &  & 1.043 & \textdagger &  &  & 1.012 &  &  &  & 1.011 &  &  \\
  }

%% file: baselines_solver_comparison/heuristics_latex/gridgen_deg_ns.tex
\heuristictable{Heuristics on \texttt{gridgen\_deg} under NS.}%
  {tab:heur:gridgen_deg:ns}%
  {@{}>{\tablefont}l@{\extracolsep{\heuristicgroupsep}}>{\tablefont}r@{\extracolsep{\heuristicgap{1}}}>{\tablefont}r@{\extracolsep{0pt}\hspace{\fullboxout}}>{\tablefont}l@{\extracolsep{\heuristicgap{1}}}>{\tablefont}r@{\extracolsep{\heuristicgroupsep}}>{\tablefont}r@{\extracolsep{\heuristicgap{2}}}>{\tablefont}r@{\extracolsep{0pt}\hspace{\fullboxout}}>{\tablefont}l@{\extracolsep{\heuristicgap{2}}}>{\tablefont}r@{\extracolsep{\heuristicgroupsep}}>{\tablefont}r@{\extracolsep{\heuristicgap{3}}}>{\tablefont}r@{\extracolsep{0pt}\hspace{\fullboxout}}>{\tablefont}l@{\extracolsep{\heuristicgap{3}}}>{\tablefont}r@{\extracolsep{\heuristicgroupsep}}>{\tablefont}r@{\extracolsep{\heuristicgap{4}}}>{\tablefont}r@{\extracolsep{0pt}\hspace{\fullboxout}}>{\tablefont}l@{\extracolsep{\heuristicgap{4}}}>{\tablefont}r@{}}{%
    \toprule
    $n$, $m$ & \multicolumn{4}{>{\tablefont}c}{\heuristichead{1}{$2^{12}+1$, $\num{131104}$\,[ms]}} & \multicolumn{4}{>{\tablefont}c}{\heuristichead{2}{$2^{12}+1$, $\num{524416}$\,[ms]}} & \multicolumn{4}{>{\tablefont}c}{\heuristichead{3}{$2^{12}+1$, $\num{2097664}$\,[ms]}} & \multicolumn{4}{>{\tablefont}c}{\heuristichead{4}{$2^{12}+1$, $\num{8390656}$\,[ms]}} \\
    \cmidrule{2-5}\cmidrule{6-9}\cmidrule{10-13}\cmidrule{14-17}
    Heuristic & Time & \multicolumn{2}{>{\tablefont}c}{Ratio} & Calib. & Time & \multicolumn{2}{>{\tablefont}c}{Ratio} & Calib. & Time & \multicolumn{2}{>{\tablefont}c}{Ratio} & Calib. & Time & \multicolumn{2}{>{\tablefont}c}{Ratio} & Calib. \\
    \midrule
  }{%
  no arc reversal & 30.8 & 1.049 &  & 29.4 & 77.3 & 0.953 &  & 76.7 & 196.9 & 1.027 &  & 193.1 & 593.4 & \fullbox{0.957} & * & 604.4 \\
  no arc mixing & 32.6 & 1.048 &  & 29.4 & 74.2 & \fullbox{0.949} & * & 76.7 & 192.6 & 0.984 &  & 193.1 & 597.8 & 0.973 & * & 604.4 \\
  \heuristicrule{17}
  stack & \multicolumn{4}{>{\tablefont}c}{{\textendash}} & \multicolumn{4}{>{\tablefont}c}{{\textendash}} & \multicolumn{4}{>{\tablefont}c}{{\textendash}} & 613.0 & 0.976 & * & 606.0 \\
  }

%% file: baselines_solver_comparison/heuristics_latex/gridgen_deg_cos.tex
\heuristictable{Heuristics on \texttt{gridgen\_deg} under COS.}%
  {tab:heur:gridgen_deg:cos}%
  {@{}>{\tablefont}l@{\extracolsep{\heuristicgroupsep}}>{\tablefont}r@{\extracolsep{\heuristicgap{1}}}>{\tablefont}r@{\extracolsep{0pt}\hspace{\fullboxout}}>{\tablefont}l@{\extracolsep{\heuristicgap{1}}}>{\tablefont}r@{\extracolsep{\heuristicgroupsep}}>{\tablefont}r@{\extracolsep{\heuristicgap{2}}}>{\tablefont}r@{\extracolsep{0pt}\hspace{\fullboxout}}>{\tablefont}l@{\extracolsep{\heuristicgap{2}}}>{\tablefont}r@{\extracolsep{\heuristicgroupsep}}>{\tablefont}r@{\extracolsep{\heuristicgap{3}}}>{\tablefont}r@{\extracolsep{0pt}\hspace{\fullboxout}}>{\tablefont}l@{\extracolsep{\heuristicgap{3}}}>{\tablefont}r@{\extracolsep{\heuristicgroupsep}}>{\tablefont}r@{\extracolsep{\heuristicgap{4}}}>{\tablefont}r@{\extracolsep{0pt}\hspace{\fullboxout}}>{\tablefont}l@{\extracolsep{\heuristicgap{4}}}>{\tablefont}r@{}}{%
    \toprule
    $n$, $m$ & \multicolumn{4}{>{\tablefont}c}{\heuristichead{1}{$2^{12}+1$, $\num{131104}$\,[ms]}} & \multicolumn{4}{>{\tablefont}c}{\heuristichead{2}{$2^{12}+1$, $\num{524416}$\,[ms]}} & \multicolumn{4}{>{\tablefont}c}{\heuristichead{3}{$2^{12}+1$, $\num{2097664}$\,[s]}} & \multicolumn{4}{>{\tablefont}c}{\heuristichead{4}{$2^{12}+1$, $\num{8390656}$\,[s]}} \\
    \cmidrule{2-5}\cmidrule{6-9}\cmidrule{10-13}\cmidrule{14-17}
    Heuristic & Time & \multicolumn{2}{>{\tablefont}c}{Ratio} & Calib. & Time & \multicolumn{2}{>{\tablefont}c}{Ratio} & Calib. & Time & \multicolumn{2}{>{\tablefont}c}{Ratio} & Calib. & Time & \multicolumn{2}{>{\tablefont}c}{Ratio} & Calib. \\
    \midrule
  }{%
  $\alpha = 20$ & 52.5 & \fullbox{0.937} & * & 56.8 & 188.1 & 1.024 &  & 192.5 & 1.491 & 1.078 &  & 1.399 & 6.139 & 1.060 &  & 5.802 \\
  $\alpha = 12$ & 60.3 & 1.002 &  & 56.8 & 199.9 & 1.013 &  & 192.5 & 1.535 & 1.029 &  & 1.399 & 5.623 & 0.955 & * & 5.802 \\
  no arc reversal & 56.3 & 0.991 &  & 56.8 & 190.1 & 0.996 &  & 192.5 & 1.402 & 0.992 &  & 1.399 & 5.718 & 0.963 & * & 5.802 \\
  path length $\ell = 2$ & 58.4 & 0.956 & * & 56.4 & 199.9 & 1.043 &  & 196.0 & 1.298 & 0.931 &  & 1.397 & 5.776 & 0.957 &  & 5.676 \\
  \heuristicrule{17}
  stack & 58.3 & 0.992 &  & 56.8 & \multicolumn{4}{>{\tablefont}c}{{\textendash}} & \multicolumn{4}{>{\tablefont}c}{{\textendash}} & 5.712 & \fullbox{0.949} & * & 6.034 \\
  }

%% file: baselines_solver_comparison/heuristics_latex/netgen_lo_8_ns.tex
\heuristictable{Heuristics on \texttt{netgen\_lo\_8} under NS.}%
  {tab:heur:netgen_lo_8:ns}%
  {@{}>{\tablefont}l@{\extracolsep{\heuristicgroupsep}}>{\tablefont}r@{\extracolsep{\heuristicgap{1}}}>{\tablefont}r@{\extracolsep{0pt}\hspace{\fullboxout}}>{\tablefont}l@{\extracolsep{\heuristicgap{1}}}>{\tablefont}r@{\extracolsep{\heuristicgroupsep}}>{\tablefont}r@{\extracolsep{\heuristicgap{2}}}>{\tablefont}r@{\extracolsep{0pt}\hspace{\fullboxout}}>{\tablefont}l@{\extracolsep{\heuristicgap{2}}}>{\tablefont}r@{\extracolsep{\heuristicgroupsep}}>{\tablefont}r@{\extracolsep{\heuristicgap{3}}}>{\tablefont}r@{\extracolsep{0pt}\hspace{\fullboxout}}>{\tablefont}l@{\extracolsep{\heuristicgap{3}}}>{\tablefont}r@{\extracolsep{\heuristicgroupsep}}>{\tablefont}r@{\extracolsep{\heuristicgap{4}}}>{\tablefont}r@{\extracolsep{0pt}\hspace{\fullboxout}}>{\tablefont}l@{\extracolsep{\heuristicgap{4}}}>{\tablefont}r@{}}{%
    \toprule
    $n$, $m$ & \multicolumn{4}{>{\tablefont}c}{\heuristichead{1}{$2^{13}$, $2^{16}$\,[ms]}} & \multicolumn{4}{>{\tablefont}c}{\heuristichead{2}{$2^{16}$, $2^{19}$\,[ms]}} & \multicolumn{4}{>{\tablefont}c}{\heuristichead{3}{$2^{19}$, $2^{22}$\,[s]}} & \multicolumn{4}{>{\tablefont}c}{\heuristichead{4}{$2^{21}$, $2^{24}$\,[s]}} \\
    \cmidrule{2-5}\cmidrule{6-9}\cmidrule{10-13}\cmidrule{14-17}
    Heuristic & Time & \multicolumn{2}{>{\tablefont}c}{Ratio} & Calib. & Time & \multicolumn{2}{>{\tablefont}c}{Ratio} & Calib. & Time & \multicolumn{2}{>{\tablefont}c}{Ratio} & Calib. & Time & \multicolumn{2}{>{\tablefont}c}{Ratio} & Calib. \\
    \midrule
  }{%
  node presolve & 14.8 & 1.008 &  & 14.8 & 314.9 & 1.000 &  & 328.8 & 10.739 & \fullbox{0.964} & * & 11.166 & 102.565 & 1.016 &  & 107.032 \\
  no node reversal & 14.7 & 1.002 &  & 14.8 & 325.3 & 0.993 &  & 328.8 & 10.915 & 0.978 & * & 11.166 & 103.418 & 1.036 &  & 107.032 \\
  no arc reversal & 15.6 & 1.071 &  & 14.8 & 322.8 & 1.023 &  & 328.8 & 10.840 & 0.978 & * & 11.166 & 105.414 & 1.050 &  & 107.032 \\
  no arc mixing & 15.0 & 1.073 &  & 14.8 & 330.4 & 1.039 &  & 328.8 & 10.847 & 0.971 & * & 11.166 & 114.444 & 1.130 &  & 107.032 \\
  \heuristicrule{17}
  stack & \multicolumn{4}{>{\tablefont}c}{{\textendash}} & \multicolumn{4}{>{\tablefont}c}{{\textendash}} & 10.208 & 0.979 &  & 10.542 & \multicolumn{4}{>{\tablefont}c}{{\textendash}} \\
  }

%% file: baselines_solver_comparison/heuristics_latex/netgen_lo_8_cos.tex
\heuristictable{Heuristics on \texttt{netgen\_lo\_8} under COS.}%
  {tab:heur:netgen_lo_8:cos}%
  {@{}>{\tablefont}l@{\extracolsep{\heuristicgroupsep}}>{\tablefont}r@{\extracolsep{\heuristicgap{1}}}>{\tablefont}r@{\extracolsep{0pt}\hspace{\fullboxout}}>{\tablefont}l@{\extracolsep{\heuristicgap{1}}}>{\tablefont}r@{\extracolsep{\heuristicgroupsep}}>{\tablefont}r@{\extracolsep{\heuristicgap{2}}}>{\tablefont}r@{\extracolsep{0pt}\hspace{\fullboxout}}>{\tablefont}l@{\extracolsep{\heuristicgap{2}}}>{\tablefont}r@{\extracolsep{\heuristicgroupsep}}>{\tablefont}r@{\extracolsep{\heuristicgap{3}}}>{\tablefont}r@{\extracolsep{0pt}\hspace{\fullboxout}}>{\tablefont}l@{\extracolsep{\heuristicgap{3}}}>{\tablefont}r@{\extracolsep{\heuristicgroupsep}}>{\tablefont}r@{\extracolsep{\heuristicgap{4}}}>{\tablefont}r@{\extracolsep{0pt}\hspace{\fullboxout}}>{\tablefont}l@{\extracolsep{\heuristicgap{4}}}>{\tablefont}r@{}}{%
    \toprule
    $n$, $m$ & \multicolumn{4}{>{\tablefont}c}{\heuristichead{1}{$2^{13}$, $2^{16}$\,[ms]}} & \multicolumn{4}{>{\tablefont}c}{\heuristichead{2}{$2^{16}$, $2^{19}$\,[ms]}} & \multicolumn{4}{>{\tablefont}c}{\heuristichead{3}{$2^{19}$, $2^{22}$\,[s]}} & \multicolumn{4}{>{\tablefont}c}{\heuristichead{4}{$2^{21}$, $2^{24}$\,[s]}} \\
    \cmidrule{2-5}\cmidrule{6-9}\cmidrule{10-13}\cmidrule{14-17}
    Heuristic & Time & \multicolumn{2}{>{\tablefont}c}{Ratio} & Calib. & Time & \multicolumn{2}{>{\tablefont}c}{Ratio} & Calib. & Time & \multicolumn{2}{>{\tablefont}c}{Ratio} & Calib. & Time & \multicolumn{2}{>{\tablefont}c}{Ratio} & Calib. \\
    \midrule
  }{%
  $\alpha = 20$ & 26.0 & \fullbox{0.903} & * & 28.5 & 303.9 & 0.860 & * & 354.3 & 6.502 & 0.940 & * & 6.649 & 36.782 & 0.950 &  & 40.225 \\
  arc presolve & 28.5 & 1.000 &  & 28.5 & 353.7 & 0.998 &  & 354.3 & 6.409 & 0.974 & * & 6.649 & 39.670 & 0.991 &  & 40.225 \\
  no arc reversal & 29.4 & 1.017 &  & 28.5 & 343.8 & 0.989 &  & 354.3 & 6.514 & 0.992 &  & 6.649 & 37.489 & 0.971 & * & 40.225 \\
  reverse nodes & 29.4 & 1.014 &  & 28.5 & 315.8 & 0.894 & * & 354.3 & 6.618 & 1.021 &  & 6.649 & 40.026 & 1.002 &  & 40.225 \\
  reverse core arcs & 27.7 & 0.967 &  & 28.5 & 315.0 & 0.891 & * & 354.3 & 7.663 & 1.070 &  & 6.649 & 40.436 & 1.041 &  & 40.225 \\
  path length $\ell = 8$ & 25.9 & 0.901 &  & 28.4 & 284.1 & \fullbox{0.833} & * & 350.0 & 5.503 & 0.925 & * & 5.948 & 35.644 & \fullbox{0.885} & * & 36.459 \\
  \heuristicrule{17}
  stack & \multicolumn{4}{>{\tablefont}c}{{\textendash}} & 290.7 & 0.842 & * & 352.1 & 5.237 & \fullbox{0.886} & * & 6.090 & 39.832 & 0.912 & * & 41.708 \\
  \heuristicrule{17}
  \multicolumn{17}{@{}>{\tablefont}l}{\emph{Never helpful (ratio only):}} \\*
  path length $\ell = 2$ &  & 1.093 & \textdagger &  &  & 1.026 & \textdagger &  &  & 1.081 & \textdagger &  &  & 1.132 &  &  \\
  }

%% file: baselines_solver_comparison/heuristics_latex/netgen_lo_sr_ns.tex
\heuristictable{Heuristics on \texttt{netgen\_lo\_sr} under NS.}%
  {tab:heur:netgen_lo_sr:ns}%
  {@{}>{\tablefont}l@{\extracolsep{\heuristicgroupsep}}>{\tablefont}r@{\extracolsep{\heuristicgap{1}}}>{\tablefont}r@{\extracolsep{0pt}\hspace{\fullboxout}}>{\tablefont}l@{\extracolsep{\heuristicgap{1}}}>{\tablefont}r@{\extracolsep{\heuristicgroupsep}}>{\tablefont}r@{\extracolsep{\heuristicgap{2}}}>{\tablefont}r@{\extracolsep{0pt}\hspace{\fullboxout}}>{\tablefont}l@{\extracolsep{\heuristicgap{2}}}>{\tablefont}r@{\extracolsep{\heuristicgroupsep}}>{\tablefont}r@{\extracolsep{\heuristicgap{3}}}>{\tablefont}r@{\extracolsep{0pt}\hspace{\fullboxout}}>{\tablefont}l@{\extracolsep{\heuristicgap{3}}}>{\tablefont}r@{\extracolsep{\heuristicgroupsep}}>{\tablefont}r@{\extracolsep{\heuristicgap{4}}}>{\tablefont}r@{\extracolsep{0pt}\hspace{\fullboxout}}>{\tablefont}l@{\extracolsep{\heuristicgap{4}}}>{\tablefont}r@{}}{%
    \toprule
    $n$, $m$ & \multicolumn{4}{>{\tablefont}c}{\heuristichead{1}{$2^{10}$, $2^{15}$\,[ms]}} & \multicolumn{4}{>{\tablefont}c}{\heuristichead{2}{$2^{12}$, $2^{18}$\,[ms]}} & \multicolumn{4}{>{\tablefont}c}{\heuristichead{3}{$2^{14}$, $2^{21}$\,[ms]}} & \multicolumn{4}{>{\tablefont}c}{\heuristichead{4}{$2^{16}$, $2^{24}$\,[s]}} \\
    \cmidrule{2-5}\cmidrule{6-9}\cmidrule{10-13}\cmidrule{14-17}
    Heuristic & Time & \multicolumn{2}{>{\tablefont}c}{Ratio} & Calib. & Time & \multicolumn{2}{>{\tablefont}c}{Ratio} & Calib. & Time & \multicolumn{2}{>{\tablefont}c}{Ratio} & Calib. & Time & \multicolumn{2}{>{\tablefont}c}{Ratio} & Calib. \\
    \midrule
  }{%
  no arc reversal & 2.1 & 1.048 &  & 2.0 & 19.5 & 0.993 &  & 19.3 & 230.4 & 1.027 &  & 217.2 & 2.800 & 0.958 & * & 2.901 \\
  no arc mixing & 1.8 & \fullbox{0.895} & * & 2.0 & 17.1 & \fullbox{0.902} & * & 19.3 & 197.3 & \fullbox{0.888} & * & 217.2 & 2.411 & 0.803 & * & 2.901 \\
  \heuristicrule{17}
  stack & \multicolumn{4}{>{\tablefont}c}{{\textendash}} & \multicolumn{4}{>{\tablefont}c}{{\textendash}} & \multicolumn{4}{>{\tablefont}c}{{\textendash}} & 2.436 & \fullbox{0.797} & * & 3.034 \\
  }

%% file: baselines_solver_comparison/heuristics_latex/netgen_lo_sr_cos.tex
\heuristictable{Heuristics on \texttt{netgen\_lo\_sr} under COS.}%
  {tab:heur:netgen_lo_sr:cos}%
  {@{}>{\tablefont}l@{\extracolsep{\heuristicgroupsep}}>{\tablefont}r@{\extracolsep{\heuristicgap{1}}}>{\tablefont}r@{\extracolsep{0pt}\hspace{\fullboxout}}>{\tablefont}l@{\extracolsep{\heuristicgap{1}}}>{\tablefont}r@{\extracolsep{\heuristicgroupsep}}>{\tablefont}r@{\extracolsep{\heuristicgap{2}}}>{\tablefont}r@{\extracolsep{0pt}\hspace{\fullboxout}}>{\tablefont}l@{\extracolsep{\heuristicgap{2}}}>{\tablefont}r@{\extracolsep{\heuristicgroupsep}}>{\tablefont}r@{\extracolsep{\heuristicgap{3}}}>{\tablefont}r@{\extracolsep{0pt}\hspace{\fullboxout}}>{\tablefont}l@{\extracolsep{\heuristicgap{3}}}>{\tablefont}r@{\extracolsep{\heuristicgroupsep}}>{\tablefont}r@{\extracolsep{\heuristicgap{4}}}>{\tablefont}r@{\extracolsep{0pt}\hspace{\fullboxout}}>{\tablefont}l@{\extracolsep{\heuristicgap{4}}}>{\tablefont}r@{}}{%
    \toprule
    $n$, $m$ & \multicolumn{4}{>{\tablefont}c}{\heuristichead{1}{$2^{10}$, $2^{15}$\,[ms]}} & \multicolumn{4}{>{\tablefont}c}{\heuristichead{2}{$2^{12}$, $2^{18}$\,[ms]}} & \multicolumn{4}{>{\tablefont}c}{\heuristichead{3}{$2^{14}$, $2^{21}$\,[s]}} & \multicolumn{4}{>{\tablefont}c}{\heuristichead{4}{$2^{16}$, $2^{24}$\,[s]}} \\
    \cmidrule{2-5}\cmidrule{6-9}\cmidrule{10-13}\cmidrule{14-17}
    Heuristic & Time & \multicolumn{2}{>{\tablefont}c}{Ratio} & Calib. & Time & \multicolumn{2}{>{\tablefont}c}{Ratio} & Calib. & Time & \multicolumn{2}{>{\tablefont}c}{Ratio} & Calib. & Time & \multicolumn{2}{>{\tablefont}c}{Ratio} & Calib. \\
    \midrule
  }{%
  $\alpha = 20$ & 6.8 & \fullbox{0.904} & * & 7.1 & 56.5 & 0.986 &  & 58.4 & 0.948 & 0.949 &  & 1.005 & 9.530 & 0.909 & * & 10.530 \\
  cost GCD & 6.9 & 0.973 & * & 7.1 & 58.5 & 1.006 &  & 58.4 & 1.057 & 1.026 &  & 1.005 & 10.755 & 1.004 &  & 10.530 \\
  arc presolve & 6.9 & 0.975 & * & 7.1 & 58.4 & 0.988 &  & 58.4 & 1.053 & 1.019 &  & 1.005 & 10.900 & 1.023 &  & 10.530 \\
  reverse core arcs & 6.9 & 0.958 & * & 7.1 & 58.8 & 1.014 &  & 58.4 & 0.984 & 0.986 &  & 1.005 & 9.885 & 0.946 & * & 10.530 \\
  path length $\ell = 2$ & 7.0 & 0.960 &  & 7.1 & 57.7 & 0.981 &  & 58.8 & 0.993 & \fullbox{0.936} & * & 1.005 & 9.843 & 0.936 & * & 10.478 \\
  \heuristicrule{17}
  stack & 7.6 & 1.039 &  & 7.0 & \multicolumn{4}{>{\tablefont}c}{{\textendash}} & \multicolumn{4}{>{\tablefont}c}{{\textendash}} & 9.428 & \fullbox{0.855} & * & 11.151 \\
  \heuristicrule{17}
  \multicolumn{17}{@{}>{\tablefont}l}{\emph{Never helpful (ratio only):}} \\*
  path length $\ell = 8$ &  & 1.072 & \textdagger &  &  & 1.032 & \textdagger &  &  & 1.008 &  &  &  & 1.011 &  &  \\
  }

%% file: baselines_solver_comparison/heuristics_latex/vision_inv_ns.tex
\heuristictable{Heuristics on \texttt{vision\_inv} under NS.}%
  {tab:heur:vision_inv:ns}%
  {@{}>{\tablefont}l@{\extracolsep{\heuristicgroupsep}}>{\tablefont}r@{\extracolsep{\heuristicgap{1}}}>{\tablefont}r@{\extracolsep{0pt}\hspace{\fullboxout}}>{\tablefont}l@{\extracolsep{\heuristicgap{1}}}>{\tablefont}r@{\extracolsep{\heuristicgroupsep}}>{\tablefont}r@{\extracolsep{\heuristicgap{2}}}>{\tablefont}r@{\extracolsep{0pt}\hspace{\fullboxout}}>{\tablefont}l@{\extracolsep{\heuristicgap{2}}}>{\tablefont}r@{\extracolsep{\heuristicgroupsep}}>{\tablefont}r@{\extracolsep{\heuristicgap{3}}}>{\tablefont}r@{\extracolsep{0pt}\hspace{\fullboxout}}>{\tablefont}l@{\extracolsep{\heuristicgap{3}}}>{\tablefont}r@{\extracolsep{\heuristicgroupsep}}>{\tablefont}r@{\extracolsep{\heuristicgap{4}}}>{\tablefont}r@{\extracolsep{0pt}\hspace{\fullboxout}}>{\tablefont}l@{\extracolsep{\heuristicgap{4}}}>{\tablefont}r@{}}{%
    \toprule
    & \multicolumn{4}{>{\tablefont}c}{\heuristichead{1}{\texttt{bone\_subxyz\_subx}\,[s]}} & \multicolumn{4}{>{\tablefont}c}{\heuristichead{2}{\texttt{bone\_subxyz}\,[s]}} & \multicolumn{4}{>{\tablefont}c}{\heuristichead{3}{\texttt{bone\_subxy}\,[s]}} & \multicolumn{4}{>{\tablefont}c}{\heuristichead{4}{\texttt{bone\_subx}\,[s]}} \\
    $n$, $m$ & \multicolumn{4}{>{\tablefont}c}{\heuristichead{1}{$\num{491522}$, $\num{2877382}$}} & \multicolumn{4}{>{\tablefont}c}{\heuristichead{2}{$\num{983042}$, $\num{5776516}$}} & \multicolumn{4}{>{\tablefont}c}{\heuristichead{3}{$\num{1949698}$, $\num{11520153}$}} & \multicolumn{4}{>{\tablefont}c}{\heuristichead{4}{$\num{3899394}$, $\num{23091149}$}} \\
    \cmidrule{2-5}\cmidrule{6-9}\cmidrule{10-13}\cmidrule{14-17}
    Heuristic & Time & \multicolumn{2}{>{\tablefont}c}{Ratio} & Calib. & Time & \multicolumn{2}{>{\tablefont}c}{Ratio} & Calib. & Time & \multicolumn{2}{>{\tablefont}c}{Ratio} & Calib. & Time & \multicolumn{2}{>{\tablefont}c}{Ratio} & Calib. \\
    \midrule
  }{%
  node presolve & 11.300 & 0.993 &  & 11.486 & 53.422 & 0.988 &  & 54.653 & 363.140 & 0.964 & * & 377.577 & 2107.825 & 0.931 &  & 2339.332 \\
  arc presolve & 11.472 & 0.999 &  & 11.486 & 55.949 & 1.043 &  & 54.653 & 380.400 & 1.014 &  & 377.577 & 2261.956 & 0.937 & * & 2339.332 \\
  no arc mixing & 12.911 & 1.122 &  & 11.486 & 50.623 & \fullbox{0.926} & * & 54.653 & 98.147 & 0.260 & * & 377.577 & 383.468 & \fullbox{0.155} & * & 2339.332 \\
  \heuristicrule{17}
  stack & \multicolumn{4}{>{\tablefont}c}{{\textendash}} & \multicolumn{4}{>{\tablefont}c}{{\textendash}} & 95.474 & \fullbox{0.250} & * & 372.038 & 423.083 & 0.177 & * & 2381.221 \\
  }

%% file: baselines_solver_comparison/heuristics_latex/vision_inv_cos.tex
\heuristictable{Heuristics on \texttt{vision\_inv} under COS.}%
  {tab:heur:vision_inv:cos}%
  {@{}>{\tablefont}l@{\extracolsep{\heuristicgroupsep}}>{\tablefont}r@{\extracolsep{\heuristicgap{1}}}>{\tablefont}r@{\extracolsep{0pt}\hspace{\fullboxout}}>{\tablefont}l@{\extracolsep{\heuristicgap{1}}}>{\tablefont}r@{\extracolsep{\heuristicgroupsep}}>{\tablefont}r@{\extracolsep{\heuristicgap{2}}}>{\tablefont}r@{\extracolsep{0pt}\hspace{\fullboxout}}>{\tablefont}l@{\extracolsep{\heuristicgap{2}}}>{\tablefont}r@{\extracolsep{\heuristicgroupsep}}>{\tablefont}r@{\extracolsep{\heuristicgap{3}}}>{\tablefont}r@{\extracolsep{0pt}\hspace{\fullboxout}}>{\tablefont}l@{\extracolsep{\heuristicgap{3}}}>{\tablefont}r@{\extracolsep{\heuristicgroupsep}}>{\tablefont}r@{\extracolsep{\heuristicgap{4}}}>{\tablefont}r@{\extracolsep{0pt}\hspace{\fullboxout}}>{\tablefont}l@{\extracolsep{\heuristicgap{4}}}>{\tablefont}r@{}}{%
    \toprule
    & \multicolumn{4}{>{\tablefont}c}{\heuristichead{1}{\texttt{bone\_subxyz\_subx}\,[s]}} & \multicolumn{4}{>{\tablefont}c}{\heuristichead{2}{\texttt{bone\_subxyz}\,[s]}} & \multicolumn{4}{>{\tablefont}c}{\heuristichead{3}{\texttt{bone\_subxy}\,[s]}} & \multicolumn{4}{>{\tablefont}c}{\heuristichead{4}{\texttt{bone\_subx}\,[s]}} \\
    $n$, $m$ & \multicolumn{4}{>{\tablefont}c}{\heuristichead{1}{$\num{491522}$, $\num{2877382}$}} & \multicolumn{4}{>{\tablefont}c}{\heuristichead{2}{$\num{983042}$, $\num{5776516}$}} & \multicolumn{4}{>{\tablefont}c}{\heuristichead{3}{$\num{1949698}$, $\num{11520153}$}} & \multicolumn{4}{>{\tablefont}c}{\heuristichead{4}{$\num{3899394}$, $\num{23091149}$}} \\
    \cmidrule{2-5}\cmidrule{6-9}\cmidrule{10-13}\cmidrule{14-17}
    Heuristic & Time & \multicolumn{2}{>{\tablefont}c}{Ratio} & Calib. & Time & \multicolumn{2}{>{\tablefont}c}{Ratio} & Calib. & Time & \multicolumn{2}{>{\tablefont}c}{Ratio} & Calib. & Time & \multicolumn{2}{>{\tablefont}c}{Ratio} & Calib. \\
    \midrule
  }{%
  discharge & 28.244 & 1.006 &  & 28.260 & 82.308 & 0.948 &  & 87.963 & 187.049 & 0.947 & * & 199.352 & 561.693 & 1.090 &  & 555.850 \\
  $\alpha = 20$ & 28.373 & 0.982 &  & 28.260 & 92.537 & 1.039 &  & 87.963 & 184.744 & 0.965 & * & 199.352 & 562.837 & 1.032 &  & 555.850 \\
  $\alpha = 12$ & 27.766 & 1.010 &  & 28.260 & 85.275 & 0.911 &  & 87.963 & 161.653 & \fullbox{0.886} & * & 199.352 & 542.202 & 0.998 &  & 555.850 \\
  reverse core arcs & 27.318 & \fullbox{0.978} & * & 28.260 & 89.897 & 1.022 &  & 87.963 & 188.031 & 0.989 &  & 199.352 & 479.502 & 1.006 &  & 555.850 \\
  \heuristicrule{17}
  stack & \multicolumn{4}{>{\tablefont}c}{{\textendash}} & \multicolumn{4}{>{\tablefont}c}{{\textendash}} & 187.134 & 0.949 & * & 224.125 & \multicolumn{4}{>{\tablefont}c}{{\textendash}} \\
  \heuristicrule{17}
  \multicolumn{17}{@{}>{\tablefont}l}{\emph{Never helpful (ratio only):}} \\*
  path length $\ell = 2$ &  & 1.221 & \textdagger &  &  & 1.137 & \textdagger &  &  & 1.317 & \textdagger &  &  & 1.245 & \textdagger &  \\
  path length $\ell = 8$ &  & 1.172 & \textdagger &  &  & 1.041 & \textdagger &  &  & 1.064 & \textdagger &  &  & 1.059 & \textdagger &  \\
  }

%% file: baselines_solver_comparison/heuristics_latex/goto_8_ns.tex
\heuristictable{Heuristics on \texttt{goto\_8} under NS.}%
  {tab:heur:goto_8:ns}%
  {@{}>{\tablefont}l@{\extracolsep{\heuristicgroupsep}}>{\tablefont}r@{\extracolsep{\heuristicgap{1}}}>{\tablefont}r@{\extracolsep{0pt}\hspace{\fullboxout}}>{\tablefont}l@{\extracolsep{\heuristicgap{1}}}>{\tablefont}r@{\extracolsep{\heuristicgroupsep}}>{\tablefont}r@{\extracolsep{\heuristicgap{2}}}>{\tablefont}r@{\extracolsep{0pt}\hspace{\fullboxout}}>{\tablefont}l@{\extracolsep{\heuristicgap{2}}}>{\tablefont}r@{\extracolsep{\heuristicgroupsep}}>{\tablefont}r@{\extracolsep{\heuristicgap{3}}}>{\tablefont}r@{\extracolsep{0pt}\hspace{\fullboxout}}>{\tablefont}l@{\extracolsep{\heuristicgap{3}}}>{\tablefont}r@{}}{%
    \toprule
    $n$, $m$ & \multicolumn{4}{>{\tablefont}c}{\heuristichead{1}{$2^{13}$, $2^{16}$\,[ms]}} & \multicolumn{4}{>{\tablefont}c}{\heuristichead{2}{$2^{19}$, $2^{22}$\,[s]}} & \multicolumn{4}{>{\tablefont}c}{\heuristichead{3}{$2^{21}$, $2^{24}$}} \\
    \cmidrule{2-5}\cmidrule{6-9}\cmidrule{10-13}
    Heuristic & Time & \multicolumn{2}{>{\tablefont}c}{Ratio} & Calib. & Time & \multicolumn{2}{>{\tablefont}c}{Ratio} & Calib. & Time & \multicolumn{2}{>{\tablefont}c}{Ratio} & Calib. \\
    \midrule
  }{%
  no arc mixing & 310.4 & 0.999 &  & 309.8 & 2205.992 & \fullbox{0.947} & * & 2338.593 & \multicolumn{4}{>{\tablefont}c}{{\textsc{dnf}}} \\
  }

%% file: baselines_solver_comparison/heuristics_latex/goto_8_cas.tex
\heuristictable{Heuristics on \texttt{goto\_8} under CAS.}%
  {tab:heur:goto_8:cas}%
  {@{}>{\tablefont}l@{\extracolsep{\heuristicgroupsep}}>{\tablefont}r@{\extracolsep{\heuristicgap{1}}}>{\tablefont}r@{\extracolsep{0pt}\hspace{\fullboxout}}>{\tablefont}l@{\extracolsep{\heuristicgap{1}}}>{\tablefont}r@{}}{%
    \toprule
    $n$, $m$ & \multicolumn{4}{>{\tablefont}c}{\heuristichead{1}{$2^{16}$, $2^{19}$\,[s]}} \\
    \cmidrule{2-5}
    Heuristic & Time & \multicolumn{2}{>{\tablefont}c}{Ratio} & Calib. \\
    \midrule
  }{%
  radix heap & 20.132 & 0.740 & * & 28.602 \\
  hot queue & 25.387 & 0.866 & * & 28.602 \\
  multi-source Dijkstra & 27.905 & 0.965 & * & 28.602 \\
  renumbering & 20.750 & 0.772 & * & 28.602 \\
  no node reversal & 24.585 & 0.828 & * & 28.602 \\
  \heuristicrule{5}
  stack & 16.508 & \fullbox{0.576} & * & 28.657 \\
  }

%% file: baselines_solver_comparison/heuristics_latex/grid_square_cas.tex
\heuristictable{Heuristics on \texttt{grid\_square} under CAS.}%
  {tab:heur:grid_square:cas}%
  {@{}>{\tablefont}l@{\extracolsep{\heuristicgroupsep}}>{\tablefont}r@{\extracolsep{\heuristicgap{1}}}>{\tablefont}r@{\extracolsep{0pt}\hspace{\fullboxout}}>{\tablefont}l@{\extracolsep{\heuristicgap{1}}}>{\tablefont}r@{}}{%
    \toprule
    $n$, $m$ & \multicolumn{4}{>{\tablefont}c}{\heuristichead{1}{$\num{524178}$, $\num{1048352}$\,[s]}} \\
    \cmidrule{2-5}
    Heuristic & Time & \multicolumn{2}{>{\tablefont}c}{Ratio} & Calib. \\
    \midrule
  }{%
  radix heap & 48.566 & \fullbox{0.652} & * & 88.339 \\
  label reuse & 81.597 & 0.924 & * & 88.339 \\
  \heuristicrule{5}
  \multicolumn{5}{@{}>{\tablefont}l}{\emph{Never helpful (ratio only):}} \\*
  hot queue &  & 1.159 & \textdagger &  \\
  }